\documentclass[a4paper,10pt]{article}
\usepackage[latin1]{inputenc}
\usepackage[T1]{fontenc}
\usepackage{indentfirst}
\usepackage{amsmath,amssymb,amsthm,amsfonts}
\usepackage{calligra,mathrsfs}
\usepackage{graphicx,color}
\usepackage{xcolor}
\usepackage[all,cmtip]{xy}
\usepackage{bbm}
\usepackage{hyperref}
\usepackage{mathtools}
\usepackage{verbatim}
\usepackage{stmaryrd}
\usepackage[shortlabels]{enumitem}
\usepackage{bm}
\usepackage{url}
\usepackage{comment}
\usepackage{slashed}
\usepackage{stmaryrd}
\usepackage{caption}
\usepackage{subcaption}
\usepackage{scalerel}
\usepackage{multicol}
\usepackage{tabularx}
\usepackage{tikz}
\usetikzlibrary{patterns,patterns.meta}
\usepackage{subcaption}

\usepackage{tikz-cd}
\usetikzlibrary{matrix}
\usetikzlibrary{positioning}
\usetikzlibrary{arrows}
\usetikzlibrary{backgrounds}

\usepackage{caption}
\hypersetup{colorlinks=true,linkcolor=black,urlcolor=black,citecolor=black}

\definecolor{amethyst}{rgb}{0.6, 0.4, 0.8}
\definecolor{alizarin}{rgb}{0.82, 0.1, 0.26}
\definecolor{darkorchid}{rgb}{0.6, 0.2, 0.8}
\definecolor{lcolor}{rgb}{0.6,0.3,0.3}
\definecolor{caribbeangreen}{rgb}{0.0, 0.8, 0.6}
\definecolor{flamingopink}{rgb}{0.99, 0.56, 0.67}
\definecolor{hollywoodcerise}{rgb}{0.96, 0.0, 0.63}
\definecolor{airforceblue}{rgb}{0.36, 0.54, 0.66}
\definecolor{applegreen}{rgb}{0.55, 0.71, 0.0}
\definecolor{ballblue}{rgb}{0.13, 0.67, 0.8}
\definecolor{brinkpink}{rgb}{0.98, 0.38, 0.5}
\definecolor{bluegray}{rgb}{0.4, 0.6, 0.8}
\definecolor{impx}{rgb}{0.96, 0.0, 0.63}
\definecolor{junglegreen}{rgb}{0.16, 0.67, 0.53}
\definecolor{applegreen}{rgb}{0.55, 0.71, 0.0}
\definecolor{darkpastelgreen}{rgb}{0.01, 0.75, 0.24}
\definecolor{parisgreen}{rgb}{0.31, 0.78, 0.47}
\definecolor{ufogreen}{rgb}{0.24, 0.82, 0.44}
\definecolor{bluebell}{rgb}{0.64, 0.64, 0.82}
\definecolor{cornflowerblue}{rgb}{0.39, 0.4, 0.93}
\definecolor{pastelred}{rgb}{1.0, 0.41, 0.38}
\definecolor{carminepink}{rgb}{0.92, 0.3, 0.26}
\definecolor{darkpastelpurple}{rgb}{0.59, 0.44, 0.84}
\definecolor{cerulean}{rgb}{0.0, 0.48, 0.65}
\definecolor{darkcerulean}{rgb}{0.03, 0.27, 0.49}
\definecolor{ceruleanblue}{rgb}{0.16, 0.32, 0.75}
\definecolor{green(munsell)}{rgb}{0.0, 0.66, 0.47}
\definecolor{bleudefrance}{rgb}{0.19, 0.55, 0.91}
\definecolor{antiquefuchsia}{rgb}{0.57, 0.36, 0.51}
\definecolor{deeplilac}{rgb}{0.6, 0.33, 0.73}
\definecolor{ferngreen}{rgb}{0.31, 0.47, 0.26}
\definecolor{qcolor}{rgb}{0.19,0.55,0.91}
\definecolor{hcolor}{rgb}{0.9,0.2,0.5}
\definecolor{scolor}{rgb}{0.9,0.5,0.2}

\definecolor{triangleHor}{rgb}{0.93, 0.53, 0.18}
\definecolor{triangleVer}{rgb}{0.0, 0.5, 1.0}

\newcommand{\tc}[2]{#2}

\newcommand{\step}{\vskip 3mm}
\newcommand{\smallstep}{\vskip 1mm}

\newcommand{\p}{\partial}
\newcommand{\Z}{\mathbbm{Z}}
\newcommand{\N}{\mathbbm{N}}
\newcommand{\R}{\mathbbm{R}}

\newcommand{\C}{\mathbbm{C}}
\newcommand{\one}{\mathbbm{1}}
\newcommand{\eps}{\epsilon}

\DeclareMathOperator{\SO}{SO}

\DeclareMathOperator{\tr}{tr}
\DeclareMathOperator{\End}{End}
\DeclareMathOperator{\Der}{Der}

\renewcommand{\div}{\textnormal{div}}

\newcommand{\image}{\textnormal{image}}
\newcommand{\supp}{\textnormal{supp}}

\renewcommand{\subset}{\subseteq}

\newcommand{\RNum}[1]{\mathrm{\uppercase\expandafter{\romannumeral #1\relax}}}

\DeclareMathOperator{\Lie}{\mathcal{L}}
\newcommand{\muS}{\mu_{S^3}}
\newcommand{\muCyl}{\tc{orange}{d\tau\mu_{S^3}}}
\newcommand{\gS}{g_{S^3}}

\newcommand{\cyl}{\mathbb{E}}
\newcommand{\gcyl}{g_{\cyl}}

\newcommand{\KilEl}{\tc{blue}{\zeta}}

\newcommand{\dens}[1]{|\Omega|^{#1}}
\newcommand{\I}{\mathcal{I}}
\newcommand{\It}{\tilde{\mathcal{I}}}
\newcommand{\Lx}{\mathfrak{L}}
\newcommand{\Ex}{\mathfrak{E}}
\newcommand{\IE}{\mathfrak{I}}

\newcommand{\OmegaC}{\Omega_{\C}}
\newcommand{\otimesCinf}{\otimes_{C^\infty}}

\newcommand{\dI}{d_{\I}}
\newcommand{\dIp}{d_{\I_+}}
\newcommand{\dIm}{d_{\I_-}}
\newcommand{\dIpm}{d_{\I_\pm}}

\newcommand{\ddR}{d_{\textnormal{dR}}}

\newcommand{\uo}{u_0}
\newcommand{\uI}{u_{\I}}
\newcommand{\up}{u_{+}}
\newcommand{\um}{u_{-}}
\newcommand{\upm}{u_{\pm}}
\newcommand{\upbar}{\overline{u_{+}}}

\newcommand{\FI}{F_{\I}}
\newcommand{\Fo}{F_{0}}

\newcommand{\TAdS}{\mathrm{T}}

\newcommand{\eGI}{\mathbf{i}}
\newcommand{\eGO}{\mathbf{o}}

\newcommand{\eO}{\smash{\slashed{\mathbf{o}}}}
\newcommand{\eI}{\smash{\slashed{\mathbf{i}}}}

\newcommand{\Ieps}{}

\newcommand{\zz}{\tc{lcolor}{z}}
\DeclareMathOperator{\Ric}{Ric}
\DeclareMathOperator{\RicScalar}{R}
\DeclareMathOperator{\Riem}{Riem}
\DeclareMathOperator{\Weyl}{Weyl}

\newcommand{\SPAN}{\textnormal{span}}
\newcommand{\diag}{\textnormal{diag}}
\newcommand{\intermult}{\iota}
\newcommand{\intermultI}{\tilde{\iota}}
\newcommand{\tint}{\textstyle\int}
\newcommand{\tsum}{\textstyle\sum}

\newcommand{\OmegaG}{\Omega_{\cc}}
\newcommand{\IG}{\I_{\cc}}
\newcommand{\ngG}{\tc{lcolor}{n}}
\renewcommand{\ng}{\tc{lcolor}{m}}

\newcommand{\udata}{\underline{u}}

\newcommand{\sH}{\smash{\slashed{H}}}

\newcommand{\tang}{\tc{cornflowerblue}{b}}

\definecolor{babyblue}{rgb}{0.54, 0.81, 0.94}
\newcommand{\inj}{\tc{babyblue}{\sigma}}
\newcommand{\otimesRR}{\otimes_{\R}}
\newcommand{\cc}{\tc{darkpastelpurple}{q}}

\newcommand{\degu}{k}
\newcommand{\degv}{k'}
\newcommand{\degz}{k''}
\newcommand{\degomega}{p}
\newcommand{\degomegap}{p'}

\newcommand{\qq}{\tc{junglegreen}{q}}

\DeclareMathOperator{\ODer}{ODer}
\newcommand{\AdS}{\scriptscriptstyle{\textnormal{AdS}}}
\newcommand{\MAdS}{\mathcal{M}}
\newcommand{\MAdSfut}{\MAdS_{\ge0}}
\newcommand{\MAdSfutclos}{\overline{\MAdS}_{\ge0}}
\newcommand{\MAdSclos}{\overline{\MAdS}}
\newcommand{\gAdS}{g_{\AdS}}
\newcommand{\hh}{\tc{magenta}{h}}
\newcommand{\Arad}{A^{\textnormal{bd}}}
\newcommand{\Aradk}[1]{A^{\textnormal{bd}}_{#1}}
\newcommand{\NN}{\tc{orange}{N}}
\newcommand{\Nt}{\tc{orange}{\tilde{N}}}
\newcommand{\KilAdS}{\mathfrak{K}_{\AdS}}

\newcommand{\lAdS}{\mathfrak{l}}

\newcommand{\otimesR}{\otimes_{\R}}

\newcommand{\dlAdS}{d_{\lAdS}}
\newcommand{\dgAdS}{d_{\gxAdS}}
\newcommand{\anchorlAdS}{\rho_{\lAdS}}
\newcommand{\anchorgAdS}{\rho_{\gxAdS}}

\newcommand{\thG}{\tc{magenta}{\gamma}}
\newcommand{\VG}{\tc{magenta}{Y}}

\newcommand{\thGON}{\tc{blue}{\theta}}
\newcommand{\VGON}{\tc{blue}{V}}
\newcommand{\GammaGON}{\tc{blue}{\Gamma}}

\newcommand{\Xn}{\tc{blue}{X}}

\newcommand{\sX}{\slashed{X}}

\newcommand{\cylX}{\tc{orange}{\tilde{X}}}
\newcommand{\cylth}{\tc{orange}{\tilde{X}}_*}

\newcommand{\EEp}{\tc{blue}{E}_+}
\newcommand{\EEm}{\tc{blue}{E}_-}
\newcommand{\EEpm}{\tc{blue}{E}_\pm}

\newcommand{\EEdualp}{\tc{blue}{e}^+}
\newcommand{\EEdualm}{\tc{blue}{e}^-}
\newcommand{\EEdualpm}{\tc{blue}{e}^\pm}
\newcommand{\EEdualmp}{\tc{blue}{e}^\mp}

\newcommand{\piRadMat}{\tc{impx}{\Pi}}

\renewcommand{\th}{\smash{\slashed{\theta}}}
\newcommand{\Xdual}{\tc{junglegreen}{X}_*}

\newcommand{\sEp}{\slashed{E}_+}
\newcommand{\sEm}{\slashed{E}_-}
\newcommand{\sEpm}{\slashed{E}_\pm}
\newcommand{\gxAdS}{\mathfrak{g}_{\AdS}}
\newcommand{\GammaAdS}{\slashed{\Gamma}}

\newcommand{\DD}{\tc{orange}{D}}
\newcommand{\Dgl}{{\bf D}}
\newcommand{\sigmagl}{{\bm\sigma}}
\newcommand{\uoAdS}{\slashed{u}_0}

\renewcommand{\ss}{\tc{orange}{s}}
\renewcommand{\sp}{\tc{orange}{s'}}

\newcommand{\CLP}{C_{\textnormal{L}}}

\newcommand{\confinf}{\tc{orange}{\mathscr{I}}}

\newcommand{\AdRfull}[1]{{\bf A}_{\textnormal{dR},#1}}
\newcommand{\LdRfull}[1]{{\bf L}_{\textnormal{dR},#1}}
\newcommand{\AIfull}[1]{{\bf A}_{\I,#1}}
\newcommand{\aISHS}[1]{a_{\I,#1}}
\newcommand{\aIcons}[1]{\tilde{a}_{\I,#1}}
\newcommand{\faux}{\tc{orange}{\mathfrak{f}}}

\newcommand{\adRSHS}{a_{\textnormal{dR}}}
\newcommand{\LdRSHS}{L_{\textnormal{dR}}}

\newcommand{\LIfull}[1]{{\bf L}_{\I,#1}}
\newcommand{\NablaMat}[2]{{\bf N}_{#1,#2}}
\newcommand{\ngTT}{-\gcyl(\TAdS_{\cc},\TAdS_{\cc})}

\newcommand{\LISHS}[1]{{L}_{\I,#1}}
\newcommand{\LIcons}[1]{\tilde{L}_{\I,#1}}

\newcommand{\Vrot}{\tc{carminepink}{W}}

\newcommand{\cinj}{\tc{orange}{\sigma}}
\newcommand{\injEl}{\tc{orange}{\Sigma}}
\newcommand{\rr}{\tc{magenta}{|\TAdS_{\cc}|}}
\newcommand{\equator}{\textnormal{eq}}
\newcommand{\np}{\textnormal{np}}
\newcommand{\pow}{\kappa}
\newcommand{\st}{s_0}
\newcommand{\sx}{s_1}
\newcommand{\drconst}{\tc{red}{c}}

\newtheoremstyle{mytheoremstyle}
{14pt}
{14pt}
{\itshape}
{20pt}
{\bfseries}
{.}
{.5em}
{}

\newtheoremstyle{myremarkstyle}
{10pt}
{10pt}
{}
{20pt}
{\itshape}
{.}
{.5em}
{}

\newtheoremstyle{myproofstyle}
{12pt}
{12pt}
{}
{20pt}
{\itshape}
{.}
{.5em}
{}

\newtheoremstyle{mycommentstyle}
{5pt}
{5pt}
{\footnotesize\sffamily\color{airforceblue}}
{0pt}
{}
{}
{.5em}
{}

\newtheoremstyle{myissuestyle}
{14pt}
{14pt}
{\itshape\color{magenta}}
{20pt}
{\bfseries}
{.}
{.5em}
{}

\newtheoremstyle{myquestionstyle}
{14pt}
{14pt}
{\color{airforceblue}}
{20pt}
{\bfseries}
{.}
{.5em}
{}

\theoremstyle{mytheoremstyle}
\newtheorem{theorem}{Theorem}
\newtheorem*{theorem*}{Theorem}
\newtheorem{definition}{Definition}
\newtheorem{lemma}{Lemma}
\newtheorem{prop}[theorem]{Proposition}
\newtheorem{corollary}[lemma]{Corollary}

\theoremstyle{myissuestyle}

\theoremstyle{myquestionstyle}

\theoremstyle{myremarkstyle}
\newtheorem{remark}{Remark}

\theoremstyle{myproofstyle}
\newtheorem*{PROOF}{Proof}

\newcommand{\pbOmega}{\underline{\Omega}}
\newcommand{\pbI}{\underline{\I}}
\newcommand{\pbOmegaG}{\underline{\Omega}_{\cc}}

\title{
Linear perturbations of Anti-de Sitter with dissipative boundary conditions}
\date{}
\author{Andrea N\"utzi}

\begin{document}
\maketitle

\begin{abstract}
We show that linear perturbations of Anti-de Sitter spacetime in general relativity, that satisfy dissipative boundary conditions, decay inverse polynomially in time. The order of decay increases linearly with the regularity of the initial data. This extends previous work by Holzegel-Luk-Smulevici-Warnick on the linearized Bianchi equations. Our main tool is a new equivalent reformulation of the Einstein equations with negative cosmological constant in terms of a Maurer-Cartan equation, similar to previous work about perturbations of Minkowski spacetime. The formulation is for the full nonlinear Einstein equations, in this paper we however only use it to study the linearized equations. We introduce gauge fixing conditions under which the linearized Einstein equations about Anti-de Sitter spacetime are a symmetric hyperbolic system that is regular up to and including the conformal boundary. In this gauge, the global decay estimates for the Weyl curvature are consequences of the symmetric hyperbolic system, the constraints propagate but are not needed to prove the estimates. The orthonormal frame and connection perturbations satisfy exponentially damped transport equations with inhomogeneity given by the Weyl curvature, thus they decay as fast as the Weyl curvature.
\end{abstract}

\tableofcontents

\section{Introduction}

\begin{figure}
\begin{center}
\begin{tikzpicture}
  \def\cylR{.8}      
  \def\cylb{0.17}     
  \def\cylH{1.4}      
  \def\cutangle{-15}  
  \pgfmathsetmacro{\phif}{-90+\cutangle}
  \pgfmathsetmacro{\phib}{ 90+\cutangle}
  \pgfmathsetmacro{\xf}{\cylR*cos(\phif)}   \pgfmathsetmacro{\yf}{\cylb*sin(\phif)}
  \pgfmathsetmacro{\xb}{\cylR*cos(\phib)}   \pgfmathsetmacro{\yb}{\cylb*sin(\phib)}
  \colorlet{cylgray}{gray!25}  \colorlet{cylgrayin}{gray!45}
  \colorlet{cylblue}{blue!25}  \colorlet{cylbluein}{blue!45}

  \fill[cylgray]
    (-\cylR,\cylH) -- (-\cylR,-\cylH)
    arc[start angle=180,end angle=360,x radius=\cylR,y radius=\cylb]
    -- (\cylR,\cylH)
    arc[start angle=0,end angle=-180,x radius=\cylR,y radius=\cylb] -- cycle;
  \fill[cylgrayin] (0,\cylH) ellipse[x radius=\cylR,y radius=\cylb];

  \begin{scope}                                   
    \clip (\xf,-\cylH-\cylb-0.1) rectangle (\cylR+0.1,\cylH+\cylb+0.1);
    \fill[cylblue]
      (-\cylR,\cylH) -- (-\cylR,-\cylH)
      arc[start angle=180,end angle=360,x radius=\cylR,y radius=\cylb]
      -- (\cylR,\cylH)
      arc[start angle=0,end angle=-180,x radius=\cylR,y radius=\cylb] -- cycle;
  \end{scope}
  \begin{scope}                                   
    \clip (\xb,\cylH-\cylb-0.1) rectangle (\cylR+0.1,\cylH+\cylb+0.1);
    \fill[cylbluein] (0,\cylH) ellipse[x radius=\cylR,y radius=\cylb];
  \end{scope}

  \draw[thin] (-\cylR,\cylH) -- (-\cylR,-\cylH);
  \draw[thin] ( \cylR,\cylH) -- ( \cylR,-\cylH);
  \draw[thin] (0,\cylH) ellipse[x radius=\cylR,y radius=\cylb];
  \draw[thin] (-\cylR,-\cylH) arc[start angle=180,end angle=360,x radius=\cylR,y radius=\cylb];
  \draw[thin,dashed,gray] (-\cylR,-\cylH) arc[start angle=180,end angle=0,x radius=\cylR,y radius=\cylb];
  \node[right,inner sep=3pt] at (\cylR,0) {$\tau=0$};

  \draw[thick] (\xf,\cylH+\yf) -- (\xf,-\cylH+\yf)
    node[pos=0.3,left,inner sep=2pt] {$\mathscr{I}$};
  \draw[thick] (\xb,\cylH+\yb) -- (\xb,\cylH-\yb);
  \draw[thick,dashed] (\xb,\cylH-\yb) -- (\xb,-\cylH+\yb);

  \draw[thick,blue] (\xf,\yf) arc[start angle=\phif,end angle=0,x radius=\cylR,y radius=\cylb];
  \draw[thick,blue,dashed] (\cylR,0) arc[start angle=0,end angle=\phib,x radius=\cylR,y radius=\cylb];

  \node[right,inner sep=3pt] at (\cylR,{\cylH-\cylb-0.4}) {$\MAdS=\R\times S^3_+$};

  \draw[->,thick] (-\cylR-1,-\cylH-\cylb) -- (-\cylR-1,\cylH+\cylb+0.2) node[above,xshift=-5pt] {$\tau$};
  \draw[thick] (-\cylR-1+0.1,0) -- (-\cylR-1-0.1,0) node[left] {$0$};
\end{tikzpicture}
\end{center}
\caption{
Shown is the cylinder $\R\times S^3$, 
where the three-sphere is drawn as a circle.
The manifold underlying Anti-de Sitter spacetime is the blue patch $\MAdS$.
In this paper we formulate \eqref{eq:Ric} as a system of PDEs
on $\MAdS$, that is regular up to and including the boundary $\confinf$.}
\label{fig:AdSCylinder}
\end{figure}
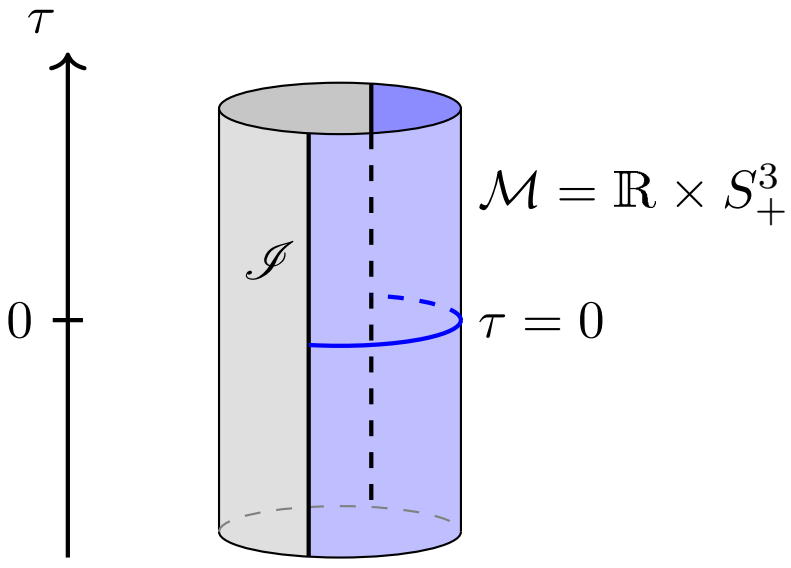

We consider the Einstein equations with negative cosmological constant
\begin{align}\label{eq:Ric}
\Ric(g) = \Lambda g \qquad \Lambda < 0
\end{align}
where the unknown $g$ is a Lorentzian metric on a 4-dimensional manifold.
The trivial solution of \eqref{eq:Ric} is Anti-de Sitter spacetime (AdS), given by (Figure \ref{fig:AdSCylinder})
\begin{equation}\label{eq:AdSSpacetime}
\MAdS = \R\times S^3_+
\qquad 
\gAdS = \tfrac{1}{(\xi^4)^2} (-d\tau^{\otimes2} + g_{S^3})
\end{equation}
Here $\tau$ (time) is the coordinate on $\R$, 
the hemisphere
$S^3_+ = \{\xi = (\xi^1,\xi^2,\xi^3,\xi^4)\in\R^4 
	\mid |\xi|=1, 0<\xi^4 \} \subset S^3$
is viewed as a subset in $\R^4$, 
and $g_{S^3}$ is the standard round metric on the three-sphere $S^3$.
The spacetime \eqref{eq:AdSSpacetime} solves \eqref{eq:Ric} 
with $\Lambda = -3$.%

AdS is geodesically complete.
The conformal boundary given by 
$$
\confinf\;=\;\{\xi^4=0\}
$$ 
is timelike.
Thus the construction of perturbations of AdS
requires both initial data along $\tau=0$ and 
boundary conditions along $\confinf$.
Local well-posedness was shown 
for various boundary conditions \cite{FriedrichAdS1994}.
The long-time behavior of perturbations is 
still unknown, and expected to depend on 
the boundary conditions:
\begin{itemize}
\item 
\textit{Dissipative boundary conditions:}
Here AdS is conjectured to be nonlinearly stable \cite{HLSW}, 
meaning that initial data that are sufficiently close to AdS data yield global solutions of \eqref{eq:Ric} on $\tau\ge0$ that are close to AdS and that decay to AdS
as $\tau\to\infty$. 
Even the linearized case is only partially resolved: \cite{HLSW} show that for solutions of the linearized Einstein equations about AdS, the Weyl curvature decays inverse polynomially
in $\tau$, where the order of decay increases linearly with the regularity of the initial data. However they do not control the metric components.

\item 
\textit{Reflecting boundary conditions:}
Here 
AdS is conjectured to be nonlinearly unstable \cite{HolzegelDafermos2006}
(see also the discussion in \cite{MoschidisVlasov}), 
meaning that there exists 
initial data that is arbitrarily close to AdS data 
and yields solutions of \eqref{eq:Ric} with black holes. 
Numerical evidence was given in \cite{BizonRostworowski} and subsequent works. 
Instability was proven in spherically symmetric settings
that include matter, 
namely for the Einstein-null dust system with an inner mirror 
\cite{MoschidisNullDust2,MoschidisNullDust1}, and the Einstein-massless Vlasov system 
\cite{MoschidisVlasov}.
\end{itemize}

In this paper we consider dissipative boundary conditions.
We show that, under dissipative boundary conditions,
linear perturbations of AdS on $\tau\ge0$ decay inverse polynomially in $\tau$,
where the order of decay increases linearly with the regularity of the data,
see Theorem \ref{thm:main}.
We thus extend the result \cite{HLSW} 
for the linearized Bianchi equations 
to the full linearized Einstein equations:
In addition to estimates for the Weyl curvature
we also obtain estimates for the orthonormal frame 
(and hence the metric) and connection.
Our result relies on:
\begin{enumerate}[label=(\roman*)]
\item \label{item:formulation}
A new formulation of \eqref{eq:Ric}
in terms of an orthonormal frame, connection and Weyl curvature.
The formulation is defined on $\MAdS$,
and the Einstein equations are regular up to and including the conformal boundary $\confinf$.
The conformal boundary is at a fixed locus, in the sense that 
the conformal boundary of perturbations of AdS is equal to the
conformal boundary $\confinf$ of AdS itself.
In this formulation the Einstein equations have the form of a 
Maurer-Cartan equation in a differential graded Lie algebra (dgLa),
useful to keep track of identities and for gauge fixing.
It is closely related to the formulation used 
in \cite{MinkowskiPaper} to study perturbations of Minkowski spacetime.
It has similarities with, but is different from,
Friedrich's conformal field equations \cite{Friedrichgeodesicallycomplete,FriedrichAdS1994}, see Remark \ref{rem:Friedrich}.
\item \label{item:lineargauges}
A gauge fixing condition such that the linearized Einstein equations
have the following structure: 
The equations for the Weyl curvature 
are a symmetric hyperbolic system 
with a damping term that degenerates along the boundary $\confinf$,
and for which  $\confinf$ is non-characteristic.
The global decay estimates for the Weyl curvature
are a consequence of this symmetric hyperbolic system,
the constraints propagate but are not needed to prove
the estimates
(the symmetric hyperbolic system used in \cite{HLSW} 
does not imply global decay estimates, see Remark \ref{rem:HLSW}).
The equations for the orthonormal frame and connection 
are exponentially damped transport equations with inhomogeneity given by the 
Weyl curvature, 
thus the frame (and hence metric) 
and connection perturbations decay as fast as the Weyl curvature.
\end{enumerate}

The formulation in \ref{item:formulation} is for the full nonlinear Einstein equations. 
The gauges in \ref{item:lineargauges} are here only used for the linearized equations, 
however the same gauges can be used for the full nonlinear Einstein equations,
where they yield a quasilinear symmetric hyperbolic system (not in this paper).
We expect that it is a mainly technical task
to generalize our linear analysis to the nonlinear case.

It is possible that the damping effect seen in the linear equation
for orthonormal frame and connection described in \ref{item:lineargauges}
is also useful for studying reflecting boundary conditions;
note that the boundary conditions are conditions only for the Weyl curvature.
We have however not investigated this.

In the remainder of this introduction we 
sketch \ref{item:formulation} and state Theorem \ref{thm:main}.
\step
\textbf{Equivalent reformulation of \eqref{eq:Ric}.}
Let $\KilAdS$ be the ten-dimensional Lie algebra of Killing vector fields
for the AdS metric. Each Killing vector field is 
smooth on the closure $\MAdSclos$,
and tangential to $\confinf$, see \eqref{eq:KilBasis}.
Consider
\begin{align}\label{eq:OmegaK}
\Omega^1(\MAdSclos) \otimesRR \KilAdS
\end{align}
where $\Omega^1(\MAdSclos)$ are the smooth differential 
one-forms on $\MAdSclos$.
Elements $\uo$ in \eqref{eq:OmegaK} define a metric on $\MAdS$,
in the following way:
Expand 
\begin{equation}\label{eq:u0expand}
\uo = \textstyle\sum_{\ell=1}^{10} \omega_\ell \otimes \KilEl_\ell
\end{equation}
where $\omega_1,\dots,\omega_{10}\in\Omega^1(\MAdSclos)$ 
and where $\KilEl_1,\dots,\KilEl_{10}$ is any basis of $\KilAdS$.
Define
\begin{align*}
F_{\uo}:\; \Gamma(T\MAdS) \to \Gamma(T\MAdS)
&&
F_{\uo}(X) = \tsum_{\ell=1}^{10} \omega_\ell(X)\KilEl_\ell
\end{align*}
If the endomorphism $\one+F_{\uo}$ is invertible at every point on $\MAdS$,
then
\begin{equation}\label{eq:gofu0}
g^{-1} = (\one+F_{\uo})^{\otimes2} \gAdS^{-1}
\end{equation}
defines a smooth Lorentzian metric $g$ on $\MAdS$.
Here $\gAdS^{-1}\in \Gamma(T\MAdS)\otimesCinf\Gamma(T\MAdS)$,
and $\one+F_{\uo}$ is applied to each factor.
The element $\uo$ also defines an affine connection on $\MAdS$ that is
compatible with the metric $g$, see Proposition \ref{prop:MCtoMetric}.
The discussion applies analogously when $\uo$
is only defined on a subset of $\MAdSclos$.

We note that \eqref{eq:gofu0} can be used to show that 
regularity of $\uo$ along $\confinf$
implies regularity of the conformally rescaled metric $(\xi^4)^2g$
along $\confinf$, 
see Remark \ref{rem:confmetric}.

On $\MAdS$ fix an orientation as in Remark \ref{rem:orientation}.
In the following we abbreviate 
\begin{equation*}
\gcyl = -d\tau^{\otimes2}+\gS
\end{equation*}
and denote by $[\gcyl]$ its conformal metric.
Define the complex rank $5$ modules
\begin{equation}\label{eq:Ip2}
\I^2_\pm (\MAdSclos) 
\;=\; 
\dens{-1}(\MAdSclos) \otimesCinf S^2_{\tr}(\Omega^2_\pm(\MAdSclos)) 
\end{equation}
Here $\Omega^2_+(\MAdSclos)$ and $\Omega^2_-(\MAdSclos)$ 
are the spaces of self-dual respectively anti-self-dual two-forms
relative to $[\gcyl]$, and 
$S^2_{\tr}(\Omega^2_\pm(\MAdSclos)) \subset 
\Omega^2_\pm(\MAdSclos)\otimesCinf \Omega^2_\pm(\MAdSclos)$ 
is given by all symmetric traceless elements (relative to $[\gcyl]$).
Further $\dens{-1}(\MAdSclos)$ is the module of sections of the $-1$ density bundle\footnote{%
We use the convention that on a $4$-dimensional manifold one integrates $4$-densities.}.
Define the real subspace 
\begin{equation}\label{eq:I2}
\I^2(\MAdSclos) \;=\; \smash{\big(\I^2_+(\MAdSclos) \oplus \I^2_-(\MAdSclos)\big)_{\R}}
\end{equation}
given by all elements $\up\oplus\um$ with $\um=\upbar$.
The module \eqref{eq:I2} has rank ten and corresponds to the space of tensors
that satisfy the algebraic symmetries and traceless conditions 
(relative to $[\gcyl]$) of Weyl tensors, see also Lemma \ref{lem:sigmagoodbasis}.

The Einstein equations are quadratically nonlinear and take the form
\begin{subequations}\label{eq:MC12}
\begin{align}
\dlAdS (\uo) - \inj(\uI) + \tfrac12 [\uo,\uo]_{\lAdS} &\;=\; 0 \label{eq:MC1}\\ 
\dI(\uI) + [\uo,\uI]_{\I} &\;=\; 0 \label{eq:MC2}
\end{align}
\end{subequations}
The unknowns are 
$\uo\in\Omega^1(\smash{\MAdSclos})\otimesRR\KilAdS$ and $\uI\in\I^2(\smash{\MAdSclos})$;
they may alternatively be defined only on a subset of $\MAdSclos$.
The operators 
$\dlAdS$, $\inj$, $\dI$ and 
$[{\cdot},{\cdot}]_{\lAdS}$, $[{\cdot},{\cdot}]_{\I}$ 
are linear respectively bilinear 
first order differential operators. They
are smooth on the closure $\MAdSclos$.
More concretely:
\begin{itemize}
\item
Equation \eqref{eq:MC1} takes values in $\Omega^2(\MAdSclos)\otimesRR\KilAdS$.
The map  $\dlAdS:\Omega^1(\MAdSclos)\otimesRR\KilAdS\to\Omega^2(\MAdSclos)\otimesRR\KilAdS$
is given by the de Rham differential on $\Omega(\MAdSclos)$
and the identity on $\KilAdS$;
the map $\inj$ is $C^\infty$-linear (Definition \ref{def:inj});
and $[{\cdot},{\cdot}]_{\lAdS}$  involves Lie derivatives
with respect to the Killing fields (Definition \ref{def:ldef}).
\item 
Equation \eqref{eq:MC2} takes values in a rank 16 module $\I^3(\MAdSclos)$
(Definition \ref{def:It}).
The map $\dI$ involves the covariant derivative with respect
to the Levi-Civita connection of $\gcyl$,
and only depends on the conformally flat metric $[\gcyl]$ (Definition \ref{def:dI});
the map $[\cdot,\cdot]_{\I}$ is given by 
an action of $\uo$ on $\uI$ via the Lie derivative with respect to the Killing fields
(Definition \ref{def:bracketIL}).
\end{itemize}
If $\uo\oplus\uI$ solves \eqref{eq:MC12}
and if $\one+F_{\uo}$ is pointwise invertible on the interior $\MAdS$ then the 
associated metric $g$ defined in \eqref{eq:gofu0} satisfies:
\begin{itemize}
\item 
It solves $\Ric(g) = -3g$.
Informally, \eqref{eq:MC1} is the 
condition that the metric connection be torsion free,
that the Weyl curvature part of the Riemann curvature
be given by $\uI$, and that its Ricci curvature part be $-3g$;
and \eqref{eq:MC2} is the equation of motion for the Weyl curvature.
Moreover, if \eqref{eq:MC12} is viewed 
as an equation on the interior $\MAdS$ then it is equivalent
to $\Ric(g) = -3g$ on $\MAdS$, 
and analogously for subsets of $\MAdS$
(Proposition \ref{prop:MCtoMetric} and \ref{prop:MetrictoMC}).
\item 
On $\MAdS \cap\{\tau\ge0\}$,
and if $\uo$ satisfies smallness assumptions, then
$g$ is
future causally geodesically complete, and $\tau$ a time function
(Proposition \ref{prop:geodesiccompleteness}).
\end{itemize}

The trivial solution $\uo=0$, $\uI=0$ of \eqref{eq:MC12} corresponds to 
the AdS metric $\gAdS$. 
Thus the linearization of the Einstein equations \eqref{eq:MC12}
about AdS, with given inhomogeneity 
$\Fo\oplus \FI \in (\Omega^2(\MAdSclos)\otimesRR\KilAdS)\oplus \I^3(\MAdSclos)$, are
\begin{subequations}\label{eq:MC12lin}
\begin{align}
\dlAdS (\uo) - \inj(\uI) &\;=\; \Fo \label{eq:MC1lin} \\ 
\dI(\uI) &\;=\; \FI \label{eq:MC2lin}
\end{align}
\end{subequations}
The equation \eqref{eq:MC2lin} is the
standard linearized Bianchi equation for the Weyl curvature $\uI$,
also studied in \cite{HLSW} with $\FI=0$.
The equation \eqref{eq:MC1lin} is a linear equation for
the orthonormal frame and connection $\uo$;
recall that 
$\dlAdS$ is simply given by ten copies of the de Rham differential
and that $\inj$ is $C^\infty$-linear.

In Theorem \ref{thm:main}
and Corollary \ref{cor:main}
we estimate solutions of \eqref{eq:MC12lin}
on $\MAdSclos\cap\{\tau\ge0\}$.
\step
The structure introduced so far is part of a 
differential graded Lie algebra 
$\gxAdS(\MAdSclos)=\oplus_{k=0}^4\gxAdS^k(\MAdSclos)$
introduced in Section \ref{sec:dgLa}.
Here
\begin{align*}
\gxAdS^0(\MAdSclos) &= \lAdS^0(\MAdSclos)\oplus 0 
	&& \text{space for infinitesimal gauge transformations}\\
\gxAdS^1(\MAdSclos) &= \lAdS^1(\MAdSclos)\oplus \I^2(\MAdSclos)
	&& \text{space for unknowns}\\
\gxAdS^2(\MAdSclos) &= \lAdS^2(\MAdSclos)\oplus \I^3(\MAdSclos)
	&& \text{space for equations}\\
\gxAdS^3(\MAdSclos) &= \lAdS^3(\MAdSclos)\oplus \I^4(\MAdSclos)
	&& \text{space for identities among equations}\\
\gxAdS^4(\MAdSclos) &= \lAdS^4(\MAdSclos)\oplus 0
	&& \text{space for identities among identities}
\end{align*}
where \smash{$\lAdS^k(\MAdSclos)=\Omega^k(\MAdSclos)\otimesRR\KilAdS$}.
The linear and bilinear operators in \eqref{eq:MC12} 
are then the $k=1$ respectively $k=k'=1$ instances of
a differential and Lie bracket
\[ 
\dgAdS:\, \gxAdS^k(\MAdSclos)\to \gxAdS^{k+1}(\MAdSclos)
\qquad
[\cdot,\cdot]_{\gxAdS}:\, \gxAdS^{k}(\MAdSclos)\times\gxAdS^{k'}(\MAdSclos)\to \gxAdS^{k+k'}(\MAdSclos)
\]
The Einstein equations \eqref{eq:MC12} are the Maurer-Cartan equation 
\begin{align}
\dgAdS (u) + \tfrac12[u,u]_{\gxAdS} &= 0 
&
u &= \uo\oplus \uI \in \gxAdS^1(\MAdSclos)\nonumber
\intertext{in this dgLa, see also \cite{RTgLa14,RTgLa18}. 
The linearized Einstein equations \eqref{eq:MC12lin} are}
\dgAdS (u) &= F
&
F&=\Fo\oplus\FI \in \gxAdS^2(\MAdSclos) \label{eq:linMCgx}
\end{align}
Since $\dgAdS^2=0$,
this has the necessary integrability condition $\dgAdS (F)=0$.

\begin{remark}[Linearized constraints]\label{rem:lincon}
Initial data for the linearized equations \eqref{eq:MC12lin} 
is given by a section $\udata_0 \oplus \udata_{\I}$ along $\tau=0$,
of the bundle underlying $(\Omega^1(\MAdSclos)\otimesRR\KilAdS)\oplus\I^2(\MAdSclos)$. 
The linearized constraint equations for these data are
\begin{subequations}\label{eq:LinConstraints}
\begin{align}
d\tau \big(\dlAdS (\udata_0') - \inj(\udata_{\I}')-\Fo\big)|_{\tau=0} 
	&= 0 \label{eq:LinConstraints0} \\
d\tau \big(\dI (\udata_{\I}')-\FI\big)|_{\tau=0} 
	&= 0\label{eq:LinConstraintsI}
\end{align}
\end{subequations}
where $\udata_0'\oplus\udata_{\I}'$ is any smooth 
extension of $\udata_0\oplus\udata_{\I}$
to $\smash{\MAdSclos}$,
i.e.~$(\udata_0'\oplus\udata_{\I}')|_{\tau=0}
	=\udata_0\oplus\udata_{\I}$.
In the first line, 
multiplication by $d\tau$ is given by the wedge product
and maps $\Omega^2(\MAdSclos)\otimesRR\KilAdS\to \Omega^3(\MAdSclos)\otimesRR\KilAdS$,
see \eqref{eq:lmod};
in the second line, multiplication by $d\tau$
uses Definition \ref{def:Imod} and maps 
$\I^3(\MAdSclos)\to  \I^4(\MAdSclos)$.
Equation \eqref{eq:LinConstraints} is independent of the choice of extension
of $\udata_0\oplus\udata_{\I}$,
by the Leibniz rule for $\dlAdS$, $\dI$ in \eqref{eq:dgmodule_l}, \eqref{eq:dIprop}
and $C^\infty$-linearity of $\inj$.
Thus \eqref{eq:LinConstraints} is a linear first order partial differential equation for the data $\udata_0\oplus\udata_{\I}$.
Clearly it is necessary for solvability of \eqref{eq:MC12lin}
on $\MAdSclos\cap\{\tau\ge0\}$.
In Corollary \ref{cor:main} we show that it is sufficient
under dissipative boundary conditions,
if the inhomogeneity satisfies the necessary integrability condition
$\dgAdS(\Fo\oplus\FI)=0$ and if necessary corner conditions hold.
\end{remark}
\textbf{Gauge fixing conditions.}
For $\cc\in[0,1)$ we define the vector field
\begin{equation}\label{eq:TVFintro}
\TAdS_{\cc} = \p_{\tau} + \cc S 
\end{equation}
with $S$ the radially outward directed scaling vector field on the 
hemisphere $S^3_+$, see \eqref{eq:Tbulk}.
The vector field $\TAdS_{\cc}$ is smooth on $\MAdSclos$,
timelike relative to $[\gcyl]$, and 
for $\cc>0$ it is outward pointing along $\confinf$.
Define the gauge subspaces
\begin{align}\label{eq:gaugeintro}
\begin{aligned}
\OmegaG^k(\MAdSclos) 
&\;=\; \{ \omega\in\Omega^k(\MAdSclos) \mid \intermult_{\TAdS_{\cc}} \omega =0 \}
 \\
\IG^k(\MAdSclos) 
&\;=\; \{ \uI \in \I^k(\MAdSclos) \mid \intermultI_{\TAdS_{\cc}} \uI =0 \}
\end{aligned}
\end{align}
In the first line, $\intermult_{\TAdS_{\cc}}$ denotes interior
multiplication with $\TAdS_{\cc}$.
In the second line, 
$\intermultI_{\TAdS_{\cc}}:\I^{k}(\MAdSclos)\to\I^{k-1}(\MAdSclos)$
is the adjoint of the multiplication map $\I^{k-1}(\MAdSclos)\to\I^{k}(\MAdSclos)$,
$\uI \mapsto \TAdS_{\cc}^{\flat}\uI$ (Definition \ref{def:Imod})
where $\TAdS_{\cc}^{\flat} = \gcyl(\TAdS_{\cc},\cdot)$.
The adjoint is taken 
relative to the nondegenerate $C^\infty$-bilinear pairing 
$\I^k(\MAdSclos)\times \I^k(\MAdSclos) \to C^\infty(\MAdSclos)$ 
induced by $\gcyl$. 
One has $\IG^2(\MAdSclos)=\I^2(\MAdSclos)$.
See \eqref{eq:OG}, \eqref{eq:IG}
for an equivalent definition of
\eqref{eq:gaugeintro} in terms of bases.
We note that these gauges are essentially
the same as those in \cite{Thesis,MinkowskiPaper},
and follow the concept of gauge fixing from \cite{RTgLa14,RTgLa18}.

With these definitions, the compositions
\begin{subequations}\label{eq:SHSK}
\begin{align}
\OmegaG^k(\MAdSclos) \hookrightarrow 
\Omega^k(\MAdSclos) &\xrightarrow{\,\ddR\,} \Omega^{k+1}(\MAdSclos)
\twoheadrightarrow \Omega^{k+1}(\MAdSclos)/\OmegaG^{k+1}(\MAdSclos)
	\label{eq:SHSK_dR}
\\
\IG^{k+1}(\MAdSclos) \hookrightarrow 
\I^{k+1}(\MAdSclos) &\xrightarrow{\,\;\dI\;\,} \I^{k+2}(\MAdSclos)
\twoheadrightarrow \I^{k+2}(\MAdSclos)/\IG^{k+2}(\MAdSclos)
	\label{eq:SHSK_I}
\end{align}
\end{subequations}
are linear symmetric hyperbolic first order differential 
operators on \smash{$\MAdSclos$} with time function $\tau$.
In Lemma \ref{lem:dRSHS}, \ref{lem:dISHS}
they are written as matrix differential operators.

Let $\MAdSfutclos=\MAdSclos\cap\{\tau\ge0\}$.
We denote by $\I^{k}(\MAdSfutclos)$ the sections
of the bundle underlying $\I^{k}(\MAdSclos)$ over $\MAdSfutclos$,
and analogously for $\Omega^k(\MAdSfutclos)$ and \eqref{eq:gaugeintro}.

The $k=1$ instance of \eqref{eq:SHSK} is used in Theorem \ref{thm:main}:
We will consider solutions of
the linearized Einstein equations \eqref{eq:MC12lin} on $\MAdSfutclos$
that satisfy the gauge fixing condition
$\uo \in \OmegaG^1(\MAdSfutclos) \otimes\KilAdS$,
%
which are ten pointwise conditions on the orthonormal frame
and connection. 
%
By \eqref{eq:SHSK} and $\IG^2(\MAdSfutclos)=\I^2(\MAdSfutclos)$, 
the necessary subsystem obtained
by solving \eqref{eq:MC12lin} modulo 
$\OmegaG^2(\MAdSfutclos) \otimes\KilAdS$ respectively $\IG^3(\MAdSfutclos)$
is symmetric hyperbolic.

The $k=2$ instance is used in Corollary \ref{cor:main}
to show constraint propagation.

The boundary matrix \cite{Rauch} of these symmetric hyperbolic systems
is given by contracting the principal part with 
the outer normal of $\confinf$. 
The signature of the boundary matrix
of \eqref{eq:SHSK_dR} respectively \eqref{eq:SHSK_I} is
given by the signs of:
\begin{align}
\label{eq:cc}
\renewcommand{\arraystretch}{1.1}
\setlength{\arraycolsep}{8pt}
\begin{array}{c|ccccc}
 & k=1 & k=2  \\
\hline
\eqref{eq:SHSK_dR}
& \cc & \cc  \\
\eqref{eq:SHSK_I}
& \cc-1,\,\cc-\frac12,\,\cc,\,\cc+\frac12,\,\cc+1 
	& \cc-\frac12,\,\cc,\,\cc+\frac12
\end{array}
\end{align}
see Lemma \ref{lem:dRSHS}, \ref{lem:dISHS}.
In the case of \eqref{eq:SHSK_dR} each sign occurs three times;
in the case of \eqref{eq:SHSK_I} each sign occurs twice,
e.g.~for $k=1$ and $\cc=\frac34$ the signs
in the table are ${-}{+}{+}{+}{+}$ and the signature
of the boundary matrix is ${-}{-}{+}{+}{+}{+}{+}{+}{+}{+}$.

This mandates $\cc\in(\frac12,1)$.
Then for $k=1$ the signature is ${+}{+}{+}$ for \eqref{eq:SHSK_dR}
and ${-}{-}{+}{+}{+}{+}{+}{+}{+}{+}$ for \eqref{eq:SHSK_I},
requiring the two boundary conditions described in \eqref{eq:BCintro};
for $k=2$ the signature is ${+}{+}{+}$ for \eqref{eq:SHSK_dR}
and ${+}{+}{+}{+}{+}{+}$ for \eqref{eq:SHSK_I},
allowing one to prove constraint propagation.
Further, for these values of $\cc$ the boundary is non-characteristic \cite{Rauch}, meaning that the boundary matrix is invertible.

We do not use $\cc=\frac12$, 
which is degenerate from our perspective, because 
the boundary is characteristic \cite{Gues}, meaning the
boundary matrix is not invertible.

The system \eqref{eq:SHSK_I} is different
from the symmetric hyperbolic system in \cite[Section 4.3]{HLSW}
(denoted $\text{Evol}'E$, $\text{Evol}'H$),
which is there used to prove local well-posedness,
and for which the boundary is characteristic, see also Remark \ref{rem:HLSW}.
\step
\textbf{Dissipative boundary conditions.}
For any boundary point $p\in\confinf$ let 
$\I^2|_{p}$ be the fiber of $\I^2(\MAdSclos)$ at $p$.
In Theorem \ref{thm:main} we require that the Weyl curvature
$\uI$ of the solution satisfy a boundary condition of the form
\begin{equation}\label{eq:BCintro}
\pi_p(\uI|_p) = 0 
\end{equation}
The map $\pi_p:\I^2|_p\to\I^2|_p$ is a rank two projection
and is equivariant under $\SO(2)$-rotations of the equator that stabilize $p$.
Using $\I^2|_p = (\I^2_+|_p \oplus \I^2_-|_p)_{\R}$
with $\I^2_\pm|_p$ the fiber of $\I^2_{\pm}(\MAdSclos)$ at $p$,
%
the map $\pi_p$ projects onto the helicity $+2$ 
representation%
\footnote{
Choose a positively oriented 
$\gcyl$-orthonormal basis $\p_\tau,\p_{\xi^4},v,w$ of 
$T_p\MAdSclos$ 
with $v,w$ tangential to the equator.
An element has helicity $\pm 2$ if under $\SO(2)$ rotations that map 
$\p_\tau\mapsto\p_\tau$, 
$\p_{\xi^4}\mapsto \p_{\xi^4}$, 
$v \mapsto \cos(\phi)v - \sin(\phi)w$, 
$w \mapsto \sin(\phi)v +\cos(\phi)w$
it is multiplied by $e^{\pm 2i\phi}$.}
of $\SO(2)$ in $\I^2_+|_p$,
and the helicity $-2$ representation in $\I^2_-|_p$.

In Lemma \ref{lem:IBC} we give an equivalent, explicit
definition of $\pi_p$ and show that the boundary matrix
of \eqref{eq:SHSK_I} is positive definite on 
$\ker(\pi_p)$.
The boundary condition \eqref{eq:BCintro} corresponds to \cite[Eq.~9]{HLSW},
and is there also referred to as 'optimally dissipative'.
Further it is maximally nonnegative \cite{Rauch,Schochet}.

\begin{remark}[Relation to Friedrich's conformal field equations]
\label{rem:Friedrich}
Friedrich \cite{FriedrichAdS1994} introduced
a formulation of the Einstein equations in terms of an 
orthonormal frame, connection and Weyl curvature for a conformally
rescaled metric $g'=C^2g$,
where $C$ is a smooth conformal factor and $g'$ a smooth metric\footnote{
Friedrich denotes the conformal factor by $\Omega$ (here $C$);
the physical metric by $\tilde{g}$ (here $g$);
the conformally rescaled metric by $g$ (here $g'$).
Friedrich uses the signature ${+}{-}{-}{-}$.
}. 
The physical spacetime is given by the domain $C>0$ and the metric $g$, 
the boundary of the physical domain is the zero locus $C=0$.
Locally near the initial hypersurface, 
a gauge based on conformal geodesics is introduced.
In this gauge,
the conformal factor $C$ is known a priori
and given explicitly in terms of the initial data;
and the Einstein equations reduce to a quasilinear symmetric
hyperbolic system that is regular up to and including along
the physical boundary $C=0$.
This allows Friedrich to prove local existence of
solutions by invoking standard results for initial
boundary value problems \cite{Gues}.
Our approach is different:
\begin{itemize}
\item 
We do not use a conformally rescaled metric
(however our approach may be used to 
obtain regularity properties of 
$(\xi^4)^2g$ along $\confinf$, see Remark \ref{rem:confmetric}).
A key point of our approach is that the orthonormal frame 
and connection for the physical metric $g$ 
are given by elements in the space \eqref{eq:OmegaK}:
the structure of the Killing vector fields near $\confinf$
constrains the behavior of the 
frame and connection near $\confinf$.
No such object appears in Friedrich's approach.
\item 
In our approach the conformal boundary is the fixed
locus $\confinf$, 
and this does not require gauge fixing conditions.
In particular we do not use conformal geodesics.
This leaves flexible gauge freedom near the boundary.
For example, in Friedrich's approach the orthonormal frame and connection
satisfy transport equations along a vector field that is tangential 
to the boundary.
In our approach, such transport equations would be obtained by choosing
$\cc=0$ in \eqref{eq:TVFintro},
however we use the gauge freedom to choose $\cc>0$,
and thus obtain transport equations along a vector field
that points out of the boundary, leading to a damping term.
\item 
Our approach is tailored to study the long-time behavior of solutions.
The gauges in \cite{FriedrichAdS1994} were used 
to study local well-posedness, but not the long-time behavior of solutions
(we note that in the case of pure AdS, 
the conformal geodesics only cover $[0,\pi)\times S^3_+$ of
the spacetime, and infinitely many reparametrizations
are needed to cover the whole spacetime
\cite[p154]{FriedrichAdS1994}).
\end{itemize}
\end{remark}
\textbf{Main theorem.}
For $\tau_*\ge0$ let 
\begin{equation*}
\MAdSfutclos = \MAdSclos\cap\{\tau\ge0\}
\qquad
\MAdS_{\tau_*} = \MAdS\cap\{\tau = \tau_*\}
\end{equation*}
We denote by $\I^k(\MAdSfutclos)$ 
the module of smooth sections on $\MAdSfutclos$, 
of the (trivial) vector bundle underlying 
$\I^k(\MAdSclos)$; analogously for 
$\IG^k(\MAdSfutclos)$, 
$\Omega^k(\MAdSfutclos)$, 
$\OmegaG^k(\MAdSfutclos)$.
For $s\in\Z_{\ge0}$ and functions $f$ on $\MAdSfutclos$ we define the norms 
(they are actually seminorms, but we
refer to them as norms for simplicity)
$$
\|f\|_{\sH^s(\MAdS_{\tau_*})}^2
	= 
	\tsum_{s'=0}^{s}
	\tsum_{\nu_1,\dots,\nu_{s'}=0}^3 
	\tint_{\MAdS_{\tau_*}} | \Xn_{\nu_1} \cdots \Xn_{\nu_{s'}} f|^2\,\muS
$$
where $\muS$ is the standard volume form on the three-sphere, and where 
\begin{align}\label{eq:Xidef}
\Xn_0=\p_{\tau}\qquad
\Xn_j &= \textstyle L_{j4} - \sum_{\ell=1}^4 \xi^\ell L_{\ell j} \quad (j=1,2,3)
\end{align}
with $L_{ij}=\xi^i\p_{\xi^j}-\xi^j\p_{\xi^i} $ 
the rotation vector fields on the three-sphere.
The vector fields \eqref{eq:Xidef} span the tangent
space at every point on $\MAdSclos$, and $[\Xn_\mu,\Xn_\nu]=0$.
The norms for elements in 
$\Omega^k(\MAdSfutclos)\otimesRR\KilAdS$ and $\I^k(\MAdSfutclos)$ are defined
analogously, using bases that are regular on the closure $\MAdSclos$, 
see Definition \ref{def:norms}.

\begin{theorem}\label{thm:main}
For all $\cc\in (\smash{\tfrac12},1)$ and all 
\begin{align}\label{eq:uF}
\begin{aligned}
\uo\oplus \uI \;\in\; (\OmegaG^1(\MAdSfutclos)\otimesRR\KilAdS) \oplus \I^2(\MAdSfutclos)\\
\Fo\oplus \FI \;\in\; (\Omega^2(\MAdSfutclos)\otimesRR\KilAdS) \oplus \I^3(\MAdSfutclos)
\end{aligned}
\end{align}
\textbf{if} 
\begin{subequations}\label{eq:MainSHSBC}
\begin{align}
\dlAdS (\uo) - \inj(\uI) 
	&= \Fo \mod \OmegaG^2(\MAdSfutclos)\otimesRR\KilAdS
	\label{eq:MainSHS1}\\
\dI(\uI) &=  \FI \mod \IG^3(\MAdSfutclos)
	\label{eq:MainSHS2} \\
\pi_{p}(\uI|_p) &= 0\;\;\;\;\;\; 
	\forall\ p\in\confinf\cap\MAdSfutclos
	\label{eq:MainBC}
\end{align}
\end{subequations}
\textbf{then} 
for all $\ss,\sp\in\Z_{\ge0}$ and all $\tau\ge0$:
\begin{subequations}
\begin{align}
&\|\uI\|_{\sH^{\ss}(\MAdS_{\tau})}
\lesssim_{\cc,\ss,\sp}
(1+\tau)^{-\frac\sp2} \|\uI\|_{H^{\ss+\sp}(\MAdS_{0})}\nonumber\\
&\qquad\qquad
+(1+\tau)^{-\frac\sp2}
\tsum_{a=0}^{\sp}
\tint_0^{\max\{1,\tau\}} (1+\tau')^{\frac{\sp-a}{2}} \|\FI\|_{\sH^{\ss+a}(\MAdS_{\tau'})}d\tau'
	\label{eq:mainuI}\\
&\|\uo\|_{\sH^{\ss+1}(\MAdS_{\tau})}
\lesssim_{\cc,\ss}
e^{-\frac{1}{64} \tau}\|\uo\|_{H^{{\ss+1}}(\MAdS_{0})} \nonumber\\
&\qquad\qquad 
+
\tint_{0}^{\max\{1,\tau\}} e^{-\frac{1}{64}(\tau-\tau')} 
	(\|\uI\|_{\sH^{{\ss+1}}(\MAdS_{\tau'})}+\|\Fo\|_{\sH^{{\ss+1}}(\MAdS_{\tau'})})d\tau' \label{eq:mainu0}
\end{align}
\end{subequations}
\end{theorem}

The notation $X\lesssim_{a_1,\dots,a_k} Y$ means \cite[p.xiv]{tao} that
there exists a constant $C(a_1,\dots,a_k)>0$ depending only on 
$a_1,\dots,a_k$ such that $X\le C(a_1,\dots,a_k)Y$.

The assumption that \eqref{eq:uF} be
smooth on $\MAdSfutclos$ is made for convenience,
by continuity the same statement holds under weaker regularity assumptions.

Requiring $\uo\in\OmegaG^1(\MAdSfutclos)\otimesRR\KilAdS$
imposes ten pointwise gauge fixing conditions on the orthonormal frame and connection
(informally this corresponds to 4 diffeomorphisms and 6 orthonormal frame transformations).
%
The symmetric hyperbolic system \eqref{eq:MainSHS1}, \eqref{eq:MainSHS2} is 
necessary for the linearized Einstein equations \eqref{eq:MC12lin}.
We do not use the remaining equations (constraints) to prove the estimates. 

The proof of Theorem \ref{thm:main} is in Section \ref{sec:proof}.
We give a sketch for $\Fo\oplus\FI=0$:
\begin{itemize}
\item 
Identifying $\I^2(\MAdSfutclos)$ with vector-valued functions
using the basis in Definition \ref{def:Ibasis}, 
the linear operator in \eqref{eq:MainSHS2},
multiplied by a suitable positive function, has the form
(sum over $\mu=0\dots3$)
\begin{align} \label{eq:SHSI}
A^\mu \Xn_\mu + L
\end{align}
Here $A^\mu,L$ are 10-by-10 matrices 
whose entries are smooth on $\MAdSfutclos$,
with $A^\mu$ symmetric and $\one \lesssim_{\cc} A^0 \lesssim_{\cc} \one$.
A key property is (Lemma \ref{lem:Iprop})
\begin{align*}
\div_{\muCyl}(A^\mu \Xn_\mu) - (L + L^T) \;\lesssim_{\cc}\;  - \xi^4 \one
\end{align*}
where $\muCyl$ is the product measure on $\R\times S^3$.
With \eqref{eq:MainBC} this yields
\begin{equation}\label{eq:keylp}
\tint_{\MAdS_{\tau}} |\uI|^2 \,\muS 
+ \tint_{\tau_0}^{\tau} \big(\tint_{\MAdS_{\tau'}} \xi^4 |\uI|^2 \,\muS\big)d\tau'
\;\lesssim_{\cc}\; \tint_{\MAdS_{\tau_0}} |\uI|^2 \,\muS 
\end{equation}
for $\tau\ge\tau_0\ge0$.
This shows the $\ss=\sp=0$ case of \eqref{eq:mainuI} (with $\FI=0$).
We explain how the $\ss=0$, $\sp=1$ estimate is derived:
Integrating \eqref{eq:keylp},
\begin{align}\label{eq:sketchprf1}
\tau\tint_{\MAdS_{\tau}} |\uI|^2 \,\muS 
\;\lesssim_{\cc}\; 
\int_{0}^{\tau}\big(\tint_{\MAdS_{\tau_0}} |\uI|^2 \,\muS \big) d\tau_0
\end{align}
An integration by parts argument shows that
\begin{equation}\label{eq:sph}
\tint_{\MAdS_{\tau_0}} |\uI|^2 \,\muS 
\lesssim_{\cc} 
\tint_{\MAdS_{\tau_0}} \xi^4 
(|\uI|^2+|\psi S \uI|^2) \,\muS
\end{equation}
where $S$ is the scaling vector field (radial derivative)
and where the cutoff $\psi$ is nonzero only near $\confinf$.
For $\cc\in(\frac12,1)$ 
the matrix $A^\mu\Xn_\mu(-\xi^4)$ is invertible near $\confinf$,
see \eqref{eq:cc}.
This can be used to show 
$|\psi S\uI|\lesssim_\psi |\uI|+|\p_{\tau}\uI|+|\slashed{\nabla}\uI|$
where $\slashed{\nabla}$ stands for spherical derivatives 
(i.e.~tangential to level sets of $\xi^4$). 
Together with \eqref{eq:sketchprf1} and \eqref{eq:sph} this yields
\begin{equation}\label{eq:xxx}
\tau\tint_{\MAdS_{\tau}} |\uI|^2 \,\muS 
\lesssim_{\cc}
\int_{0}^{\tau}\big(\tint_{\MAdS_{\tau_0}}
 \xi^4  (|\uI|^2+|\p_\tau \uI|^2 +|\slashed\nabla \uI|^2) \,\muS\big)  d\tau_0
\end{equation}
The estimate \eqref{eq:keylp} also holds
for $\uI$ replaced by $\p_\tau\uI$ and $\slashed\nabla \uI$,
by invariance of AdS and the gauge and boundary conditions under $\tau$-translation 
and $\SO(3)$-rotations that fix the north pole $(0,0,0,1)\in S^3_+$.
Thus the right side of \eqref{eq:xxx}
is bounded by \smash{$\|\uI\|_{\sH^1(\MAdS_0)}^2$}.
With \eqref{eq:keylp} this yields
\begin{equation}\label{eq:s=0sp=1}
\tint_{\MAdS_{\tau}} |\uI|^2 \,\muS 
\lesssim_{\cc}
\tfrac{1}{1+\tau}\|\uI\|_{\sH^1(\MAdS_0)}^2
\lesssim_{\cc}
\tfrac{1}{1+\tau}\|\uI\|_{H^1(\MAdS_0)}^2
\end{equation}
where,
in the last step, we use the equation to eliminate $\tau$-derivatives.
This shows the $\ss=0$, $\sp=1$ case of \eqref{eq:mainuI} (with $\FI=0$).
The estimates for general $\ss,\sp$ follow similarly,
near the north pole we control the derivatives using 
differential operators whose commutators
with \eqref{eq:SHSI} have a good sign (Lemma \ref{lem:Iprop}).
Our proof has overlap with \cite{HLSW}, see Remark \ref{rem:HLSW}.
\item 
Using our dgLa and gauges we obtain
rather simple equations for $\uo$:
Expanding $\uo = \sum_{\ell=1}^{10}\omega_\ell \otimes \KilEl_\ell$ as in \eqref{eq:u0expand},
the equation \eqref{eq:MainSHS1} consists of ten
decoupled inhomogeneous equations, 
one for every $\omega_1,\dots,\omega_{10}$.
Identifying $\OmegaG^1(\MAdSfutclos)$ with vector-valued functions
using the basis in Definition \ref{def:Omegabasis}, 
the equation for $\omega_\ell$ is the damped transport equation
$(\TAdS_{\cc} + \cc) \omega_\ell = f_\ell$
where $\TAdS_{\cc}$ is the timelike vector field \eqref{eq:TVFintro}
and the inhomogeneity $f_\ell$ is determined by $\uI$.
We use this to show that the $\omega_\ell$ decay as fast as $\uI$.
This requires estimating jointly $\omega_\ell$
and its first derivatives, see Remark \ref{eq:L2}.
\end{itemize}
\begin{remark}[Relation to \cite{HLSW}]\label{rem:HLSW}
Theorem \ref{thm:main} shows decay of (gauge fixed) solutions
of the full linearized Einstein equations, that is, 
decay of orthonormal frame (and hence the metric),
connection and Weyl curvature to AdS.
This is an improvement over \cite{HLSW}, where only decay of the
Weyl curvature was shown.
Our proof of the decay estimates for
the Weyl curvature has overlap with \cite{HLSW}:
\eqref{eq:keylp} corresponds to 
\cite[Proposition 5.6 and (1), (2) of Theorem 1.1]{HLSW},
which is there obtained using the Bel Robinson tensor;
\eqref{eq:sph} corresponds to the Hardy-type inequality \cite[Lemma 5.4]{HLSW};
our \eqref{eq:s=0sp=1} and \eqref{eq:mainuI} with $\ss=0$
roughly corresponds to \cite[Corollary 1.2]{HLSW}.
There are also notable differences:
\cite{HLSW} derive a symmetric hyperbolic system 
(denoted $\text{Evol}'E$, $\text{Evol}'H$), 
and use it to prove local well-posedness under dissipative
boundary conditions. 
However this symmetric hyperbolic system
has the spherically symmetric time-independent solutions
\begin{align*}
E_{\bar{r}\bar{r}}&=e(r) &
E_{AB} &= -\tfrac12\delta_{AB}e(r) &
E_{A\bar{r}} &= 0 \\
H_{\bar{r}\bar{r}}&=h(r)&
H_{AB} &= -\tfrac12\delta_{AB}h(r)&
H_{A\bar{r}} &= 0 
\end{align*}
where $e$ and $h$ are arbitrary smooth compactly supported functions\footnote{In fact, 
there are also time-dependent
smooth solutions with compact spatial support
whose higher derivatives grow polynomially in time.
The main observation needed to check this is
that $\text{Evol}'\mathscr{E}$, $\text{Evol}'\mathscr{H}$ of \cite{HLSW}
do not contain radial derivatives.}.
In particular \cite[Theorem 1.1 (estimates (2) and (3)) and Corollary 1.2]{HLSW}
are not consequences of $\text{Evol}'E$, $\text{Evol}'H$,
the remaining equations (constraints) are also needed to prove the theorem.
In our case, the symmetric hyperbolic system \eqref{eq:MainSHS2}
suffices to prove both local well-posedness and
the global decay estimates.
For solutions of this system the constraints propagate
(Corollary \ref{cor:main}), but the constraints are not
needed to prove the global decay estimates.
\end{remark}
Theorem \ref{thm:main} requires that the solution be gauge fixed.
Nevertheless it can be used to control solutions with general (i.e.~not gauge fixed) initial data.

Let $\MAdSclos_0=\MAdSclos\cap\{\tau=0\}$.
We denote by $\pbOmega^1(\MAdSclos_0)$ and $\pbI^2(\MAdSclos_0)$
the modules of sections along $\MAdSclos_0$ of the (trivial) vector bundles
underlying $\Omega^1(\MAdSclos)$ respectively $\I^2(\MAdSclos)$;
more precisely the pullback bundles are used.


\begin{corollary}\label{cor:main}
For all initial data and inhomogeneities
\begin{align*}
\udata_0\oplus \udata_{\I} 
&\;\in\; (\pbOmega^1(\MAdSclos_0)\otimesRR\KilAdS) \oplus \pbI^2(\MAdSclos_0) \\
\Fo\oplus \FI &\;\in\; (\Omega^2(\MAdSfutclos)\otimesRR\KilAdS) \oplus \I^3(\MAdSfutclos)
\end{align*}
\textbf{if}
\begin{enumerate}[label=\textnormal{({a\arabic*})}]
\item \label{item:lincon}
$\udata_0\oplus \udata_{\I}$ satisfies the 
linearized inhomogeneous constraint equations \eqref{eq:LinConstraints}.
\item \label{item:dF=0}
$\Fo\oplus \FI$ 
satisfies $\dlAdS(\Fo)+\inj(\FI) = 0$, $\dI(\FI)=0$.
\item \label{item:comp}
There exists $\cc\in (\frac12,1)$
such that for every $N\in\Z_{\ge0}$:\\
$\udata_{\I}$ and $\FI$ 
satisfy the
N-th corner condition \eqref{eq:compcond}.

\end{enumerate}
\textbf{then} there exists a solution 
\begin{align*}
\uo\oplus \uI \in (\Omega^1(\MAdSfutclos)\otimesRR\KilAdS) \oplus \I^2(\MAdSfutclos)
\end{align*}
of the initial boundary value problem 
\begin{align}\label{eq:IBVP}
\begin{aligned}
\dlAdS (\uo) - \inj(\uI) &= \Fo
	&\uo|_{\tau=0} &= \udata_0
	& \\
\dI(\uI) &=  \FI
	&\;\;\uI|_{\tau=0} &= \udata_{\I} 
	&\;\;\pi_{p}(\uI|_p) &= 0\;\;
		\forall p\in\confinf\cap\MAdSfutclos
\end{aligned}
\end{align}
such that for all $\ss,\sp\in\Z_{\ge0}$ and all $\tau\ge0$:
\begin{subequations}
\begin{align}
\|\uI\|_{\sH^{\ss}(\MAdS_{\tau})}
&\lesssim_{\cc,\ss,\sp}
(1+\tau)^{-\frac\sp2} \|\udata_\I\|_{H^{\ss+\sp}(\MAdS_{0})}
\label{eq:uIcor}\\
&+
(1+\tau)^{-\frac\sp2} \tsum_{a=0}^{\sp}
\tint_0^{\max\{1,\tau\}} (1+\tau')^{\frac{\sp-a}{2}} \|\FI\|_{\sH^{\ss+a}(\MAdS_{\tau'})}d\tau' 
\nonumber\\
\|\uo\|_{\sH^{\ss+1}(\MAdS_{\tau})}
&\lesssim_{\cc,\ss,\sp}
e^{-\frac{1}{64} \tau}\|\udata_0\|_{H^{\ss+1}(\MAdS_{0})}
\label{eq:uocor} \\
&+
\tint_{0}^{\max\{1,\tau\}} 
e^{-\frac{1}{64}(\tau-\tau')}
\|\Fo\|_{\sH^{\ss+1}(\MAdS_{\tau'})}d\tau'
\nonumber\\
&+
(1+\tau)^{-\frac\sp2}\|\udata_{\I}\|_{H^{(\ss+1)+\sp}(\MAdS_{0})}
\nonumber\\
&+
(1+\tau)^{-\frac\sp2}
\tsum_{a=0}^{\sp}
\tint_0^{\max\{1,\tau\}} (1+\tau')^{\frac{\sp-a}{2}} \|\FI\|_{\sH^{(\ss+1)+a}(\MAdS_{\tau'})}d\tau'\nonumber
\end{align}
\end{subequations}
Moreover, the corner conditions \eqref{eq:compcond}
hold for all $\cc\in (0,1)$ and $N\in\Z_{\ge0}$.
\end{corollary}

The left most equations in \eqref{eq:IBVP} may be written as 
$\dgAdS(\uo\oplus\uI) = \Fo\oplus\FI$
and \ref{item:dF=0} may be written as $\dgAdS(\Fo\oplus\FI)=0$,
see \eqref{eq:linMCgx}.

The conditions \ref{item:lincon}, \ref{item:dF=0}, \ref{item:comp}
are necessary for solvability of \eqref{eq:IBVP}
by, respectively,   
Remark \ref{rem:lincon}, 
the fact that $\dgAdS$ is a differential,
and Lemma \ref{lem:neccomp}.

The proof of Corollary \ref{cor:main} is in Section \ref{sec:proof}.
In the special case when the data $\udata_0$ is gauge fixed
(i.e.~in $\pbOmegaG^1(\MAdSclos_0)\otimesRR\KilAdS$),
the corollary follows immediately from Theorem \ref{thm:main},
standard well-posedness theorems for 
symmetric hyperbolic systems 
with non-characteristic boundary \cite[Theorem A1]{Schochet}
and constraint propagation.
But Corollary \ref{cor:main} does not require
that $\udata_0$ be gauge fixed,
the proof decomposes $\udata_0$ into a gauge fixed 
part and non-gauge fixed part that is treated separately.
\step
\textbf{Acknowledgement.}
I thank Georgios Moschidis for discussions about AdS and the 
formulation from \cite{MinkowskiPaper} that initiated this project.
I thank Michael Reiterer for discussions related to this project.
\step
\textbf{AI statement.}
Figure \ref{fig:AdSCylinder} was generated using AI.
After finishing the paper, I ran a check
using Claude Anthropic, it only found typos and I corrected them.

\section{A differential graded Lie algebra for \\ 
linear and nonlinear perturbations of AdS} \label{sec:dgLa}

We introduce an equivalent reformulation of the Einstein 
equations with $\Lambda<0$, 
in terms of a Maurer-Cartan equation in a differential graded Lie algebra. 

\subsection{Definition of the dgLa}\label{sec:dgls}

We define the dgLa $\gxAdS(\MAdSclos)$.
Its underlying complex has the form
\smallstep
\begin{center}
\begin{tikzpicture}[node distance = 10mm and 9mm, auto]
  \node (a0) {$\lAdS^0(\MAdSclos)$};
  \node (a1) [right=of a0] {$\lAdS^1(\MAdSclos)$};
  \node (a2) [right=of a1] {$\lAdS^2(\MAdSclos)$};
  \node (a3) [right=of a2] {$\lAdS^3(\MAdSclos)$};
  \node (a4) [right=of a3] {$\lAdS^4(\MAdSclos)$};
  \node (b1) [below=of a1] {$\I^2(\MAdSclos)$};
  \node (b2) [below=of a2] {$\I^3(\MAdSclos)$};
  \node (b3) [below=of a3] {$\I^4(\MAdSclos)$};
  \draw[->] (a0) to node[above] {\footnotesize $\dlAdS$} (a1);
  \draw[->] (a1) to node[above] {\footnotesize $\dlAdS$} (a2);
  \draw[->] (a2) to node[above] {\footnotesize $\dlAdS$} (a3);
  \draw[->] (a3) to node[above] {\footnotesize $\dlAdS$} (a4);
  \draw[->] (b1) to node[above] {\footnotesize $\dI$} (b2);
  \draw[->] (b2) to node[above] {\footnotesize $\dI$} (b3);
  \draw[->] (b1) to node[midway,yshift=-5pt,black] {\footnotesize $-\inj$} (a2);
  \draw[->] (b2) to node[midway,yshift=-5pt,black] {\footnotesize $\inj$} (a3);
  \draw[->] (b3) to node[midway,yshift=-5pt,black] {\footnotesize $-\inj$} (a4);
\end{tikzpicture}
\end{center}
\smallstep

\noindent where $\lAdS^k(\MAdSclos)=\Omega^k(\MAdSclos)\otimesR\KilAdS$.
We introduce the first line in Section \ref{sec:line1};
the second line in Section \ref{sec:line2};
and the chain map $\inj$ in Section \ref{sec:inj}.


The constructions in this section will be made on the closure $\MAdSclos$.
However they are local and can thus also be made
on sufficiently nice subsets of $\MAdSclos$.
Further we note that they could also be made on the whole cylinder $\R\times S^3$.

The dgLa $\gxAdS(\MAdS)$, defined on the interior $\MAdS$, 
is isomorphic
to a so-called twist of the dgLa in \cite{RTgLa14,RTgLa18}.
This isomorphism is explained in Remark \ref{rem:dglaiso}
and motivates various definitions and statements in this section.
We show in Section \ref{sec:RicMC} that the Maurer-Cartan equation in
this dgLa is equivalent to \eqref{eq:Ric}.

This section parallels \cite[Section 3.3]{Thesis} and \cite[Section 2.2]{MinkowskiPaper}, where a similar dgLa was defined to study
asymptotics of perturbations of Minkowski spacetime.

\step
Here and below,
unless stated otherwise,  
Greek indices run over $0,1,2,3$;
Latin indices run over $1,2,3$;
and we sum over repeated indices.

\subsubsection{Ten copies of the de Rham complex}\label{sec:line1}

The Lie algebra of conformal Killing fields on the
cylinder $\R\times S^3$ with conformal metric $[\gcyl]$ 
has dimension 15. It is spanned by the vector fields
\begin{align}\label{eq:confkil}
\begin{aligned}
&\p_{\tau} \\
&L_{ij} = \xi^i\p_{\xi^j}-\xi^j\p_{\xi^i} 
	&& 1\le i,j\le4\\
&P_i = \cos(\tau)\xi^i \p_{\tau} + \sin(\tau) \tsum_{\ell=1}^4 \xi^\ell L_{\ell i}
	&& 1\le i\le4\\
&P_i' = \sin(\tau)\xi^i \p_{\tau} - \cos(\tau) \tsum_{\ell=1}^4 \xi^\ell L_{\ell i}
	&& 1\le i\le4
\end{aligned}
\end{align}
The Lie algebra of Killing fields for $\gAdS$ is
the ten-dimensional sub Lie algebra 
\begin{align}\label{eq:KilBasis}
\KilAdS = 
\SPAN_{\R}\{
\p_\tau,L_{23},L_{31},L_{12}, P_1,P_2,P_3,P_1',P_2',P_3'
\}
\end{align}
The ten elements in \eqref{eq:KilBasis} are an $\R$-basis of $\KilAdS$.
Each Killing field for AdS is smooth on $\MAdSclos$; 
$2\pi$-periodic in $\tau$;
and tangential to $\confinf$, which follows from 
\begin{align}
\label{eq:KilAdSTang}
\begin{aligned}
&\p_\tau(\xi^4)=0\;,\;\;
L_{23}(\xi^4)=0\;,\;\;
L_{31}(\xi^4)=0\;,\;\;
L_{12}(\xi^4)=0\;,\;\;\\
&P_i(\xi^4) = -\sin(\tau)\xi^i\xi^4\;,\;\;
P_i'(\xi^4) =  \cos(\tau)\xi^i\xi^4\qquad (i=1,2,3)
\end{aligned}
\end{align}

Recall that $\Omega(\MAdSclos)$ are the smooth differential forms on $\MAdSclos$.
Let $\Der^k(\Omega(\MAdSclos))$ be the space of 
degree $k$ derivations of $\Omega(\MAdSclos)$, 
given by all $\R$-linear maps
$\Omega(\MAdSclos)\to\Omega(\MAdSclos)$ that restrict to
$\Omega^{k'}(\MAdSclos)\to\Omega^{k'+k}(\MAdSclos)$ for all $k'$,
and that satisfy the Leibniz rule with signs.
\begin{definition}\label{def:ldef}
Define $\lAdS(\MAdSclos) = \oplus_{k=0}^4\lAdS^k(\MAdSclos)$
where 
\[ 
\lAdS^k(\MAdSclos) = \Omega^k(\MAdSclos) \otimesR \KilAdS
\]
This is a graded $\Omega(\MAdSclos)$-module where the module multiplication 
is given by 
\begin{equation}\label{eq:lmod}
\omega(\omega'\otimes\zeta) = (\omega\wedge\omega') \otimes\zeta
\end{equation}
for all $\omega,\omega'\in\Omega(\MAdSclos)$ and $\zeta\in\KilAdS$.
Define the operations
\begin{align}\label{eq:operations_l}
\begin{aligned}
\dlAdS&:\; \lAdS^k(\MAdSclos) \to \lAdS^{k+1}(\MAdSclos) \\
[{\cdot},{\cdot}]_{\lAdS}&:\; \lAdS^k(\MAdSclos)\times \lAdS^{k'}(\MAdSclos) 
		\to \lAdS^{k+k'}(\MAdSclos) \\
\anchorlAdS&:\; \lAdS^k(\MAdSclos) \to \Der^k(\Omega(\MAdSclos))
\end{aligned}
\end{align}
where $\dlAdS$ is $\R$-linear,
$[{\cdot},{\cdot}]_{\lAdS}$ is $\R$-bilinear,
and $\anchorlAdS$ is $\R$-linear, by 
\begin{align}
\dlAdS(\omega\otimes \KilEl) 
	&= (\ddR\omega)\otimes \KilEl \label{eq:dldef}\\
[\omega\otimes \KilEl,\omega'\otimes \KilEl']_{\lAdS}
	&= \omega\wedge\omega' \otimes [\KilEl,\KilEl']
	+ \omega\wedge(\Lie_{\KilEl}\omega')\otimes \KilEl'
	- (\Lie_{\KilEl'}\omega)\wedge\omega'\otimes \KilEl
	\label{eq:llbracket}
	\\
\anchorlAdS(\omega\otimes \KilEl)(\omega') 
	&= \omega \wedge(\Lie_{\KilEl}\omega')
	\label{eq:anchorLdef}
\end{align}
for all $\omega,\omega'\in\Omega(\MAdSclos)$ and $\KilEl,\KilEl'\in\KilAdS$.
Here $\ddR$ denotes the de Rham differential,
$\Lie$ denotes the Lie derivative, 
and $[\KilEl,\KilEl']$ uses the Lie bracket in $\KilAdS$.
\end{definition}
The operations $\dlAdS$, $[\cdot,\cdot]_{\lAdS}$, $\anchorlAdS$
are called differential, bracket and anchor, respectively,
and satisfy various algebraic identities stated in the next lemma.

The module $\lAdS^k(\MAdSclos)$ is the module of sections
of a (trivial) smooth vector bundle on $\MAdSclos$
that we denote by $\lAdS^k$.
For sufficiently nice subsets $U\subset \MAdSclos$ we denote
by $\lAdS^k(U)$ the module of sections of $\lAdS^k$ over $U$.

We denote by $\lAdS_{\C}(\MAdSclos) = \Omega_{\C}(\MAdSclos)\otimesR\KilAdS$ 
the complexification of $\lAdS(\MAdSclos)$, where 
$\Omega_{\C}(\MAdSclos)$ are the complex differential forms.

\begin{lemma}
The operations $(\dlAdS,[\cdot,\cdot]_{\lAdS},\anchorlAdS)$ in \eqref{eq:operations_l}
satisfy the axioms of a differential graded Lie algebroid over the
de Rham complex, concretely:
\begingroup
\allowdisplaybreaks
\begin{subequations}\label{eq:l_axioms}
\begin{align}
&\dlAdS\circ\dlAdS=0\label{eq:dgdifferential_l}\\
&\dlAdS(\omega u) = (\ddR\omega)u + (-1)^{\degomega} \omega \dlAdS u\label{eq:dgmodule_l}\\
&\dlAdS[u,v]_{\lAdS} = [\dlAdS u,v]_{\lAdS} + (-1)^{\degu}[u,\dlAdS v]_{\lAdS}\label{eq:dgbracket_l}\\
&[u,\omega v]_{\lAdS} = \anchorlAdS(u)(\omega)v + (-1)^{\degomega \degu}\omega[u,v]_{\lAdS}\label{eq:anchorbracket_l}\\
&\anchorlAdS(u)(\omega\wedge\omega') 
= \anchorlAdS(u)(\omega)\wedge\omega' + (-1)^{\degomega\degu} \omega\wedge \anchorlAdS(u)(\omega') \label{eq:anchorleib_l}\\
&\anchorlAdS(\omega u) = \omega\anchorlAdS(u) \label{eq:anchorlin_l}\\
&\anchorlAdS(\dlAdS u) = \ddR\circ \anchorlAdS(u)-(-1)^{\degu} \anchorlAdS(u)\circ\ddR\\
&\anchorlAdS([u,v]_{\lAdS}) = \anchorlAdS(u)\circ\anchorlAdS(v)-(-1)^{\degu\degv}\anchorlAdS(v)\circ\anchorlAdS(u) \\
&[u,v]_{\lAdS} = -(-1)^{\degu\degv}[v,u]_{\lAdS}\label{eq:bracketas_l}\\
&[u,[v,z]_{\lAdS}]_{\lAdS} +(-1)^{\degz(\degu+\degv)}[z,[u,v]_{\lAdS}]_{\lAdS} + (-1)^{\degu(\degv+\degz)}[v,[z,u]_{\lAdS}]_{\lAdS} = 0\label{eq:bracketjacobi_l}
\end{align}
\end{subequations}
\endgroup
for all 
$u\in\lAdS^{\degu}(\MAdSclos)$, 
$v\in\lAdS^{\degv}(\MAdSclos)$, 
$z\in\lAdS^{\degz}(\MAdSclos)$ and
$\omega\in \Omega^{\degomega}(\MAdSclos)$,
$\omega'\in \Omega^{\degomegap}(\MAdSclos)$.
\end{lemma}
\begin{proof}
This is a direct calculation analogous to \cite[proof of Lemma 19]{Thesis}.
\qed
\end{proof}

\subsubsection{The Weyl complex}\label{sec:line2}
We recall the
complex $\I(\MAdSclos)$ with differential $\dI$,
which was already defined \cite[Section 3.3.2]{Thesis},
see also \cite{MinkowskiPaper}.
The space $\I(\MAdSclos)$ and the differential $\dI$
will only depend on the conformally flat metric $[\gcyl]$;
recall that $\gcyl = -d\tau^{\otimes2}+\gS$.

For $s\in\R$ let $\dens{s}(\MAdSclos)$ be the module of sections of the $s$-density bundle on $\MAdSclos$,
where we use the convention in Remark \ref{rem:densityconv}.

Let 
$\Omega^2_\pm(\MAdSclos) = \{\omega\in\OmegaC^2(\MAdSclos) \mid 
\star_{[\gcyl]}\omega = \pm i\omega\}$ where 
$\star_{[\gcyl]}$ is the Hodge dual on two-forms
that is associated to the conformal metric $[\gcyl]$,
using the orientation on $\MAdSclos$ fixed in 
Remark \ref{rem:orientation}.
One has 
$\OmegaC^2(\MAdSclos)=\Omega^2_+(\MAdSclos)\oplus\Omega^2_-(\MAdSclos)$.
\begin{remark}[Density bundle]\label{rem:densityconv}
The fiber of $\dens{s}(\MAdSclos)$ at $p\in\MAdSclos$ is given by 
all $\mu:\Lambda^4(T_p\MAdSclos)\setminus\{0\}\to\R$
such that for all $\lambda\in\R\setminus\{0\}$ and $X\in \Lambda^4(T_p\MAdSclos)\setminus\{0\}$
one has 
$\mu(\lambda X) = |\lambda|^{\frac{s}{4}}\mu(X)$.
In this convention one integrates $4$-densities.
For a representative $g$ of $[\gcyl]$ we denote by
$\mu_{g}^{s}$ the associated density in $\dens{s}(\MAdSclos)$,
whose value at $p\in\MAdSclos$ is given by 
$\mu_{g}^s|_{p}(e_0\wedge\dots\wedge e_3)=1$ for any 
$g$-orthonormal basis $e_0,\dots,e_3$ of $T_p\MAdSclos$.
If $f\in C^\infty(\MAdSclos)$ is nowhere vanishing then 
$\mu^s_{f^2g} = |f|^s \mu_{g}^s$.
\end{remark}
\begin{remark}[Orientation]\label{rem:orientation}
The orientation on $S^3$ is fixed such that the volume form 
$\intermult_{\p_r}(d\xi^1\wedge d\xi^2\wedge d\xi^3\wedge d\xi^4)$
with $\p_{r} = \sum_{\ell=1}^4\xi^\ell \p_{\xi^\ell}$ is positive.
At the north pole $\xi=(0,0,0,1)$ this volume form
equals $-d\xi^1\wedge d\xi^2\wedge d\xi^3$. 
The orientation on $\MAdSclos\subset\R\times S^3$ 
is fixed such that
$d\tau\wedge\intermult_{\p_r}(d\xi^1\wedge d\xi^2\wedge d\xi^3\wedge d\xi^4)$
is positive.
\end{remark}
\begin{definition}\label{def:It}
Fix a representative $g$ of $[\gcyl]$ and let $e_\mu^g$
be a $g$-orthonormal frame of vector fields on $\MAdSclos$.
Define the following $C^\infty(\MAdSclos,\C)$-modules:
\begin{itemize}
\item 
$\It^2_{\pm}(\MAdSclos) \subset S^2(\Omega^2_{\pm}(\MAdSclos))$,
where $S^2$ is the symmetric tensor product over $C^\infty$,
is given by all $u$ that satisfy
$$
\eta^{\alpha\beta}\eta^{\mu\nu}u(e^g_{\alpha},e^g_{\mu},e^g_{\beta},e^g_{\nu}) = 0
$$
where $\eta^{\alpha\beta}=\eta_{\alpha\beta}$ are the components of the matrix $\diag(-1,1,1,1)$.
\item 
$\It^3_{\pm}(\MAdSclos)\subset \OmegaC^3(\MAdSclos)\otimesCinf\Omega^2_{\pm}(\MAdSclos)$
is given by all $u$ that satisfy
$$
\eta^{\alpha\beta}\eta^{\mu\nu}u(\,\cdot\,,e^g_{\alpha},e^g_{\mu},e^g_{\beta},e^g_{\nu})= 0
$$
\item 
$\It^4_{\pm}(\MAdSclos) = \OmegaC^4(\MAdSclos)\otimesCinf\Omega^2_{\pm}(\MAdSclos)$
\end{itemize}
They are independent of the chosen representative metric and orthonormal frame.
For $k=2,3,4$
define $\I^k_{\pm}(\MAdSclos) = \dens{-1}(\MAdSclos)\otimesCinf\It^k_{\pm}(\MAdSclos)$.
Define the real subspace 
\[ 
\I^k(\MAdSclos)= \left(\I^k_+(\MAdSclos)\oplus \I^k_-(\MAdSclos)\right)_{\R}
\]
given by all $\up\oplus\upbar$ with $\up\in\I^k_+(\MAdSclos)$,
where the bar denotes complex conjugation,
which maps $\I^k_\pm(\MAdSclos)\to \I^k_\mp(\MAdSclos)$.
Define
$\I(\MAdSclos) = \I^2(\MAdSclos)\oplus\I^3(\MAdSclos)\oplus\I^4(\MAdSclos)$.
\end{definition}

The module $\I^k(\MAdSclos)$ is the module of sections of a
(trivial) vector bundle on $\MAdSclos$, that we denote by $\I^k$.
The rank is $10,16,6$ when $k=2,3,4$.
For sufficiently nice subsets $U\subset \MAdSclos$
we denote by $\I^k(U)$ the module of smooth sections of $\I^k$ over $U$.
Analogously for $\I_\pm$.
Elements in $\I^2(\MAdSclos)$ satisfy the symmetry and 
traceless conditions (relative to $[\gcyl]$) of Weyl curvatures
(c.f.~Lemma \ref{lem:sigmagoodbasis}).
\begin{remark}[Sweedler notation]\label{rem:Sweedler}
Every element $u\in \I^k_{\pm}(\MAdSclos)$ can be written as a finite
sum of product elements, that is, 
$u=\tsum_{i=1}^n
\mu_i\otimes\omega_{i}\otimes\omega_i'$ for some $n\in\N$
and elements $\mu_i\in\dens{-1}(\MAdSclos)$, 
$\omega_i\in\OmegaC^k(\MAdSclos)$, $\omega_i'\in\Omega_{\pm}^2(\MAdSclos)$.
We abbreviate this sum by $u=\mu\otimes\omega\otimes\omega'$,
which is known as Sweedler notation.
\end{remark}
\begin{definition}\label{def:Imod}
Define the multiplication $\OmegaC^{p}(\MAdSclos)\times\I_{\pm}^{k}(\MAdSclos)\to \I_{\pm}^{p+k}(\MAdSclos)$ by 
\begin{equation}
\label{eq:multIP}
\nu u_{\pm} = \mu\otimes(\nu\wedge\omega)\otimes\omega'
\end{equation}
where $u_\pm=\mu\otimes\omega\otimes\omega'$ using
Sweedler notation in Remark \ref{rem:Sweedler};
it is easy to see from Definition \ref{def:It} that 
the right hand side of \eqref{eq:multIP}
indeed is in $\I_{\pm}^{p+k}(\MAdSclos)$.
Define the multiplication $\Omega^{p}(\MAdSclos)\times\I^{k}(\MAdSclos)\to \I^{p+k}(\MAdSclos)$ by 
$\nu (u_+\oplus u_-) = \nu u_+\oplus \nu u_-$.
\end{definition} 
\begin{remark}[Basis for $\I^2$]\label{rem:I2basis}
Let $\lambda^0,\lambda^1,\lambda^2,\lambda^3$ 
be a positively oriented frame of one-forms on $\MAdSclos$
that is conformally orthonormal relative to $\gcyl$.
Then 
\begin{equation}\label{eq:Epm}
e^a_{\pm} = \tfrac12(\lambda^0\wedge \lambda^a \pm i \lambda^b\wedge \lambda^c),
\qquad
(abc)\in\{(123),(231),(312)\}
\end{equation}
is a basis of $\Omega^2_\pm(\MAdSclos)$. 
Fix a nowhere vanishing density $\mu^{-1}\in\dens{-1}(\MAdSclos)$,
and fix a basis $h^1,\dots,h^5$ of the 
space of symmetric traceless 3-by-3 matrices with entries in $\R$.
Then a $C^\infty(\MAdSclos,\C)$-basis of $\I^2_\pm(\MAdSclos)$ is given by 
\begin{equation}\label{eq:Ipmbasis}
\mathbf{e}_{\pm}^{\ell} \;=\; 
h^{\ell}_{ij}\, \mu^{-1} \otimes e^i_\pm \otimes e^j_\pm
\qquad \ell=1,2,3,4,5
\end{equation}
A $C^\infty(\MAdSclos)$-basis of $\I^2(\MAdSclos)$
is then given by the elements 
$\mathbf{e}_{+}^{\ell}\oplus \mathbf{e}_{-}^{\ell}$,
$i\mathbf{e}_{+}^{\ell}\oplus (-i)\mathbf{e}_{-}^{\ell}$.
\end{remark}
\begin{definition}\label{def:dI}
Let $g$ be a representative of $[\gcyl]$, 
let $\nabla^g$ be its Levi-Civita connection,
and $\mu_g^{s}$ the $s$-density associated to $g$ 
(see Remark \ref{rem:densityconv}). 
Let $e^\mu$ be a frame of one-forms on $\MAdSclos$
with dual frame of vector fields $e_\mu$ (i.e.~$e^\mu(e_\nu)=\delta^\mu_\nu$).
Define the $\C$-linear maps 
\begin{align}\label{eq:dIpm}
\dIpm: \I^{k}_{\pm}(\MAdSclos)&\to\I^{k+1}_{\pm}(\MAdSclos)\,,
&
&\dIpm(u_\pm) 
	= e^\alpha \left( \mu_{g}^{-1} \otimes 
	 \nabla^{g}_{e_\alpha} (\mu_{g}^1\otimes u_{\pm} )\right)
\intertext{
This formula is to be understood as follows:
One has $\mu_{g}^1\otimes u_{\pm}\in \It_{\pm}^k(\MAdSclos)$
using the canonical isomorphism 
$\dens{1}(\MAdSclos)\otimesCinf\dens{-1}(\MAdSclos)\simeq C^\infty(\MAdSclos)$;
then the covariant derivative produces an element in 
$\It_{\pm}^k(\MAdSclos)$ (by \cite[Lemma 22]{Thesis});
then tensoring with $\mu_{g}^{-1}$ produces an element in $\I_{\pm}^{k}(\MAdSclos)$;
then multiplication with the one-form $e^\alpha$, using \eqref{eq:multIP},
produces an element in $\I_{\pm}^{k+1}(\MAdSclos)$.
Define the $\R$-linear map}
\dI: \I^{k}(\MAdSclos)&\to\I^{k+1}(\MAdSclos)\,,
&&
\dI(\up \oplus \um) = \dIp(\up) \oplus \dIm(\um)\nonumber
\end{align}
\end{definition}
\begin{lemma}
The map $\dI$ in Definition \ref{def:dI} is independent of the 
chosen representative metric $g$; 
and independent of the frame of one-forms $e^\mu$.
Further%
\begin{subequations}\label{eq:dIprop}%
\begin{align}
\dI\circ\dI &= 0\label{eq:dIdiff}\\
\dI(\omega \uI) &= (\ddR\omega)\uI + (-1)^{p}\omega (\dI \uI)\label{eq:dImod}
\end{align}
\end{subequations}
for all $\uI\in \I^k(\MAdSclos)$ and $\omega\in\Omega^p(\MAdSclos)$,
where the multiplication in Definition \ref{def:Imod}
is used. In particular, $\I(\MAdSclos)$ is a
dg-module over the de Rham complex.
\end{lemma}
\begin{proof}
By \cite[Lemma 24]{Thesis}.\qed
\end{proof}
If $\KilEl\in\KilAdS$ then the Lie derivative
with respect to $\KilEl$ 
is a map $\Lie_{\KilEl}:\I_{\pm}(\MAdSclos)\to\I_{\pm}(\MAdSclos)$ by
\cite[Lemma 25]{Thesis} 
(this also holds more generally when $\KilEl$ is a conformal Killing field). 
This allows the following definition.
\begin{definition}\label{def:bracketIL}
Define the $\R$-bilinear map
\begin{align*}
[\cdot,\cdot]_{\I}:\lAdS^{p}(\MAdSclos)\times\I^{k}(\MAdSclos)\to \I^{p+k}(\MAdSclos)\,,
&&
[\uo,\uI]_{\I} = \omega(\Lie_{\KilEl} \up) \oplus \omega(\Lie_{\KilEl} \um)
\end{align*}
for all $\uo=\omega\otimes \KilEl\in\lAdS^{p}(\MAdSclos)$ and 
$\uI=\up\oplus\um\in \I^{k}(\MAdSclos)$, 
where we use the module multiplication in Definition \ref{def:Imod}.
Further define
$[\uI,\uo]_{\I} = 
-(-1)^{p k} [\uo,\uI]_{\I}
$.
\end{definition}
\begin{lemma}\label{lem:propILbracket}
\begin{subequations}\label{eq:LI}%
For all $\uo\in\lAdS^k(\MAdSclos)$, $\uo'\in\lAdS^{k'}(\MAdSclos)$, $\uI\in\I^{k''}(\MAdSclos)$,
$\nu\in\Omega^p(\MAdSclos)$:%
\begin{align}%
&
\hspace{-3mm}
0=
[\uo',[\uo,\uI]_{\I}]_{\I} \\
&\qquad 
+(-1)^{k'(k''+k)}[\uo,[\uI,\uo']_{\I}]_{\I}
+
(-1)^{k''(k+k')}[\uI,[\uo',\uo]_{\lAdS}]_{\I} \label{eq:LIjacobi}\\
&\hspace{-3mm}
\dI[\uo,\uI]_{\I} = [\dlAdS\uo,\uI]_{\I}+(-1)^{k} [\uo,\dI \uI]_{\I} \label{eq:LIleibnitz}\\
&\hspace{-3mm}
[\uo,\nu \uI]_{\I} = \anchorlAdS(\uo)(\nu) \uI + (-1)^{kp}\nu[\uo,\uI]_{\I}
\label{eq:LIanchor}\\
&\hspace{-3mm}
[\nu \uo,\uI]_{\I} =\nu [\uo,\uI]_{\I}\label{eq:LIkernelanchor}
\end{align}
\end{subequations}
where we use the module multiplications
in Definition \ref{def:ldef} and \ref{def:Imod}.
\end{lemma}
\begin{proof}
This is checked analogously to \cite[Lemma 26]{Thesis}.\qed
\end{proof}
\subsubsection{A chain map from Weyl to de Rham}\label{sec:inj}

Recall the frame of 
vector fields $\Xn_0=\p_{\tau},\Xn_1,\Xn_2,\Xn_3$ on $\MAdSclos$ in \eqref{eq:Xidef}.
This is positively oriented relative to the orientation 
fixed in Remark \ref{rem:orientation}.
Define
\begin{equation}\label{eq:ONB_vf}
\sX_0= \xi^4\p_\tau,\;
\sX_1=\tfrac{\xi^4}{\hh}\Xn_1,\;
\sX_2=\tfrac{\xi^4}{\hh}\Xn_2,\;
\sX_3=\tfrac{\xi^4}{\hh}\Xn_3
\quad
\text{where}
\quad
\hh = 1+\xi^4
\end{equation}
This is an orthonormal frame of vector fields for $\gAdS$
on $\MAdS$:
$\gAdS(\sX_\mu,\sX_\nu) = \eta_{\mu\nu}$.
Let $\th^0=\tfrac{1}{\xi^4} d\tau,\th^1,\th^2,\th^3$ 
be the orthonormal frame of one-forms dual to \eqref{eq:ONB_vf}.

\begin{lemma}\label{lem:inj}
There exists a unique $C^\infty$-linear map
\begin{equation}\label{eq:tildeinj}
\tilde{\inj}:\;\;
\dens{-1}(\MAdSclos) \otimesCinf \Omega^2(\MAdSclos) \to \lAdS^0(\MAdSclos)
\end{equation}
whose restriction to $\MAdS$ is given by, for $i,j=1,2,3$:
\begin{align*}
\tilde{\inj}(\mu_{\gAdS}^{-1}\otimes \th^i\wedge\th^j)
&=
\tfrac{1}{\xi^4}
\big(
(\delta_{ia}\delta_{jb}
-\tfrac{1}{2\hh} \eps_{ijk} \eps_{ab\ell}\xi^k \xi^\ell)\otimes L_{ab}\\
&
\qquad\qquad\qquad-
(\xi^i \delta_{jk} - \xi^j\delta_{ik})
(\sin(\tau)\otimes P_k -\cos(\tau)\otimes P_k' )
\big)
\\
\tilde{\inj}(\mu_{\gAdS}^{-1}\otimes \th^0\wedge\th^i)
&=
\tfrac{1}{\xi^4}
\big(
\xi^i \otimes \p_\tau
-(\xi^4 \delta_{ik}+ \tfrac{1}{\hh} \xi^i \xi^k ) 
\big(  \cos(\tau) \otimes P_k + \sin(\tau) \otimes P_k'\big)
\big)
\end{align*}
Here $\eps_{ijk}$ is the Levi-Civita symbol with $\eps_{123}=1$,
and $\delta_{ij}$ the Kronecker delta.
\end{lemma}
\begin{proof}
By Remark \ref{rem:densityconv}, \eqref{eq:AdSSpacetime} and $\xi^4>0$
one has $\mu_{\gAdS}^{-1} = \xi^4 \mu_{\gcyl}^{-1}$.
Further $\xi^4\th^0,\xi^4\th^1,\xi^4\th^2,\xi^4\th^3$ 
is a frame of one-forms on $\MAdSclos$.
This implies the claim.
\qed
\end{proof}

The $\C$-linear extension of \eqref{eq:tildeinj} restricts to maps
\begin{equation}\label{eq:tildeinjpm}
\tilde{\inj}_{\pm}: \; \;
\dens{-1}(\MAdSclos) \otimesCinf \Omega^2_{\pm}(\MAdSclos) 
\;\to\;
\lAdS_{\C}^0(\MAdSclos) 
\end{equation}
\begin{definition}\label{def:inj}
Define the $C^\infty(\MAdSclos,\C)$-linear maps 
\begin{align*}
\inj_{\pm}:\;\I^k_{\pm}(\MAdSclos) &\to \lAdS_{\C}^{k}(\MAdSclos)
&
\inj_{\pm}(\upm) &= \omega\, \tilde{\inj}_{\pm}(\mu\otimes\omega')
\intertext{
where we write $\upm=\mu\otimes\omega\otimes\omega'$ using Sweedler notation in Remark \ref{rem:Sweedler}, 
and use the module multiplication \eqref{eq:lmod}. Define the $C^\infty(\MAdSclos)$-linear map
}
\inj:\;\I^k(\MAdSclos) &\to \lAdS^k(\MAdSclos)
&
\inj(\up\oplus\um) &= \inj_{+}(\up) + \inj_{-}(\um)
\end{align*}
\end{definition}
Note that $\inj$ is not only linear over $C^\infty(\MAdSclos)$ 
but also linear over $\Omega(\MAdSclos)$.

See Remark \ref{rem:dglaiso} for a more conceptual explanation 
of the definition of $\inj$. We note that this could be
used to streamline the proof of the following lemma.

\begin{lemma}\label{lem:injproperties}
For all $\uo\in\lAdS(\MAdSclos)$ and all $\uI\in\I(\MAdSclos)$:%
\begin{subequations}\label{eq:injprop}%
\begin{align}
\dlAdS (\inj(\uI)) &= \inj (\dI(\uI))
\label{eq:injchain}
\\
\anchorlAdS(\inj(\uI)) &= 0
\label{eq:injanchor}
\\
\inj[\uo,\uI]_{\I} &= [\uo,\inj \uI]_{\lAdS}
\label{eq:injbracket}
\end{align}
where $\dlAdS$, $\anchorlAdS$, $\dI$ are 
introduced in Definition \ref{def:ldef} and \ref{def:dI}.
Moreover the map $\inj$ is injective,
and pointwise injective on $\MAdS$.
\end{subequations}
\end{lemma}
\begin{proof}
In this proof indices $\ell,\ell',\ell''$ run over $1,\dots,10$;
$p$ runs over $1,2,3,4,5$;
other Latin indices run over $1,2,3$;
Greek indices run over $0,1,2,3$;
we sum over repeated indices.
It suffices to check \eqref{eq:injprop} on 
$\MAdS$, where $\th^\mu$ are a frame of one-forms.
Let $\sEp^1,\sEp^2,\sEp^3$ be the $C^\infty$-basis of $\Omega^2_+(\MAdS)$
given by \eqref{eq:Epm} with $\lambda^\mu=\th^\mu$;
let $\mathbf{e}_{+}^1,\dots,\mathbf{e}_{+}^5$ 
be the basis of $\I^2_+(\MAdS)$
given by \eqref{eq:Ipmbasis} with $e^i_+=\sEp^i$, $\mu^{-1}=\mu_{\gAdS}^{-1}$
and any fixed $h^1,\dots,h^5$.
Define 
$\gamma^j_{\mu k},\cinj^{j\ell}, \tilde{\kappa}_{\ell \nu}^\mu,
\kappa_{\ell k}^j \in C^\infty(\MAdS,\C)$ by
\begin{align}\label{eq:fcts}
\begin{aligned}
\nabla^{\gAdS}_{\sX_\mu}\sEp^j &= \gamma^j_{\mu k}  \sEp^k
&&&
\tilde{\inj}_{+}(\mu_{\gAdS}^{-1}\otimes\sEp^j)&=
\cinj^{j\ell}\otimes \KilEl_\ell \\
\Lie_{\KilEl_\ell}(\th^\mu) &= \tilde{\kappa}_{\ell \nu}^\mu \th^\nu
&&&
\Lie_{\KilEl_\ell}(\sEp^j) &= \kappa_{\ell k}^j \sEp^k
\end{aligned}
\end{align}
where $\tilde{\inj}_{+}$ is in \eqref{eq:tildeinjpm}, 
and $\KilEl_1,\dots,\KilEl_{10}\in\KilAdS$ is the basis
in \eqref{eq:KilBasis}.
They are explicitly given as follows, denoting 
by $\mathfrak{e}_i\in\R^3$ the $i$th unit vector and $\vec{\xi}=(\xi^1,\xi^2,\xi^3)^T$:
\begingroup
\allowdisplaybreaks
\begin{align*}
\gamma^j_{0 k} &= - i \eps_{jk m} \xi^m \\
\gamma^j_{a k} &= \tfrac{1}{\hh}(\delta_{ja} \xi^k - \delta_{ka} \xi^j)\\
\tilde{\kappa}^\mu_{(1+\alpha) \nu} &= -\eps_{0\alpha \mu\nu}
\qquad \text{(with $\eps_{0123}=1$)}
 \\
\tilde{\kappa}^\mu_{(4+a) \nu} 
&= 
\tfrac{1}{\hh}
\left(\begin{smallmatrix}
0 & \cos(\tau)(\xi^a\vec{\xi} - \hh\mathfrak{e}_a)^T \\
\cos(\tau)(\xi^a\vec{\xi} - \hh \mathfrak{e}_a) &
\sin(\tau)(\mathfrak{e}_a\vec{\xi}^{\,T} - \vec{\xi}\mathfrak{e}_a^T )
\end{smallmatrix}\right)_{\mu\nu}\\
\tilde{\kappa}^\mu_{(7+a) \nu} 
&=
\tfrac{1}{\hh}\left(\begin{smallmatrix}
0 & \sin(\tau) (\xi^a \vec{\xi} - \hh\mathfrak{e}_a)^{T} \\
\sin(\tau)(\xi^a \vec{\xi} - \hh\mathfrak{e}_a) &
-\cos(\tau)(\mathfrak{e}_a\vec{\xi}^{\,T} - \vec{\xi}\mathfrak{e}_a^{T})
\end{smallmatrix}\right)_{\mu\nu}\\
\kappa^j_{1 k} &=0\\
\kappa^j_{(1+a) k}&=-\eps_{ajk}\\
\kappa^j_{(4+a)k} &= \tfrac{1}{\hh}(\sin(\tau)(\delta_{aj}\xi^k - \delta_{ak}\xi^j)
+ i\cos(\tau)(\hh \eps_{ajk} - \eps_{jkm}\xi^a \xi^m))\\
\kappa^j_{(7+a)k} &= 
-\tfrac{1}{\hh}(\cos(\tau)(\delta_{aj}\xi^k - \delta_{ak}\xi^j)
- i\sin(\tau)(\hh \eps_{ajk} - \eps_{jkm}\xi^a\xi^m))\\
%
\cinj^{j 1}
&=
\tfrac{1}{2\xi^4}\xi^j\\
\cinj^{j (1+a)}
&=
\tfrac{i}{2\xi^4} (\delta_{ja} - \tfrac{1}{\hh} \xi^j\xi^a)\\
\cinj^{j (4+a)}
&=
-\tfrac{1}{2\xi^4}(\cos(\tau)(\xi^4\delta_{ja}+\tfrac{1}{\hh}\xi^j\xi^a)
         - i\sin(\tau)\eps_{jam}\xi^m) \\
\cinj^{j (7+a)}
&=
-\tfrac{1}{2\xi^4}(\sin(\tau)(\xi^4\delta_{ja}+\tfrac{1}{\hh}\xi^j\xi^a)
         + i\cos(\tau)\eps_{jam}\xi^m)
\end{align*}
\endgroup

\eqref{eq:injchain}:
We first check that for $p=1\dots 5$:
\begin{equation}\label{eq:dinjaux}
\dlAdS (\inj_{+}(\mathbf{e}_{+}^p)) = \inj_{+} (\dIp(\mathbf{e}_{+}^p))
\end{equation}
Expanding the definitions, where for $\dIp$ we use \eqref{eq:dIpm} with $g=\gAdS$, we obtain
\begin{align*}
\inj_+(\dIp (\mathbf{e}_{+}^p))
&=
\inj_+ \big(\mu_{\gAdS}^{-1}\otimes \big(  h^p_{ij} (\ddR \sEp^i) \otimes \sEp^j
		+  h^p_{ij} (\th^\mu \wedge \sEp^i) \otimes (\nabla^{\gAdS}_{\sX_\mu}\sEp^j)
 \big)\big)\\
&\hspace{-5mm}=
h^p_{ij} (\ddR \sEp^i) \tilde{\inj}_+(\mu_{\gAdS}^{-1}\otimes\sEp^j)
+ h^p_{ij} (\th^\mu \wedge \sEp^i) 
\tilde{\inj}_+(\mu_{\gAdS}^{-1}\otimes\nabla^{\gAdS}_{\sX_\mu}\sEp^j)
\\ 
\dlAdS(\inj_+(\mathbf{e}_{+}^p))
&=
\dlAdS(h^p_{ij} \sEp^i \tilde{\inj}_+(\mu_{\gAdS}^{-1}\otimes\sEp^j))\\
&\hspace{-5mm}=
h^p_{ij} (\ddR\sEp^i) \tilde{\inj}_+(\mu_{\gAdS}^{-1}\otimes\sEp^j)
+
h^p_{ij} \sEp^i \dlAdS(\tilde{\inj}_+(\mu_{\gAdS}^{-1}\otimes\sEp^j))
\end{align*}
where we also use the Leibniz rule \eqref{eq:dgmodule_l} for $\dlAdS$.
Using \eqref{eq:fcts}, we obtain
\begin{align*}
 (\th^\mu \wedge \sEp^i) \tilde{\inj}_+(\mu_{\gAdS}^{-1}\otimes\nabla^{\gAdS}_{\sX_\mu}\sEp^j)
&=
\th^\mu \wedge \sEp^i \tilde{\inj}_+( \gamma^j_{\mu k}  \mu_{\gAdS}^{-1}\otimes\sEp^k)\\
&=
\th^\mu \wedge \sEp^i  \gamma^j_{\mu k} \cinj^{k\ell} \otimes\KilEl_\ell\\
\sEp^i \dlAdS(\tilde{\inj}_+(\mu_{\gAdS}^{-1}\otimes\sEp^j))
&=
\sEp^i \dlAdS(\cinj^{j\ell}\otimes \KilEl_\ell)
=
\sEp^i \wedge (\ddR \cinj^{j\ell})\otimes \KilEl_\ell \\
&=
\sEp^i \wedge \th^\mu  \sX_\mu (\cinj^{j\ell})\otimes \KilEl_\ell 
\end{align*}
Thus 
\begin{align*}
\inj_+(\dIp \mathbf{e}_{+}^p) - \dlAdS(\inj_+ \mathbf{e}_{+}^p)
&=
-h^p_{ij} \th^\mu \wedge \sEp^i \big( 
\sX_\mu(\cinj^{j\ell}) - \gamma^j_{\mu k} \cinj^{k\ell}\big) \otimes\KilEl_\ell
\end{align*}
This vanishes by direct calculation using the fact that
$h^p_{ij}$ is symmetric traceless;
concretely one checks that 
$D_\mu^{j\ell} := \sX_\mu(\cinj^{j\ell}) 
- \gamma^j_{\mu k} \cinj^{k\ell}$ satisfies 
$ h^p_{aj} D_a^{j\ell}=0$ 
and 
$i \eps_{abc} h^p_{aj} D_0^{j\ell}
-h^p_{cj} D_b^{j\ell} + h^p_{bj} D_c^{j\ell}=0$.
%
This shows \eqref{eq:dinjaux}.
Together with $\Omega$-linearity of $\inj_{+}$ and \eqref{eq:dgmodule_l}, \eqref{eq:dImod} this yields, for all $\omega\in\OmegaC^{q}(\MAdS)$ (here $q=0\dots4$),
\[ 
\dlAdS (\inj_{+}(\omega \mathbf{e}_{+}^p)) - \inj_{+} (\dIp(\omega \mathbf{e}_{+}^p))
=
(-1)^{q} \omega ( \dlAdS(\inj_{+}(\mathbf{e}_{+}^p))- \inj_{+}(\dIp(\mathbf{e}_{+}^p)))
=
0
\]
Every $\up\in \I_{+}(\MAdS)$ can be written
as a sum of elements $\omega \mathbf{e}_{+}^p$ \cite[Lemma 5]{RTgLa18},
thus $\dlAdS (\inj_{+}(u_+)) = \inj_{+} (\dIp(u_+))$ for all $u_+\in\I_{+}(\MAdS)$,
thus \eqref{eq:injchain} holds.

\eqref{eq:injanchor}:
By $\Omega$-linearity of $\inj_+$ and of $\anchorlAdS$ in \eqref{eq:anchorlin_l},
and again using \cite[Lemma 5]{RTgLa18},
it suffices to check that
$\anchorlAdS(\inj_+(\mathbf{e}_{+}^p))(\omega) = 0$
for all $\omega\in\Omega(\MAdS)$, 
where the $\C$-linear extension of $\anchorlAdS$ is used.
Expanding the definitions and using 
\eqref{eq:fcts},  
\begin{align*}
\anchorlAdS(\inj_+(\mathbf{e}_{+}^p))(\omega)
&=
h^p_{ij} \cinj^{j\ell} \sEp^i \wedge \Lie_{\KilEl_\ell}(\omega)
\end{align*}
By the Leibniz rule for the Lie derivative 
it suffices to check that this vanishes for
$\omega=f\in\Omega^0(\MAdS)$, $\omega = \th^\mu $.
We have 
$\anchorlAdS(\inj_+(\mathbf{e}_{+}^p))(f) 
= h^p_{ij}  \sEp^i  \cinj^{j\ell} \KilEl_\ell(f) = 0$
since $\cinj^{j\ell} \KilEl_\ell=0$ by direct calculation.
Also
$\anchorlAdS(\inj_+(\mathbf{e}_{+}^p))(\th^\mu)
=
h^p_{ij} \cinj^{j\ell} \tilde{\kappa}^{\mu}_{\ell\alpha} \th^\alpha\wedge \sEp^i
=0$
by direct calculation using the fact that $h^p_{ij}$
is symmetric traceless; concretely 
$D_{\alpha}^{j\mu} := \cinj^{j\ell} \tilde{\kappa}^{\mu}_{\ell\alpha} $
satisfies
$h^p_{aj} D_{a}^{j\mu}=0$ and
$i \eps_{abc} h^p_{aj} D_{0}^{j\mu}
-h^p_{cj} D_{b}^{j\mu} + h^p_{bj} D_{c}^{j\mu}=0$.

\eqref{eq:injbracket}:
It suffices to check that for all $\up\in\I_+(\MAdS)$ one has
$\inj_+[\uo,\up]_{\I} = [\uo,\inj_+ \up]_{\lAdS}$
using the $\C$-linear extension of the brackets.
By \eqref{eq:injanchor},
\eqref{eq:LIanchor},
\eqref{eq:LIkernelanchor},
\eqref{eq:anchorbracket_l},
\eqref{eq:bracketas_l},
and by $\Omega$-linearity of $\inj_+$ 
and of $\anchorlAdS$ in \eqref{eq:anchorlin_l}, 
it remains to check 
\begin{equation}\label{eq:sigmabr}
\inj_+([1 \otimes \KilEl_\ell,\mathbf{e}_{+}^p]_{\I}) = [1 \otimes \KilEl_\ell,\inj_+ (\mathbf{e}_{+}^p)]_{\lAdS}
\end{equation}
Expanding the definitions and using \eqref{eq:fcts},
\begin{align*}
&\inj_+([1\otimes\KilEl_\ell, \mathbf{e}_{+}^p]_{\I})
=
\inj_+ (h^p_{ij}\Lie_{\KilEl_\ell} (\mu_{\gAdS}^{-1}\otimes \sEp^i \otimes \sEp^j))\\
&\qquad\qquad=
\inj_+ \Big(
h^p_{ij}(\mu_{\gAdS}^{-1}\otimes \Lie_{\KilEl_\ell}(\sEp^i) \otimes \sEp^j)
+
h^p_{ij}(\mu_{\gAdS}^{-1}\otimes \sEp^i \otimes \Lie_{\KilEl_\ell}(\sEp^j))
\Big)\\
&\qquad\qquad=
h^p_{ij }( \cinj^{j\ell''} \kappa_{\ell k}^i 
+
\delta_{ik}\kappa_{\ell m}^j \cinj^{m\ell''} )\sEp^k\otimes \KilEl_{\ell''}
\\
&[1\otimes\KilEl_\ell, \inj_+(\mathbf{e}_{+}^p)]_{\lAdS}
=
[1\otimes\KilEl_\ell, h^p_{ij} \sEp^i \cinj^{j\ell'}\otimes \KilEl_{\ell'}]_{\lAdS}\\
&\qquad\qquad=
\Lie_{\KilEl_\ell}(h^p_{ij} \sEp^i \cinj^{j\ell'}) \otimes \KilEl_{\ell'}
+
h^p_{ij} \sEp^i \cinj^{j\ell'}\otimes [\KilEl_\ell,\KilEl_{\ell'}]\\
&\qquad\qquad=
h^p_{ij}\big(
\KilEl_\ell(\cinj^{j\ell''})\sEp^i
+
\cinj^{j\ell''}\Lie_{\KilEl_\ell}(\sEp^i) 
+
\sEp^i \cinj^{j\ell'} c_{\ell\ell'}^{\ell''} \big)\otimes \KilEl_{\ell''}\\
&\qquad\qquad=
h^p_{ij}\big(
\cinj^{j\ell''} \kappa_{\ell k}^i 
+
\delta_{ik}\big(\KilEl_\ell(\cinj^{j\ell''})
+
\cinj^{j\ell'} c_{\ell\ell'}^{\ell''}\big)  
\big)\sEp^k \otimes \KilEl_{\ell''}
\end{align*}
with $c_{\ell\ell'}^{\ell''}$ the structure coefficients
$[\KilEl_\ell,\KilEl_{\ell'}] = c_{\ell\ell'}^{\ell''}\KilEl_{\ell''}$.
By direct calculation 
$
\kappa_{\ell m}^j \cinj^{m\ell''} 
=
\KilEl_\ell(\cinj^{j\ell''})
+
\cinj^{j\ell'} c_{\ell\ell'}^{\ell''}
$, 
thus \eqref{eq:sigmabr} holds.
Pointwise injectivity of $\inj$ on $\MAdS$ 
is checked by a linear algebra calculation
and implies injectivity of $\inj$. \qed
\end{proof}

\subsubsection{The differential graded Lie algebra for AdS}
The following theorem uses 
Definition \ref{def:ldef}, \ref{def:It}, \ref{def:Imod}, \ref{def:dI},
\ref{def:bracketIL}, \ref{def:inj}.
\begin{theorem}\label{thm:gaxioms}
Define $\gxAdS(\MAdSclos) = \oplus_{k=0}^4\gxAdS^k(\MAdSclos)$ where
$$
\gxAdS^k(\MAdSclos) \;=\; \lAdS^k(\MAdSclos)\oplus\I^{k+1}(\MAdSclos)\Ieps
$$ 
This is a graded $\Omega(\MAdSclos)$-module where the multiplication
$\Omega^{k}(\MAdSclos)\times\gxAdS^{k'}(\MAdSclos)\to\gxAdS^{k+k'}(\MAdSclos)$ is given by,
using \eqref{eq:lmod} respectively Definition \ref{def:Imod},
\begin{subequations}\label{eq:gop} 
\begin{align}\label{eq:gmod}
\omega (\uo\oplus\uI) = (\omega \uo) \oplus (\omega\uI) 
\end{align}
for all $\omega\in\Omega^k(\MAdSclos)$
and $\uo\oplus\uI\in\gxAdS^{k'}(\MAdSclos)$.
Define the operations
\begin{align*}
\dgAdS:\;\;&\;\gxAdS^k(\MAdSclos)\to\gxAdS^{k+1}(\MAdSclos)\\
[\cdot,\cdot]_{\gxAdS}:\;\;&\;\gxAdS^k(\MAdSclos)\times\gxAdS^{k'}(\MAdSclos)\to\gxAdS^{k+k'}(\MAdSclos)\\
\anchorgAdS:\;\;&\; \gxAdS^k(\MAdSclos) \to \Der^k(\Omega(\MAdSclos))
\end{align*}
by
\begin{align}
\dgAdS (u)
&= 
\big(\dlAdS (\uo) -(-1)^{k+1} \inj(\uI) \big)\oplus \dI (\uI)\Ieps
\label{eq:dgdef}\\
[u,u']_{\gxAdS}
&=
[\uo,\uo']_{\lAdS} \oplus \big([\uo,\uI']_{\I} + (-1)^{k'}[\uI,\uo']_{\I}\big)\Ieps
\label{eq:[]gdef}\\
\anchorgAdS(u) &= \anchorlAdS(\uo)\label{eq:anchorgdef}
\end{align}
\end{subequations}
for all
$u=\uo\oplus \uI\Ieps\in \gxAdS^{k}(\MAdSclos)$ 
and $u'=\uo'\oplus \uI'\Ieps\in \gxAdS^{k'}(\MAdSclos)$.
The operation $\dgAdS$ is $\R$-linear and called differential,
$[\cdot,\cdot]_{\gxAdS}$ is $\R$-bilinear and called bracket,
and $\anchorgAdS$ is $\R$-linear and called anchor.
The operations $(\dgAdS,[\cdot,\cdot]_{\gxAdS},\anchorgAdS)$
satisfy the axioms of a differential graded Lie algebroid over the
de Rham complex:%
\begin{subequations}\label{eq:dgLaax}%
\begin{align}%
&\dgAdS\circ\dgAdS=0\label{eq:dgdifferential}\\
&\dgAdS(\omega u) = (\ddR\omega)u + (-1)^{\degomega} \omega \dgAdS u\label{eq:dgmodule}\\
&\dgAdS[u,v]_{\gxAdS} = [\dgAdS u,v]_{\gxAdS} + (-1)^{\degu}[u,\dgAdS v]_{\gxAdS}\label{eq:dgbracket}\\
&[u,\omega v]_{\gxAdS} = \anchorgAdS(u)(\omega)v + (-1)^{\degomega \degu}\omega[u,v]_{\gxAdS}\label{eq:anchorbracket}\\
&\anchorgAdS(u)(\omega\wedge\omega') 
= \anchorgAdS(u)(\omega)\wedge\omega' + (-1)^{\degomega\degu} \omega\wedge \anchorgAdS(u)(\omega') \label{eq:anchorleib}\\
&\anchorgAdS(\omega u) = \omega\anchorgAdS(u) \label{eq:anchorlin}\\
&\anchorgAdS(\dgAdS u) = \ddR\circ \anchorgAdS(u)-(-1)^{\degu} \anchorgAdS(u)\circ\ddR\\
&\anchorgAdS([u,v]_{\gxAdS}) = \anchorgAdS(u)\circ\anchorgAdS(v)-(-1)^{\degu\degv}\anchorgAdS(v)\circ\anchorgAdS(u)\\
&[u,v]_{\gxAdS} = -(-1)^{\degu\degv}[v,u]_{\gxAdS}\label{eq:bracketas}\\
&
\begin{aligned}
&[u,[v,z]_{\gxAdS}]_{\gxAdS} +(-1)^{\degz(\degu+\degv)}[z,[u,v]_{\gxAdS}]_{\gxAdS} \\
&\qquad\qquad\qquad\qquad\qquad\qquad + (-1)^{\degu(\degv+\degz)}[v,[z,u]_{\gxAdS}]_{\gxAdS} = 0
\end{aligned}\label{eq:bracketjacobi}
\end{align}
\end{subequations}
for all 
$u\in\gxAdS^{\degu}(\MAdSclos)$, 
$v\in\gxAdS^{\degv}(\MAdSclos)$, 
$z\in\gxAdS^{\degz}(\MAdSclos)$ and
$\omega\in \Omega^{\degomega}(\MAdSclos)$,
$\omega'\in \Omega^{\degomegap}(\MAdSclos)$.
\end{theorem}
\begin{proof}
This is a routine calculation using 
the properties \eqref{eq:l_axioms} of $(\dlAdS,[\cdot,\cdot]_{\lAdS},\anchorlAdS)$;
the properties \eqref{eq:dIprop} of $\dI$;
the properties \eqref{eq:injprop} and injectivity of $\inj$;
and the properties \eqref{eq:LI} of the brackets
$[\cdot,\cdot]_{\lAdS}$ and $[\cdot,\cdot]_{\I}$.
For an analogous computation written out in full detail see 
\cite[proof of Theorem 9]{Thesis}.\qed
\end{proof}

The module $\gxAdS(\MAdSclos)$ is the module of smooth sections of a
(trivial) vector bundle on $\MAdSclos$, that we denote by $\gxAdS$.
For sufficiently nice subsets $U\subset \MAdSclos$
we denote by $\gxAdS(U)$ the module of smooth sections of $\gxAdS$ over $U$.
Since all operations \eqref{eq:gop} are local, they restrict to maps on $\gxAdS(U)$.

A subset of the axioms \eqref{eq:dgLaax}
state that $\gxAdS(\MAdSclos)$ with differential $\dgAdS$ 
and bracket $[\cdot,\cdot]_{\gxAdS}$ is a dgLa.
However \eqref{eq:dgLaax} contains more structure.
In particular, 
the differential satisfies the Leibniz rule \eqref{eq:dgmodule},
thus the principal part of $\dgAdS$ is determined by $\ddR$ and the module
multiplication \eqref{eq:gmod}.
%
%
The bracket satisfies the Leibniz rule \eqref{eq:anchorbracket},
which involves the anchor map $\anchorgAdS$, 
thus the principal part of the bracket is determined by 
$\anchorgAdS$ and the module multiplication \eqref{eq:gmod}.

\begin{remark}\label{rem:dglaiso}
The dgLa $\gxAdS(\MAdS)$ 
is isomorphic to a variant of the dgLa defined in \cite{RTgLa14,RTgLa18}.
This isomorphism is not part of the logic of this paper, however
it is the motivation behind various definitions.
Let $W=\Omega^1(\MAdS)$ with inner product given by $\gAdS^{-1}$.
Let $\ODer(W)$ be the module derivations of $W$ that respect
the inner product $\gAdS^{-1}$, see \cite[Def.~4]{RTgLa18}\footnote{
In \cite{RTgLa18} conformal derivations are used,
but one can restrict to orthonormal derivations.}.
A basis is given by the elements \cite[Def.~5]{RTgLa18}
\begin{equation}\label{eq:dsigma}
\Dgl_0,\Dgl_1,\Dgl_2,\Dgl_3,\sigmagl^{01},\sigmagl^{02},\sigmagl^{03},
\sigmagl^{23},\sigmagl^{31},\sigmagl^{12}
\;\in\;\ODer(W)
\end{equation}
defined by 
$\Dgl_\mu(f) = \sX_\mu(f)$,
$\Dgl_\mu(\th_\nu) =0$,
$\sigmagl^{\mu\nu}(f)=0$, 
$\sigmagl^{\mu\nu}(\th^\alpha) 
	= \eta^{\nu\alpha}\th^\mu - \eta^{\mu\alpha}\th^\nu$.
Define the $\wedge W$-graded Lie algebroid 
$\Lx = \wedge W \otimesCinf \ODer(W)$
with bracket $[\cdot,\cdot]_{\Lx}$ and anchor $\rho_{\Lx}$
as in \cite[Lemma 4]{RTgLa18}.
Define the $\wedge W$-graded Lie algebroid ideal 
$\IE \subset\Lx$ as in \cite[Lemma 4]{RTgLa18}.
Define the $\wedge W$-graded Lie algebroid\footnote{
In \cite{RTgLa18} the quotient $\Lx/\IE$ is used, the relation to 
$\Lx\oplus \IE[-1]$ 
is 
explained in \cite[Rem.~32]{Thesis}.}
$\Ex=\oplus_{k=0}^4\Ex^k$ where $\Ex^k = \Lx^k \oplus \IE^{k+1}$,
with differential
$d_{\Ex}(\ell \oplus i) = -(-1)^{|i|} i \oplus 0$
where $|i|$ is the degree of $i$;
with bracket
$[\ell \oplus i,\ell'\oplus i']_{\Ex}
=
[\ell,\ell']_{\Lx} \oplus ( [\ell,i]_{\Lx} + (-1)^{|\ell'|}[i,\ell']_{\Lx} )$;
and with anchor $\rho_{\Ex}(\ell\oplus i) = \rho_{\Lx}(\ell)$.
Define the AdS-element
\begin{equation}\label{eq:mads}
m_{\AdS} 
	= \th^\alpha \otimes \Dgl_\alpha 
	-
	\tfrac12\eta_{\alpha\gamma}\GammaAdS^{\gamma}_{\mu\nu}
	\th^\mu \otimes \sigmagl^{\nu\alpha} \in \Lx^1
\end{equation}
where $\GammaAdS^{\beta}_{\mu\nu}$ are defined in \eqref{eq:DefgammaAdS}.
This satisfies:
\begin{enumerate}[label=(\roman*)]
\item \label{item:center}
$R:=[m_{\AdS},m_{\AdS}]_{\Lx}$ is in the center of $\Lx$:
$[R,\ell]_{\Lx}=0$ for all $\ell\in\Lx$.
\item
The Lorentzian metric associated to $m_{\AdS}$ 
via \cite[Theorem 1]{RTgLa18} is $\gAdS$.
\end{enumerate}
Define $\Ex_{\AdS}$ just like $\Ex$, 
but with differential given by the twist
$d_{\Ex} + [m_{\AdS}\oplus0,\cdot]_{\Ex}$.
One checks that this is a dg-Lie algebroid over the de Rham complex,
in particular using \ref{item:center} and $\wedge W = \Omega(\MAdS)$.
One has $\gxAdS(\MAdS) \simeq \Ex_{\AdS}$ as 
dg-Lie algebroids over the de Rham complex.
The isomorphism is given as follows:
The stabilizer of $m_{\AdS}$, defined by 
$\{\delta\in\Lx^0 \mid [\delta,m_{\AdS}]_{\Lx} = 0 \}$,
is a ten-dimensional Lie algebra. It is isomorphic to $\KilAdS$,
with isomorphism given by $\delta \mapsto \delta|_{C^\infty}$.
By $\wedge W= \Omega(\MAdS)$-linear extension,
this induces an isomorphism $\varphi:\Lx\to \lAdS(\MAdS)$.
The isomorphism $\gxAdS(\MAdS) \simeq \Ex_{\AdS}$ is then given by 
$\uo\oplus \uI \mapsto \varphi^{-1}(\uo) \oplus \varphi^{-1}(\inj(\uI))$,
using the map $\inj$ from Definition \ref{def:inj}.
In particular, via this isomorphism, the map $\inj:\I(\MAdS)\to\lAdS(\MAdS)$
corresponds to the inclusion $\IE\hookrightarrow\Lx$.

See also \cite[Section 3.4]{Thesis} for a related discussion
with more details.
\end{remark}

\subsection{Equivalence with metric formalism}\label{sec:RicMC}

We show that the Maurer Cartan (MC) equation in $\gxAdS(\MAdS)$, given by 
\begin{equation}\label{eq:MC}
\dgAdS (u) + \tfrac12[u,u]_{\gxAdS} = 0
\qquad
u\in\gxAdS^1(\MAdS)
\end{equation}
is equivalent to 
the Einstein equations \eqref{eq:Ric} with $\Lambda=-3$
(Proposition \ref{prop:MCtoMetric} and \ref{prop:MetrictoMC}).
A general $\Lambda<0$ can be obtained by scaling.
%
%
For simplicity, the statements in this section will be made on $\MAdS$,
however they are local and thus hold analogously also on 
sufficiently nice subsets of $\MAdS$,
in particular $\MAdSfut = \MAdS\cap\{\tau\ge0\}$.

We introduce a basis that will be useful to prove 
Proposition \ref{prop:MCtoMetric} and \ref{prop:MetrictoMC}.
\begin{lemma}\label{lem:Dsigma}
Define the following elements in $\lAdS^0(\MAdS)$:
\begin{align}\label{eq:Dsdef}
\begin{aligned}
\DD_0 &= \xi^4 \otimes \p_\tau\\
\DD_i &= \tfrac{-\xi^j}{\hh}\otimes L_{ij} -\sin(\tau)\otimes P_i +\cos(\tau)\otimes P'_i\\
\injEl^{\mu\nu} &= \tilde{\inj}(\mu_{\gAdS}^{-1}\otimes \th^\mu\wedge\th^\nu) 
\end{aligned}
\end{align}
where we use \eqref{eq:tildeinj} and $\hh = 1+\xi^4$.
The elements \eqref{eq:Dsdef} with 
$\mu<\nu$
are a $C^\infty$-basis of $\lAdS^0(\MAdS)$.
Moreover:%
\begin{subequations}\label{eq:Dsigmaactionformulas}%
\begin{align}
\label{eq:anchorDsigma}
&\begin{aligned}
\anchorlAdS(\DD_\mu)(f) 
	&= \sX_\mu(f) 
&
\anchorlAdS(\injEl^{\mu\nu})(f) 
	&=0 \qquad \forall f\in C^\infty(\MAdS)\\
\anchorlAdS(\DD_\mu)(\th^\nu) 
	&= 0 
&
\anchorlAdS(\injEl^{\mu\nu})(\th^\alpha) 
	&= \eta^{\nu\alpha}\th^\mu - \eta^{\mu\alpha}\th^\nu
\end{aligned}\\
\label{eq:bracket_Ds}
&\begin{aligned}
[\DD_\mu,\DD_\nu]_{\lAdS} &= \th^\alpha([\sX_\mu,\sX_\nu])\DD_\alpha 
\\
[\injEl^{\mu\nu},\injEl^{\alpha\beta}]_{\lAdS}
&=
-\eta^{\mu\alpha}\injEl^{\nu\beta}
+\eta^{\nu\alpha}\injEl^{\mu\beta}
+\eta^{\mu\beta}\injEl^{\nu\alpha}
-\eta^{\nu\beta}\injEl^{\mu\alpha}
\\
[\DD_\mu,\injEl^{\alpha\beta}]_{\lAdS}&=0
\end{aligned}
\end{align}
\end{subequations}
\end{lemma}
Under the isomorphism discussed in Remark \ref{rem:dglaiso},
the elements \eqref{eq:Dsdef} correspond to \eqref{eq:dsigma}.
The basis given by \eqref{eq:Dsdef} 
does not extend to the boundary of $\MAdS$
(in particular this basis is not suitable
to prove the estimates in Theorem \ref{thm:main}).
%
\begin{proof}
The elements \eqref{eq:Dsdef} define a basis,
by direct inspection using the formula for $\tilde{\inj}$ in Lemma \ref{lem:inj}.
%
%
We give two sample calculations for \eqref{eq:Dsigmaactionformulas}.
In the first we check \smash{$\anchorlAdS(\injEl^{0i})(\th^j)=\delta_{ij} \th^0$}:
Using the formula for $\tilde{\inj}$ and \eqref{eq:fcts},
\begin{align*}
\anchorlAdS(\injEl^{0i})(\th^j) 
&=
\anchorlAdS(\tilde{\inj}(\mu_{\gAdS}^{-1}\otimes \th^0\wedge\th^i))(\th^j)\\
&=
\tfrac{1}{\xi^4}
\big(
\xi^i \Lie_{\p_\tau}
-(\xi^4 \delta_{ik}+ \tfrac{1}{\hh} \xi^i \xi^k ) 
\big(  \cos(\tau) \Lie_{P_k} + \sin(\tau) \Lie_{P_k'}\big)
\big)(\th^j)\\
&=
-\tfrac{1}{\xi^4}
(\xi^4 \delta_{ik}+ \tfrac{1}{\hh} \xi^i \xi^k ) 
\big(  \cos(\tau) \tilde{\kappa}^{j}_{4+k,\nu} + \sin(\tau)\tilde{\kappa}^{j}_{7+k,\nu}\big)\th^\nu 
=
\delta_{ij} \th^0
\end{align*}
as claimed.
In the second sample calculation we check $[\DD_1,\injEl^{23}]_{\lAdS}=0$:
Using 
\eqref{eq:anchorbracket_l}
and $\anchorlAdS(\injEl^{\mu\nu})(f)=0$ for all functions $f$,
\begin{align*}
[\DD_1,\injEl^{23}]_{\lAdS}
&=
[\tfrac{-\xi^j}{\hh}\otimes L_{1j}
-\sin(\tau)\otimes P_1 +\cos(\tau)\otimes P'_1, \injEl^{23} ]_{\lAdS}
=
A+B+C
\end{align*}
where 
\begin{align*}
A&=
\tfrac{-\xi^j}{\hh}[1\otimes L_{1j},\injEl^{23} ]_{\lAdS}&
B&=-
\sin(\tau)[1\otimes P_1, \injEl^{23} ]_{\lAdS} &
C&=
\cos(\tau)[ 1\otimes P'_1, \injEl^{23} ]_{\lAdS}
\end{align*}
These brackets are now computed using 
\eqref{eq:llbracket}, the formulas for
the Killing fields in \eqref{eq:confkil}, and the commutators
of the Killing fields. One obtains:
\begin{align*}
\xi^4\hh A
&=
\big(
\delta_{1i} \eps_{1jk} 
- \tfrac{(\xi^2)^2+(\xi^3)^2}{2\hh} \eps_{ijk} \big)\xi^k \otimes L_{ij}
+
\eps_{1jk} \xi^1 \xi^j (\sin(\tau) \otimes P_k - \cos(\tau) \otimes P_k') \\
\xi^4\hh B
&=
-\sin^2(\tau) 
(\delta_{1i} \eps_{1jk} - \tfrac{(\xi^2)^2+(\xi^3)^2}{2\hh}\eps_{ijk} )
\xi^k\otimes L_{ij}\\
&
-
\eps_{1jk} \xi^1 \xi^j \sin(\tau) \otimes P_k
+
\hh\sin(\tau)\cos(\tau) \eps_{1jk} \xi^1  \xi^j
(\cos(\tau) \otimes P_k + \sin(\tau) \otimes P'_k)
\\
\xi^4\hh  C
&=
-\cos^2(\tau) 
(\delta_{1i}\eps_{1jk}- \tfrac{(\xi^2)^2+(\xi^3)^2}{2\hh} \eps_{ijk})\xi^k \otimes L_{ij}\\
&
+
 \eps_{1jk}\xi^1 \xi^j \cos(\tau) \otimes P'_k
-
\hh\sin(\tau)\cos(\tau)  \eps_{1jk} \xi^1 \xi^j
(\cos(\tau)\otimes P_k + \sin(\tau) \otimes P'_k)
\end{align*}
Thus $A+B+C=0$, thus $[\DD_1,\injEl^{23}]_{\lAdS}=0$ as claimed.
The remaining identities in \eqref{eq:Dsigmaactionformulas}
are checked similarly.
\qed
\end{proof}

Let 
$\GammaAdS^{\alpha}_{\mu\nu}$ be the coefficients
of the Levi-Civita connection of the AdS metric $\gAdS$, 
relative to the $\gAdS$-orthonormal frame 
\eqref{eq:ONB_vf}:
\begin{equation}\label{eq:DefgammaAdS} 
\nabla^{\gAdS}_{\sX_\mu} \sX_\nu = \GammaAdS^{\alpha}_{\mu\nu} \sX_\alpha
\end{equation}
Explicitly,
\begin{align}\label{eq:GammaAdS}
\begin{aligned}
\GammaAdS^{\alpha}_{0\nu} &= 
-\left(\begin{smallmatrix}
0 & \xi^1&\xi^2&\xi^3\\
\xi^1&0&0&0\\
\xi^2&0&0&0\\
\xi^3&0&0&0\\
\end{smallmatrix}\right)_{\alpha\nu}
&
\GammaAdS^{\alpha}_{1\nu} &= 
\frac{1}{\hh}\left(\begin{smallmatrix}
0&0&0&0\\
0&0&{-\xi^2}&{-\xi^3}\\
0&{\xi^2}&0&0\\
0&{\xi^3}&0&0
\end{smallmatrix}\right)_{\alpha\nu}\\
\GammaAdS^{\alpha}_{2\nu} &=
\frac{1}{\hh}\left(\begin{smallmatrix}
0&0&0&0\\
0&0&{\xi^1}&0\\
0&{-\xi^1}&0&{-\xi^3}\\
0&0&{\xi^3}&0
\end{smallmatrix}\right)_{\alpha\nu}
&
\GammaAdS^{\alpha}_{3\nu} &=
\frac{1}{\hh}\left(\begin{smallmatrix}
0&0&0&0\\
0&0&0&{\xi^1}\\
0&0&0&{\xi^2}\\
0&{-\xi^1}&{-\xi^2}&0
\end{smallmatrix}\right)_{\alpha\nu}
\end{aligned}
\end{align}

Define
$$\uoAdS\;=\;\th^\alpha\DD_\alpha -
	\tfrac12\eta_{\alpha\gamma}\GammaAdS^{\gamma}_{\mu\nu}
	\th^\mu \injEl^{\nu\alpha} \in \lAdS^1(\MAdS)$$
This element does not extend 
smoothly to the boundary of $\MAdS$.
Under the isomorphism discussed in Remark \ref{rem:dglaiso},
it corresponds to \eqref{eq:mads}.
\begin{lemma}\label{lem:rhodads}
For all $\uo\in \lAdS(\MAdS)$ and $\omega\in\Omega(\MAdS)$:
\begin{align*}
\anchorlAdS(\uoAdS)(\omega) &= \ddR(\omega)
&
\dlAdS(\uo) &= 
	[\uoAdS ,\uo]_{\lAdS}
\end{align*}
\end{lemma}
\newcommand{\gammanew}{{\tc{magenta}{\beta}}}
\newcommand{\betanew}{{\tc{blue}{\gamma}}}
\begin{proof}
We check the first identity.
By the Leibniz rule for $\anchorlAdS(\uoAdS)$ in \eqref{eq:anchorleib_l} 
and for the de Rham differential, 
it suffices to check that 
\begin{align*}
\anchorlAdS(\uoAdS)(f) &= \ddR(f)
&
\anchorlAdS(\uoAdS)(\th^\gammanew) &= \ddR(\th^\gammanew)
\end{align*}
where $f$ is a function.
By $\Omega$-linearity of the anchor \eqref{eq:anchorlin_l} 
and by \eqref{eq:anchorDsigma},
\begin{align*}
\anchorlAdS(\uoAdS)(f)
&=
\th^\alpha\anchorlAdS(\DD_\alpha)(f)
-
\tfrac12\eta_{\alpha\betanew}\GammaAdS^{\betanew}_{\mu\nu}
	\th^\mu \anchorlAdS(\injEl^{\nu\alpha} )(f)
=
\th^\alpha \sX_\alpha(f)
=
\ddR(f)\\
\anchorlAdS(\uoAdS)(\th^\gammanew)
&=
\th^\alpha\wedge\anchorlAdS(\DD_\alpha)(\th^\gammanew)
-
\tfrac12\eta_{\alpha\betanew}\GammaAdS^{\betanew}_{\mu\nu}
	\th^\mu\wedge \anchorlAdS(\injEl^{\nu\alpha} )(\th^\gammanew)\\
&=
-
\tfrac12\eta_{\alpha\betanew}\GammaAdS^{\betanew}_{\mu\nu}
	\th^\mu \wedge(\eta^{\alpha\gammanew}\th^\nu- \eta^{\nu\gammanew} \th^\alpha)
=
-\GammaAdS^{\gammanew}_{\mu\nu} \th^\mu\wedge\th^\nu
=
\ddR(\th^\gammanew)
\end{align*}
where we use 
$\eta_{\alpha\betanew}\GammaAdS^{\betanew}_{\mu\nu}=
-\eta_{\nu\betanew}\GammaAdS^{\betanew}_{\mu\alpha}$
and
$\ddR(\th^\gammanew)(\sX_\mu,\sX_\nu)
=
-\th^\gammanew([\sX_\mu,\sX_\nu])
=
-(\GammaAdS^\gammanew_{\mu\nu}-\GammaAdS^\gammanew_{\nu\mu})
$.
This proves the first identity of the lemma.
Consider the second.
By the first identity and by \eqref{eq:anchorbracket_l}
and \eqref{eq:dgmodule_l}, 
it suffices to check 
\begin{align}\label{eq:dD}
\dlAdS(\DD_\gammanew) &= 
	[ \uoAdS , \DD_\gammanew]_{\lAdS}
	&
\dlAdS(\injEl^{\mu\nu}) &= 
	[ \uoAdS,  \injEl^{\mu\nu}]_{\lAdS}
\end{align}
Using \eqref{eq:anchorbracket_l}, \eqref{eq:anchorleib_l},
 \eqref{eq:Dsigmaactionformulas}
and $\th^\sigma([\sX_\alpha,\sX_\gammanew]) 
= \GammaAdS^\sigma_{\alpha\gammanew}-\GammaAdS^\sigma_{\gammanew\alpha}$,
\begin{align*}
[ \uoAdS , \DD_\gammanew]_{\lAdS}
&=
[ \th^\alpha \DD_\alpha,\DD_\gammanew]_{\lAdS}
-
\tfrac12\eta_{\alpha\betanew} 
[\GammaAdS^{\betanew}_{\mu\nu}\th^\mu \injEl^{\nu\alpha} , \DD_\gammanew]_{\lAdS}\\
&=
\th^\sigma([\sX_\alpha,\sX_\gammanew]) \th^\alpha \DD_\sigma 
+
\tfrac12\eta_{\alpha\betanew} 
\sX_\gammanew (\GammaAdS^{\betanew}_{\mu\nu}) \th^\mu \injEl^{\nu\alpha}\\
&=
(\GammaAdS^0_{\alpha\gammanew}-\GammaAdS^0_{\gammanew\alpha}) 
\th^\alpha \DD_0 
+
(\GammaAdS^i_{\alpha\gammanew}-\GammaAdS^i_{\gammanew\alpha}) 
\th^\alpha \DD_i\\
&\quad+
\tfrac12 
\sX_\gammanew (\GammaAdS^{i}_{\mu0}+\GammaAdS^{0}_{\mu i}) \th^\mu \injEl^{0i}
+
\tfrac12
\sX_\gammanew (\GammaAdS^{j}_{\mu i}) \th^\mu \injEl^{ij}
\intertext{Plugging in the formulas \eqref{eq:Dsdef}, 
and using the formula for $\tilde{\inj}$ in Lemma \ref{lem:inj},}
[ \uoAdS , \DD_\gammanew]_{\lAdS}
&=
\big(
\xi^4(\GammaAdS^0_{\alpha\gammanew}-\GammaAdS^0_{\gammanew\alpha}) 
+\tfrac{\xi^i}{2\xi^4}
\sX_\gammanew (\GammaAdS^{i}_{\alpha 0}+\GammaAdS^{0}_{\alpha i}) 
\big)\th^\alpha  \otimes \p_\tau
\\
&
-\big(
\tfrac{\xi^b}{\hh}(\GammaAdS^a_{\mu\gammanew}-\GammaAdS^a_{\gammanew\mu})
-
\tfrac{1}{2\xi^4}
\sX_\gammanew (\GammaAdS^{j}_{\mu i}) 
(\delta_{ia}\delta_{jb}
-\tfrac{1}{2\hh} \eps_{ijk} \eps_{ab\ell}\xi^k \xi^\ell)
\big)\th^\mu \otimes L_{ab}\\
&-
(\GammaAdS^k_{\mu\gammanew}-\GammaAdS^k_{\gammanew\mu}) 
\th^\mu (\sin(\tau)\otimes P_k -\cos(\tau)\otimes P'_k )\\
&-
\tfrac{1}{2\xi^4}
\sX_\gammanew (\GammaAdS^{i}_{\mu0}+\GammaAdS^{0}_{\mu i})
(\xi^4 \delta_{ik}+ \tfrac{1}{\hh} \xi^i \xi^k )  \th^\mu 
\big(  \cos(\tau) \otimes P_k + \sin(\tau) \otimes P_k'\big)
\\
&
-
\tfrac{1}{2\xi^4}
\sX_\gammanew (\GammaAdS^{j}_{\mu i}) 
(\xi^i \delta_{jk} - \xi^j\delta_{ik})
\th^\mu(\sin(\tau)\otimes P_k -\cos(\tau)\otimes P_k' )
\end{align*}
We now plug in the 
expressions for $\GammaAdS$ in \eqref{eq:GammaAdS}, which yields 
\begin{align*}
[ \uoAdS , \DD_0]_{\lAdS}
&=
\xi^4 \xi^i \th^i  \otimes \p_\tau 
=
\ddR(\xi^4) \otimes \p_\tau 
=
\dlAdS(\DD_0)
\\
[ \uoAdS , \DD_i]_{\lAdS}
&=
\tfrac{\xi^4}{\hh} \th^j \otimes L_{ij}
-\xi^4 \th^0 (\cos(\tau)  \otimes P_i
+\sin(\tau) \otimes P_i')
\\
&=
\ddR(\tfrac{-\xi^j}{\hh})\otimes L_{ij}
-
\ddR(\sin\tau) \otimes P_i
+
\ddR(\cos\tau)\otimes P'_i
=
\dlAdS(\DD_i)
\end{align*}
where, in each line, the last step holds by \eqref{eq:Dsdef}.
This shows the first of \eqref{eq:dD}.
The second of \eqref{eq:dD} is checked similarly, hence we omit the calculation.
\qed
\end{proof}

The next lemma will be key in the proof of Proposition \ref{prop:MCtoMetric}
and \ref{prop:MetrictoMC}; it will allow us to relate the
left hand side in the MC-equation \eqref{eq:MC}
to torsion and curvature. 
\begin{lemma}\label{lem:bracketgoodbasis}
Let $E_{\mu}^\nu$, $\Gamma^{\alpha}_{\mu\nu}\in C^\infty(\MAdS)$
such that  
$\eta_{\alpha\betanew}\Gamma^\betanew_{\mu\nu} = -\eta_{\nu\betanew}\Gamma^\betanew_{\mu\alpha}$.
Set 
\begin{align}\label{eq:u0basis}
\uo = 
\left(E_{\mu}^\nu \th^\mu \DD_\nu
-
\tfrac12\eta_{\alpha\betanew}\Gamma^{\betanew}_{\mu\nu}
\th^\mu \injEl^{\nu\alpha}\right)
-\uoAdS \;\in\; \lAdS^1(\MAdS)
\end{align}
Set $E_\mu = E_\mu^{\nu}\sX_{\nu}$.
Then
\begin{align*}
\dlAdS(\uo) + \tfrac12 [\uo,\uo]_{\lAdS}
&=
\tfrac12\left( 
\th^\alpha([E_\mu,E_\nu])
-
(\Gamma^{\betanew}_{\mu\nu}-\Gamma^{\betanew}_{\nu\mu}) E^\alpha_\betanew \right)
 \th^\mu \wedge\th^\nu \DD_\alpha\\
&\quad
+\tfrac14\eta_{\alpha\betanew}
\Big(
E_\mu(\Gamma^{\betanew}_{\nu\gammanew})
-
E_\nu(\Gamma^{\betanew}_{\mu\gammanew})\\
&\quad\qquad
-
\Gamma^{\sigma}_{\mu\nu}\Gamma^{\betanew}_{\sigma\gammanew}
+
\Gamma^{\sigma}_{\nu\mu}\Gamma^{\betanew}_{\sigma\gammanew}
-
\Gamma^{\sigma}_{\mu\gammanew}\Gamma^{\betanew}_{\nu\sigma}
+
\Gamma^{\sigma}_{\nu\gammanew}\Gamma^{\betanew}_{\mu\sigma} \Big)
\th^\mu\wedge\th^\nu \injEl^{\alpha\gammanew}\\
& \quad
- \tfrac14 \left(
\eta_{\mu\gammanew}\eta_{\nu\alpha}
-
\eta_{\nu\gammanew}\eta_{\mu\alpha}
\right)\th^\mu\wedge\th^\nu \injEl^{\alpha\gammanew}
\end{align*}
Moreover, the coefficients of $\th^\mu\wedge\th^\nu \injEl^{\alpha\gammanew}$
are antisymmetric under exchanging $\mu,\nu$
and antisymmetric under exchanging $\alpha,\gammanew$.
\end{lemma}
\begin{proof}
Let $\uo' = \uoAdS+\uo$.
By Lemma \ref{lem:rhodads} and using \eqref{eq:bracketas_l},
\begin{align*}
\dlAdS(\uo)+\tfrac12[\uo,\uo]_{\lAdS}
&=
\dlAdS(\uo')
-\dlAdS(\uoAdS)
+\tfrac12[\uo',\uo']_{\lAdS}
+\tfrac12[\uoAdS,\uoAdS]_{\lAdS}
-[\uoAdS,\uo']_{\lAdS}\\
&=
\tfrac12[\uo',\uo']_{\lAdS}
-\tfrac12[\uoAdS,\uoAdS]_{\lAdS}
\end{align*}
Using \eqref{eq:anchorDsigma},
\begin{align}
[\uo',\uo']_{\lAdS}
&=
\big[E_{\mu}^\nu \th^\mu \DD_\nu
-
\tfrac12\eta_{\alpha\betanew}\Gamma^{\betanew}_{\mu\nu}
\th^\mu \injEl^{\nu\alpha},
E_{\mu'}^{\nu'} \th^{\mu'} \DD_{\nu'}
-
\tfrac12\eta_{\alpha'\betanew'}\Gamma^{\betanew'}_{\mu'\nu'}
\th^{\mu'} \injEl^{\nu'\alpha'}\big]_{\lAdS}\nonumber\\
&=
\th^\mu\wedge \th^{\mu'} [E_{\mu}^\nu  \DD_\nu, E_{\mu'}^{\nu'}  \DD_{\nu'}]_{\lAdS}
-
\eta_{\alpha\betanew} E_{\mu'}^{\nu'} \th^\mu
[\Gamma^{\betanew}_{\mu\nu} \injEl^{\nu\alpha},
\th^{\mu'} \DD_{\nu'}]_{\lAdS}\nonumber\\
&\quad+
\tfrac14\eta_{\alpha\betanew}\eta_{\alpha'\betanew'}
\Gamma^{\betanew}_{\mu\nu}\Gamma^{\betanew'}_{\mu'\nu'}
[\th^\mu \injEl^{\nu\alpha},
\th^{\mu'} \injEl^{\nu'\alpha'}]_{\lAdS}
\label{eq:u'u'}
\end{align}
Consider the three terms separately.
Using 
\eqref{eq:anchorbracket_l} and \eqref{eq:Dsigmaactionformulas},
\begin{align*}
[E_{\mu}^\nu  \DD_\nu, E_{\mu'}^{\nu'}  \DD_{\nu'}]_{\lAdS}
&=
E_{\mu}^\nu \sX_\nu(E_{\mu'}^{\nu'})\DD_{\nu'}
-
\sX_{\nu'}(E_{\mu}^\nu)E_{\mu'}^{\nu'}\DD_\nu
+
E_{\mu}^\nu E_{\mu'}^{\nu'}\th^\alpha([\sX_\nu,\sX_{\nu'}])\DD_\alpha\\
&=
\th^\alpha([E_\mu,E_{\mu'}]) \DD_\alpha\\
E_{\mu'}^{\nu'}[\Gamma^{\betanew}_{\mu\nu} \injEl^{\nu\alpha},\th^{\mu'} \DD_{\nu'}]_{\lAdS}
&=
E_{\mu'}^{\nu'}\Gamma^{\betanew}_{\mu\nu} \anchorlAdS(\injEl^{\nu\alpha})(\th^{\mu'})\DD_{\nu'}
-E_{\mu'}^{\nu'}\anchorlAdS(\DD_{\nu'})(\Gamma^{\betanew}_{\mu\nu})\th^{\mu'}\injEl^{\nu\alpha}\\
&=
\Gamma^{\betanew}_{\mu\nu} 
(\eta^{\mu'\alpha}\th^{\nu}-\eta^{\nu\mu'}\th^{\alpha})
E_{\mu'}^{\nu'}\DD_{\nu'}
-E_{\mu'}(\Gamma^{\betanew}_{\mu\nu})\th^{\mu'}\injEl^{\nu\alpha}\\
[\th^\mu \injEl^{\nu\alpha},
\th^{\mu'} \injEl^{\nu'\alpha'}]_{\lAdS}
&=
\th^\mu \wedge (\eta^{\alpha\mu'}\th^{\nu}-\eta^{\nu\mu'}\th^{\alpha}) \injEl^{\nu'\alpha'}
-
(\eta^{\alpha'\mu}\th^{\nu'}-\eta^{\nu'\mu}\th^{\alpha'})
\wedge\th^{\mu'}\injEl^{\nu\alpha} \\
&\quad+
\th^\mu \wedge \th^{\mu'}(-\eta^{\nu\nu'}\injEl^{\alpha\alpha'}
+\eta^{\alpha\nu'}\injEl^{\nu\alpha'}
+\eta^{\nu\alpha'}\injEl^{\alpha\nu'}
-\eta^{\alpha\alpha'}\injEl^{\nu\nu'})
\end{align*}
Using $\eta_{\alpha\betanew}\Gamma^{\betanew}_{\mu\nu}
=-\eta_{\nu\betanew}\Gamma^{\betanew}_{\mu\alpha}$ one obtains 
\begin{align*}
\th^\mu\wedge \th^{\mu'} [E_{\mu}^\nu  \DD_\nu, E_{\mu'}^{\nu'}  \DD_{\nu'}]_{\lAdS}
&=
\th^\alpha([E_\mu,E_\nu]) \th^\mu\wedge \th^{\nu} \DD_\alpha\\
-
\eta_{\alpha\betanew} E_{\mu'}^{\nu'} \th^\mu
[\Gamma^{\betanew}_{\mu\nu} \injEl^{\nu\alpha},
\th^{\mu'} \DD_{\nu'}]_{\lAdS}
&=
-
2\Gamma^{\betanew}_{\mu\nu}E_{\betanew}^{\alpha}\th^\mu\wedge\th^{\nu} \DD_{\alpha}
-
\eta_{\alpha\betanew}
E_{\nu}(\Gamma^{\betanew}_{\mu\gammanew})
\th^\mu\wedge\th^{\nu}\injEl^{\alpha\gammanew}\\
\tfrac14\eta_{\alpha\betanew}\eta_{\alpha'\betanew'}
\Gamma^{\betanew}_{\mu\nu}\Gamma^{\betanew'}_{\mu'\nu'}
[\th^\mu \injEl^{\nu\alpha},
\th^{\mu'} \injEl^{\nu'\alpha'}]_{\lAdS}
&=
-\eta_{\alpha\betanew}(\Gamma^{\sigma}_{\mu\nu}\Gamma^{\betanew}_{\sigma\gammanew}
+\Gamma^{\sigma}_{\mu\gammanew}\Gamma^{\betanew}_{\nu\sigma}
)\th^\mu \wedge \th^{\nu} \injEl^{\alpha\gammanew}
\end{align*}
Plugging this into \eqref{eq:u'u'} yields
\begin{align*}
[\uo',\uo']_{\lAdS}
&=
\big(\th^\alpha([E_\mu,E_\nu])
-
2\Gamma^{\betanew}_{\mu\nu}E_{\betanew}^{\alpha}\big)\th^\mu\wedge\th^{\nu} \DD_{\alpha}\\
&\quad
-
\eta_{\alpha\betanew}\big(
E_{\nu}(\Gamma^{\betanew}_{\mu\gammanew})
+
(\Gamma^{\sigma}_{\mu\nu}\Gamma^{\betanew}_{\sigma\gammanew}
+\Gamma^{\sigma}_{\mu\gammanew}\Gamma^{\betanew}_{\nu\sigma}
)\big)\th^\mu \wedge \th^{\nu} \injEl^{\alpha\gammanew}
\end{align*}
Antisymmetrizing the coefficients in $\mu\nu$ yields
the first three lines in the lemma.
The same calculation yields 
\begin{align*}
[\uoAdS,\uoAdS]_{\lAdS}
&=
\big( 
\th^\alpha([\sX_\mu,\sX_\nu])
-
(\GammaAdS^{\betanew}_{\mu\nu}-\GammaAdS^{\betanew}_{\nu\mu}) \delta^\alpha_\betanew \big)
 \th^\mu \wedge\th^\nu \DD_\alpha\\
&\quad
+\tfrac12\eta_{\alpha\betanew}
\big(
\sX_\mu(\GammaAdS^{\betanew}_{\nu\gammanew})
-
\sX_\nu(\GammaAdS^{\betanew}_{\mu\gammanew})\\
&\qquad\qquad
-
\GammaAdS^{\sigma}_{\mu\nu}\GammaAdS^{\betanew}_{\sigma\gammanew}
+
\GammaAdS^{\sigma}_{\nu\mu}\GammaAdS^{\betanew}_{\sigma\gammanew}
-
\GammaAdS^{\sigma}_{\mu\gammanew}\GammaAdS^{\betanew}_{\nu\sigma}
+
\GammaAdS^{\sigma}_{\nu\gammanew}\GammaAdS^{\betanew}_{\mu\sigma} \big)
\th^\mu\wedge\th^\nu \injEl^{\alpha\gammanew}\\
&=
\tfrac12(\eta_{\mu\gammanew}\eta_{\nu\alpha}-\eta_{\nu\gammanew}\eta_{\mu\alpha})
\th^\mu \wedge \th^{\nu} \injEl^{\alpha\gammanew}
\end{align*}
where in the last step we use 
$\th^\alpha([\sX_\mu,\sX_\nu]) 
= \GammaAdS^\alpha_{\mu\nu}-\GammaAdS^\alpha_{\nu\mu}$
and \eqref{eq:GammaAdS}.

Antisymmetry of the coefficients under exchanging $\mu\nu$
is clear, antisymmetry under exchanging $\alpha\gammanew$ uses 
$\eta_{\alpha\betanew}\Gamma^{\betanew}_{\mu\nu}=-\eta_{\nu\betanew}\Gamma^{\betanew}_{\mu\alpha}$.
This concludes the proof.
\qed
\end{proof}
\begin{lemma}\label{lem:sigmagoodbasis}
Let $\uI \in \I^2(\MAdS)$. Then 
\begin{align}\label{eq:uIbasis}
\begin{aligned}
\uI &= 
w_{\mu\nu\alpha\beta} 
\big(
(\mu_{\gAdS}^{-1}\otimes \th^\mu\wedge \th^\nu \otimes \pi_+(\th^\alpha\wedge \th^\beta))\\
&\qquad\qquad\oplus 
(\mu_{\gAdS}^{-1}\otimes \th^\mu\wedge \th^\nu \otimes \pi_-(\th^\alpha\wedge \th^\beta))
\big)
\end{aligned}
\end{align}
for unique coefficients $w_{\mu\nu\alpha\beta}\in C^\infty(\MAdS)$ that have Weyl symmetry, that is,
\begin{align}\label{eq:weylsymm}
\begin{aligned}
0 &= w_{\mu\nu\alpha\beta}+w_{\nu\mu\alpha\beta}\\
0 &= w_{\mu\nu\alpha\beta}+w_{\mu\nu\beta\alpha}
\end{aligned}
&&
\begin{aligned}
0 &=
	w_{\mu\nu\alpha\beta}
	+
	w_{\mu\beta\nu\alpha}
	+
	w_{\mu\alpha\beta\nu}\\
0 &= \eta^{\mu\alpha}w_{\mu\nu\alpha\beta}
\end{aligned}
\end{align}
Here $\pi_{\pm}=\frac12(1\mp i \star_{[\gcyl]})$ is the projection 
$\Omega^2(\MAdS)\to\Omega^2_{\pm}(\MAdS)$.
Moreover 
\begin{equation}\label{eq:injui}
\inj(\uI) = w_{\mu\nu\alpha\beta}  \th^\mu \wedge \th^\nu \injEl^{\alpha\beta}
\end{equation}
\end{lemma}
\begin{proof}
Let 
\begin{align*}
W = 
\big\{w \in C^\infty(\MAdS,\R^{4\times4\times4\times4})
\mid 
\text{the components $w_{\mu\nu\alpha\beta}$ of $w$
satisfy \eqref{eq:weylsymm}}
\big\}
\end{align*}
Consider the $C^\infty$-linear map 
$\Phi:W \to \I^2(\MAdS)$ that maps $w$ to \eqref{eq:uIbasis}.
We check that indeed $\Phi(W)\subset\I^2(\MAdS)$:
By direct calculation,
\[ 
\Phi(w) = 
( Q_{ab}(w) \mu_{\gAdS}^{-1}\otimes\sEp^a\otimes \sEp^b )
\oplus 
( \overline{Q_{ab}(w)} \mu_{\gAdS}^{-1}\otimes\sEm^a\otimes \sEm^b)
\]
where we define 
$
Q_{ab}(w) = - 2\eps_{akl} \eps_{bmn} w_{klmn} -  4i \eps_{akl}w_{kl0b}
$, and 
where $\sEpm^1$, $\sEpm^2$, $\sEpm^3$ is the $C^\infty$-basis of $\Omega^2_\pm(\MAdS)$
given by \eqref{eq:Epm} with $\lambda^\mu=\th^\mu$.
Using \eqref{eq:weylsymm} one checks that
$Q_{ab}(w) = Q_{ba}(w)$ and $Q_{aa}(w)=0$,
thus $\Phi(W)\subset\I^2(\MAdS)$, see Remark \ref{rem:I2basis}.
We check that $\Phi$ is an isomorphism.
Both $W$ and $\I^2(\MAdS)$ have rank 10, thus
it suffices to show that $\Phi$ is pointwise injective.
Clearly the composition
\[ 
W \xrightarrow{\Phi} \I^2(\MAdS) \xrightarrow{\up\oplus\um\mapsto \up+\um}
\dens{-1}(\MAdS)\otimesCinf \Omega^2(\MAdS)\otimesCinf \Omega^2(\MAdS)
\]
is injective, thus $\Phi$ is injective.
Thus $\Phi$ is an isomorphism, which proves the first part of the lemma.
The identity \eqref{eq:injui} holds by 
Definition \ref{def:inj} of $\inj$ and of $\injEl^{\alpha\beta}$
in \eqref{eq:Dsdef}, and by $\pi_++\pi_-=\one$.
\qed
\end{proof}
\begin{prop}[From MC-element to metric]\label{prop:MCtoMetric}
Let $u = \uo\oplus\uI \in \gxAdS^1(\MAdS)$.
Expand $\uo = \sum_{\ell=1}^{10} \omega_\ell \otimes \KilEl_\ell$
where $\KilEl_{1},\dots,\KilEl_{10}$ is a basis of $\KilAdS$
and $\omega_1,\dots,\omega_{10}\in\Omega^1(\MAdS)$.
Define the $C^\infty$-linear map $F_{\uo}: \Gamma(T\MAdS) \to \Gamma(T\MAdS)$ by 
\begin{equation}\label{eq:Fdef}
F_{\uo}(V) =  
\tsum_{\ell=1}^{10} \omega_\ell(V) \KilEl_\ell
\end{equation}
If $\one+F_{\uo}$ is pointwise invertible on $\MAdS$ then
\begin{equation}\label{eq:metricdef}
g^{-1} = (\one + F_{\uo})^{\otimes2} \gAdS^{-1}
\end{equation}
defines a smooth Lorentzian metric $g$ on $\MAdS$.
If, in addition, 
\begin{equation}\label{eq:umc}
\dgAdS (u) + \tfrac12[u,u]_{\gxAdS} = 0
\end{equation}
then:
\begin{itemize}
\item 
$\Ric(g)= - 3 g$.
\item 
Expand $\uo$ as in \eqref{eq:u0basis} using the coefficient functions 
$E_\mu^\nu$ and $\Gamma_{\mu\nu}^\alpha$ where $\eta_{\alpha\betanew}\Gamma^\betanew_{\mu\nu} = -\eta_{\nu\betanew}\Gamma^\betanew_{\mu\alpha}$.
Then the vector fields $E_\mu = E_\mu^\nu \sX_\nu$ are an orthonormal frame
for $g$, i.e.~$g(E_\mu,E_\nu)=\eta_{\mu\nu}$; and the connection $\nabla$ defined by 
$\nabla_{E_\mu}E_\nu = \Gamma_{\mu\nu}^\alpha E_\alpha$
is the Levi-Civita connection of $g$.
\item 
Expand $\uI$ as in \eqref{eq:uIbasis} using coefficient functions $w_{\mu\nu\alpha\beta}$.
Let $\Weyl(g)$ be the Weyl curvature of $g$.
Then 
$w_{\mu\nu\alpha\beta}=\frac14\Weyl(g)(E_\mu,E_\nu,E_\alpha,E_\beta)$.
\end{itemize}
The statement holds analogously on sufficiently nice subsets of $\MAdS$,
such as $\MAdSfut$.
\end{prop}
If $\uo=0$ then $g=\gAdS$.
In Proposition \ref{prop:geodesiccompleteness} we show that on $\MAdSfut$,
under smallness assumptions on $\uo$, the metric is 
future causally geodesically complete.
\begin{remark}\label{rem:confmetric}
Note that, using \eqref{eq:AdSSpacetime}, 
the equation \eqref{eq:metricdef} may be rewritten as
\begin{equation*}
((\xi^4)^{2}g)^{-1} 
= (\one + F_{\uo})^{\otimes2}  (-d\tau^{\otimes2} + g_{S^3})^{-1}
\end{equation*}
Thus regularity of $\uo$ along $\confinf$ implies 
regularity of the conformally rescaled metric $(\xi^4)^{2}g$
along $\confinf$ (we will not make this more precise in this paper). 
\end{remark}
\begin{proof}
Since $\uo$ is smooth, also $F_{\uo}$ is smooth,
and then pointwise invertibility of $\one+F_{\uo}$
implies that the inverse of $\one+F_{\uo}$ is smooth. Hence 
\eqref{eq:metricdef} defines a smooth Lorentzian metric.
Using \eqref{eq:anchorDsigma}, for all vector fields $V$ we have
$
F_{\uo}(V) 
= 
(E^\nu_\mu-\delta^\nu_\mu) \th^\mu(V) \sX_\nu
=
\th^\mu(V)E_\mu  - V$.
In particular  
\begin{equation}\label{eq:Eframe}
E_\mu = E_\mu^\nu \sX_\nu = (\one + F_{\uo})(\sX_\mu)
\end{equation}
Thus $g(E_\mu,E_\nu) = \gAdS(\sX_\mu,\sX_\nu) = \eta_{\mu\nu}$
using \eqref{eq:metricdef} and $\gAdS$-orthonormality of $\sX_\mu$,
thus $E_\mu$ is an orthonormal frame for $g$.
The connection $\nabla$ 
is metric relative to $g$ since 
$\eta_{\alpha\betanew}\Gamma_{\mu\nu}^\betanew
=-\eta_{\nu\betanew}\Gamma_{\mu\alpha}^\betanew$.
The MC-equation \eqref{eq:umc} implies in particular that
\[ 
\dlAdS(\uo) + \tfrac12[\uo,\uo]_{\lAdS} = \inj(\uI)
\]
see \eqref{eq:MC12}.
By Lemma \ref{lem:bracketgoodbasis} and Lemma \ref{lem:sigmagoodbasis} this 
is equivalent to the equations
\begin{align}
0
&=
(\Gamma^{\betanew}_{\mu\nu}-\Gamma^{\betanew}_{\nu\mu}) E^\alpha_\betanew 
-
\th^\alpha([E_\mu,E_\nu])
\label{eq:torsioneq}\\
4w_{\mu\nu\alpha\gammanew}
&=
\eta_{\alpha\betanew}
\big(
E_\mu(\Gamma^{\betanew}_{\nu\gammanew})
-
E_\nu(\Gamma^{\betanew}_{\mu\gammanew})
-
\Gamma^{\sigma}_{\mu\nu}\Gamma^{\betanew}_{\sigma\gammanew}
+
\Gamma^{\sigma}_{\nu\mu}\Gamma^{\betanew}_{\sigma\gammanew}
-
\Gamma^{\sigma}_{\mu\gammanew}\Gamma^{\betanew}_{\nu\sigma}
+
\Gamma^{\sigma}_{\nu\gammanew}\Gamma^{\betanew}_{\mu\sigma}\big)\nonumber \\
& \quad
-  \big(
\eta_{\mu\gammanew}\eta_{\nu\alpha}
-
\eta_{\nu\gammanew}\eta_{\mu\alpha}
\big)
\label{eq:riccieq}
\end{align}
The term on the right hand side of \eqref{eq:torsioneq}
equals $\th^\alpha(T(E_\mu,E_\nu))$ with $T$ the torsion
of $\nabla$. Thus $\nabla$ is torsion-free,
thus it is the Levi-Civita connection of $g$.
Denote
\begin{equation*}
\Riem(g)_{\mu\nu\alpha\gammanew} = \Riem(g)(E_\mu,E_\nu,E_\alpha,E_\gammanew)
\end{equation*}
and analogously for $\Weyl(g)$, $\Ric(g)$.
Since $\nabla$ is torsion-free, 
the first term on the right hand side of \eqref{eq:riccieq}
equals $\Riem(g)_{\mu\nu\alpha\gammanew}$, see e.g.~\cite[p36]{HawkingEllis}. 
Thus we have 
\begin{align}\label{eq:2wreta}
4w_{\mu\nu\alpha\gammanew}
&=
\Riem(g)_{\mu\nu\alpha\gammanew}
-  \big(
\eta_{\mu\gammanew}\eta_{\nu\alpha}
-
\eta_{\nu\gammanew}\eta_{\mu\alpha}
\big)
\end{align}
Contracting with $\eta^{\mu\alpha}$, 
using $\eta^{\mu\alpha}w_{\mu\nu\alpha\gammanew}=0$
by Lemma \ref{lem:sigmagoodbasis},
and 
$\eta^{\mu\alpha}\big(
\eta_{\mu\gammanew}\eta_{\nu\alpha}
-
\eta_{\nu\gammanew}\eta_{\mu\alpha}
\big)=-3\eta_{\nu\gammanew}$
yields $\Ric(g)_{\nu\gammanew}=-3\eta_{\nu\gammanew}$.
Thus $\Ric(g)=-3g$.
It remains to show the third item.
By definition of the Weyl curvature,
\begin{align}\label{eq:Rg}
\begin{aligned}
&\Riem(g)_{\mu\nu\alpha\gammanew} 
-
\Weyl(g)_{\mu\nu \alpha\gammanew}\\
&=
\tfrac12 (
	\Ric(g)_{\mu\alpha}\eta_{\nu\gammanew}
	-\Ric(g)_{\mu \gammanew}\eta_{\nu\alpha}
	+\Ric(g)_{\nu \gammanew}\eta_{\mu\alpha}
	-\Ric(g)_{\nu\alpha}\eta_{\mu \gammanew})\\
&\quad- \tfrac16 (\eta_{\mu\alpha}\eta_{\nu \gammanew}-\eta_{\mu \gammanew}\eta_{\nu\alpha}) 
 \RicScalar(g)\\
&=
-\tfrac32 (
	\eta_{\mu\alpha}\eta_{\nu\gammanew}
	-\eta_{\mu \gammanew}\eta_{\nu\alpha}
	+\eta_{\nu \gammanew}\eta_{\mu\alpha}
	-\eta_{\nu\alpha}\eta_{\mu \gammanew})
+2 (\eta_{\mu\alpha}\eta_{\nu \gammanew}-\eta_{\mu \gammanew}\eta_{\nu\alpha}) \\
&=
- \eta_{\mu\alpha}\eta_{\nu\gammanew}
+ \eta_{\mu \gammanew}\eta_{\nu\alpha}
\end{aligned}
\end{align}
where we also use $\Ric(g)=-3g$.
Now the third item follows from \eqref{eq:2wreta}.
\qed\end{proof}
\begin{prop}[From metric to MC-element]\label{prop:MetrictoMC}
Let $g$ be a smooth Lorentzian metric on $\MAdS$ that satisfies
$\Ric(g) = -3g$.
Choose a smooth $g$-orthonormal frame of vector fields
$E_0,\dots,E_3$ on $\MAdS$,
that is, $g(E_\mu,E_\nu)=\eta_{\mu\nu}$. Let $\nabla$ be
the Levi-Civita connection of $g$. 
Define the functions $E_{\mu}^\nu,\,\Gamma^{\alpha}_{\mu\nu}, \,
w_{\mu\nu\alpha\beta}\in C^\infty(\MAdS)$ by 
\[ 
E_\mu = E_\mu^\nu\sX_\nu
\qquad
\nabla_{E_\mu}E_\nu = \Gamma_{\mu\nu}^\alpha E_\alpha
\qquad
w_{\mu\nu\alpha\beta}
=
\tfrac14\Weyl(g)(E_\mu,E_\nu,E_\alpha,E_\beta)
\]
Define $u=\uo\oplus\uI \in \gxAdS^1(\MAdS)$ by 
\begin{align*}
\uo &= 
(E_{\mu}^\nu \th^\mu \DD_\nu
-
\tfrac12\eta_{\alpha\gamma}\Gamma^{\gamma}_{\mu\nu}
\th^\mu \injEl^{\nu\alpha})
-\uoAdS \\
\uI &=
w_{\mu\nu\alpha\beta}
\big(
(\mu_{\gAdS}^{-1}\otimes \th^\mu\wedge \th^\nu \otimes \pi_+(\th^\alpha\wedge \th^\beta))
\oplus 
(\mu_{\gAdS}^{-1}\otimes \th^\mu\wedge \th^\nu \otimes \pi_-(\th^\alpha\wedge \th^\beta))
\big)
\end{align*}
with $\pi_{\pm}=\frac12(1\mp i \star_{[\gcyl]})$.
Then $\dgAdS u + \tfrac12[u,u]_{\gxAdS}=0 $.
Defining $F_{\uo}$ as in \eqref{eq:Fdef},
the map $\one+F_{\uo}$ is pointwise invertible, 
and the metric defined by \eqref{eq:metricdef} is $g$.\\
The statement holds analogously on sufficiently nice subsets of $\MAdS$,
such as $\MAdSfut$.
\end{prop}
\begin{proof}
Recall that the MC-equation is given by the two parts \eqref{eq:MC12}.
By Lemma \ref{lem:bracketgoodbasis} and \ref{lem:sigmagoodbasis}
and the fact that $\nabla$ is torsion free,
\begin{align*}
&\dlAdS (\uo) + \tfrac12 [\uo,\uo]_{\lAdS} - \inj(\uI)\\
&\quad=
\tfrac14\big(
\Riem(g)_{\mu\nu\alpha\beta} 
+ 
(\eta_{\mu\alpha}\eta_{\nu\beta}
-
\eta_{\nu\alpha}\eta_{\mu\beta})
- 
4w_{\mu\nu\alpha\beta} 
\big)
\th^\mu\wedge\th^\nu \injEl^{\alpha\beta}
\end{align*}
see also \eqref{eq:2wreta},
where 
$\Riem(g)_{\mu\nu\alpha\beta}=\Riem(g)(E_\mu,E_\nu,E_\alpha,E_\beta)$.
This vanishes by the calculation \eqref{eq:Rg}, thus \eqref{eq:MC1} holds.
Since $\inj$ is injective (Lemma \ref{lem:injproperties}), to check
\eqref{eq:MC2} it suffices to show  
$
\inj(\dI(\uI) + [\uo,\uI]_{\I}) =0
$.
Using \eqref{eq:injchain}, \eqref{eq:injbracket} and \eqref{eq:MC1},
\begin{align*}
&\inj(\dI(\uI) + [\uo,\uI]_{\I})
=
\dlAdS(\inj(\uI)) + [\uo,\inj(\uI)]_{\lAdS}\\
&\qquad\qquad=
\dlAdS(\dlAdS(\uo)) + \tfrac12\dlAdS[\uo,\uo]_{\lAdS} + [\uo,\dlAdS(\uo)]_{\lAdS} + \tfrac12[\uo,[\uo,\uo]_{\lAdS}]_{\lAdS} = 0
\end{align*}
where the last step uses 
\eqref{eq:dgdifferential_l}, 
\eqref{eq:dgbracket_l},
\eqref{eq:bracketas_l},
\eqref{eq:bracketjacobi_l}.
Pointwise invertibility of $\one+F_{\uo}$
and equality of \eqref{eq:metricdef} and $g$ follow 
from $E_\mu = (\one + F_{\uo})(\sX_\mu)$, see \eqref{eq:Eframe}.
\qed
\end{proof}

\subsection{Future geodesic completeness}
Every element $\uo\in\lAdS^1(\MAdSfut)$
for which $\one+F_{\uo}$ is invertible defines 
a Lorentzian metric $g$ on $\MAdSfut$ via \eqref{eq:metricdef}. 
In Proposition \ref{prop:geodesiccompleteness} we 
identify sufficient conditions on $\uo$ such that 
the metric is future causally geodesically complete.

In the next lemma we write the geodesic
equation in a form that is useful for Proposition \ref{prop:geodesiccompleteness}.
\begin{lemma}\label{lem:geodesicequation}
Let 
$\uo = \sum_{\ell=1}^{10}\omega_\ell \otimes\KilEl_\ell \in \Omega^1(\MAdSfut)\otimesR\KilAdS$.
Define $F_{\uo}$ by \eqref{eq:Fdef},
assume that $\one+F_{\uo}$ is pointwise invertible on $\MAdSfut$,
and define $g$ by \eqref{eq:metricdef}.
Let $s\mapsto \gamma(s)\in\MAdSfut$ be a smooth curve and define 
$\zz(s) \in T_{\gamma(s)}\MAdSfut$ by 
\[ 
\dot{\gamma}(s) = (\one+F_{\uo})\zz(s)
\]
If 
\begin{align}\label{eq:u0vert} 
\anchorlAdS\big(\dlAdS (\uo) + \tfrac12 [\uo,\uo]_{\lAdS}\big)(f) = 0 
\qquad
\forall\, f\in C^\infty(\MAdSfut)
\end{align}
then the following are equivalent:
\begin{itemize}
\item 
$\gamma$ is a geodesic for the metric $g$.
\item 
For all $f\in C^\infty(\MAdSfut)$ and all $\kappa\in\Omega^1(\MAdSfut)$:
\begin{subequations}\label{eq:geodesic}
\begin{align}
\tfrac{d}{ds}f
	&= df(\zz) + \tsum_{\ell=1}^{10}\omega_\ell(\zz) \KilEl_\ell(f)
	\label{eq:geodesicfunc}\\
\tfrac{d}{ds}\kappa(\zz) 
	&= (\nabla^{\gAdS}_{\zz}\kappa)(\zz) + \tsum_{\ell=1}^{10} \omega_\ell(\zz) \Lie_{\KilEl_\ell}(\kappa)(\zz)
	\label{eq:geodesicform}
\end{align}
\end{subequations}
where $\nabla^{\gAdS}$ is the Levi-Civita connection of $\gAdS$.
It is understood that all terms are functions of $s$
by evaluating them at $\gamma(s)$,
for example, $\frac{d}{ds}f$ is a shorthand for $\tfrac{d}{ds}(f\circ\gamma)(s)$
and $df(\zz)$ is a shorthand for $df_{\gamma(s)}(\zz(s))$.
\end{itemize}
\end{lemma}
Note that if $u=\uo\oplus\uI$ solves the MC-equation \eqref{eq:umc},
then $\uo$ satisfies \eqref{eq:u0vert}, using the fact that 
$\anchorlAdS(\inj(\uI))=0$ by \eqref{eq:injprop}.
The condition \eqref{eq:u0vert} asserts that 
the coefficients $\Gamma^\alpha_{\mu\nu}$ in \eqref{eq:u0basis}
are the coefficients of the Levi-Civita connection of $g$.
\begin{proof}
We will implicitly sum repeated indices $\ell$ over $\ell=1\dots10$.
We abbreviate $\frac{d}{ds}$ with a dot $\dot{}$.
We start with preliminary calculations.
Expand
\begin{align}\label{eq:u0expandgeodesic}
\uo = 
\left(E_{\mu}^\nu \th^\mu \DD_\nu
-
\tfrac12\eta_{\alpha\beta}\Gamma^{\beta}_{\mu\nu}
\th^\mu \injEl^{\nu\alpha}\right)
-\uoAdS
\end{align}
as in \eqref{eq:u0basis}, in particular
$\eta_{\alpha\beta}\Gamma^\beta_{\mu\nu} = -\eta_{\nu\beta}\Gamma^\beta_{\mu\alpha}$, 
and set $E_\mu = E_\mu^{\nu}\sX_{\nu}$.
Then $E_\mu = (\one+F_{\uo})(\sX_\mu)$,
see \eqref{eq:Eframe}, and $E_\mu$ is an orthonormal frame for $g$.
Moreover
\begin{equation}\label{eq:gammaz}
\dot{\gamma} = (\one+F_{\uo})(\zz) = (\one+F_{\uo})(\th^\mu(\zz)\sX_\mu) = \th^\mu(\zz) E_\mu
\end{equation}
Let $\nabla^g$ be the Levi Civita connection of $g$.
By \eqref{eq:u0vert} and \eqref{eq:anchorDsigma} 
and Lemma \ref{lem:bracketgoodbasis},
\begin{equation}\label{eq:Gammag}
\nabla^g_{E_{\alpha}}E_\beta = \Gamma^\mu_{\alpha\beta} E_\mu
\end{equation}
Using \eqref{eq:gammaz}, \eqref{eq:Gammag} and the Leibniz rule for the covariant derivative
along a curve, 
\begin{align}\label{eq:gammagamma}
\begin{aligned}
\nabla^g_{\dot{\gamma}} \dot{\gamma}
&=
\nabla^g_{\dot{\gamma}} (\th^\mu(\zz) E_\mu)\\
&=
(\tfrac{d}{ds}\th^\mu(\zz))E_\mu + \th^\mu(\zz) \nabla^g_{\th^\nu(\zz) E_\nu}(E_\mu)\\
&=
(\tfrac{d}{ds}\th^\alpha(\zz))E_\alpha + \th^\mu(\zz)\th^\nu(\zz) \Gamma^\alpha_{\nu \mu} E_\alpha
\end{aligned}
\end{align}
Using \eqref{eq:u0expandgeodesic} and \eqref{eq:anchorDsigma}
and the fact that both 
$\eta_{\alpha\beta}\Gamma^{\beta}_{\mu\nu}$, $\eta_{\alpha\beta}\GammaAdS^{\beta}_{\mu\nu}$
are antisymmetric under exchanging $\alpha\nu$, 
for each $\varsigma=0,1,2,3$ we have 
\begin{align*}
\omega_\ell(\zz) \Lie_{\KilEl_\ell}(\th^\varsigma)(\zz)
&=
-
\tfrac12\eta_{\alpha\beta}(\Gamma^{\beta}_{\mu\nu}-\GammaAdS^{\beta}_{\mu\nu})
\th^\mu(\zz) (\anchorlAdS(\injEl^{\nu\alpha})(\th^\varsigma))(\zz)\\
&=
-
\tfrac12\eta_{\alpha\beta}
(\Gamma^{\beta}_{\mu\nu}-\GammaAdS^{\beta}_{\mu\nu})
\th^\mu(\zz) 
(\eta^{\alpha\varsigma}\th^{\nu}(\zz) - \eta^{\nu\varsigma}\th^{\alpha}(\zz))\\
&=
-
(\Gamma^{\varsigma}_{\mu\nu}-\GammaAdS^{\varsigma}_{\mu\nu})
\th^\mu(\zz) \th^{\nu}(\zz)
\end{align*}
By definition of $\GammaAdS^{\mu}_{\alpha\beta}$ we have
$
(\nabla^{\gAdS}_{\zz}\th^\varsigma)(\zz)
=
- \GammaAdS^{\varsigma}_{\alpha\beta} \th^\alpha(\zz)\th^\beta(\zz)$.
Thus
\begin{align}\label{eq:rhsgeodesic}
(\nabla^{\gAdS}_{\zz}\th^\varsigma)(\zz) + \omega_\ell(\zz) \Lie_{\KilEl_\ell}(\th^\varsigma)(\zz)
&=
- \Gamma^{\varsigma}_{\mu\nu}\th^\mu(\zz) \th^{\nu}(\zz)
\end{align}

We now check that the first item implies the second item.
We have
\begin{align*}
\dot{f} 
&
= df(\dot{\gamma})
= df((\one+F_{\uo})(\zz))
= df(\zz) + \omega_\ell(\zz)\KilEl_\ell(f)
\end{align*}
which shows \eqref{eq:geodesicfunc}.
By \eqref{eq:geodesicfunc} and by the Leibniz rule
for the covariant and the Lie derivative,
it suffices to check \eqref{eq:geodesicform} for $\kappa = \th^\varsigma$.
By \eqref{eq:rhsgeodesic} we have 
\begin{align*}
(\nabla^{\gAdS}_{\zz}\th^\varsigma)(\zz) + \omega_\ell(\zz) \Lie_{\KilEl_\ell}(\th^\varsigma)(\zz)
&=
- \Gamma^{\varsigma}_{\mu\nu}\th^\mu(\zz) \th^{\nu}(\zz)
=
\tfrac{d}{ds}\th^\varsigma(\zz)
\end{align*}
where the second equality uses \eqref{eq:gammagamma},
$\nabla^g_{\dot{\gamma}} \dot{\gamma}=0$ since $\gamma$ is a geodesic,
and linear independence of the $E_\alpha$.
This proves \eqref{eq:geodesicform} for $\kappa = \th^\varsigma$
and hence for all $\kappa$.

We check that the second item implies the first item.
By \eqref{eq:gammagamma} and \eqref{eq:rhsgeodesic}, 
\begin{align*}
\nabla^g_{\dot{\gamma}} \dot{\gamma}
&=
(\tfrac{d}{ds}\th^\alpha(\zz))E_\alpha
-
\left((\nabla^{\gAdS}_{\zz}\th^\alpha)(\zz) + \omega_\ell(\zz) \Lie_{\KilEl_\ell}(\th^\alpha)(\zz)\right)
E_\alpha 
=0
\end{align*}
where the last step follows from \eqref{eq:geodesicform} with $\kappa = \th^\alpha$.\qed
\end{proof}
Recall the vector fields $\Xn_\mu$ in \eqref{eq:Xidef}.
Here we use the vector fields 
\begin{equation}\label{eq:ONB_vf_cyl}
\cylX_0= \p_\tau,\ 
\cylX_1=\tfrac{1}{\hh}\Xn_1,\ 
\cylX_2=\tfrac{1}{\hh}\Xn_2,\ 
\cylX_3=\tfrac{1}{\hh}\Xn_3
\end{equation}
They are an orthonormal frame for $\gcyl=-d\tau^{\otimes2}+\gS$, that is, 
$\gcyl(\cylX_\mu,\cylX_\nu)=\eta_{\mu\nu}$.
Let $\cylth^0=d\tau,\cylth^1,\cylth^2,\cylth^3$ 
be the frame of one-forms dual to \eqref{eq:ONB_vf_cyl}. 
\begin{prop}[Geodesic completeness]\label{prop:geodesiccompleteness}
There exists $\eps\in (0,1]$ such that for all
$\uo=\tsum_{\ell=1}^{10}\omega_\ell \otimes\KilEl_\ell 
\in \Omega^1(\MAdSfut)\otimesR\KilAdS
$  the following holds:
\textbf{If} 
\begin{subequations}\label{eq:asspu0}
\begin{align}
\anchorlAdS\big(\dlAdS(\uo) + \tfrac12[\uo,\uo]_{\lAdS}\big)(f)&\;=\;0
	\qquad \forall f\in C^\infty(\MAdSfut) \nonumber \\
\|\omega_\ell(\cylX_\mu)\|_{L^\infty(\MAdSfut)} 
	&\;\le\; \eps 
	\label{eq:omegainfinf}\\
\tint_0^\infty \|\omega_\ell(\cylX_\mu)\|_{L^\infty(\MAdS_\tau)}\, d\tau 
	& \;<\; \infty
\label{eq:omegainf1}
\end{align}
\end{subequations}
where $\ell=1,\dots,10$ and $\mu=0,1,2,3$,
\textbf{then} the map 
$\one+F_{\uo}$ with $F_{\uo}$ defined by \eqref{eq:Fdef}
is pointwise invertible on $\MAdSfut$;
and the Lorentzian metric $g$ on 
$\MAdSfut$ defined by \eqref{eq:metricdef} satisfies:
$\tau$ is a time function for $g$  
and $g$ is future causally geodesically complete.
Moreover, for every future timelike geodesic $\gamma(s)$ 
there exists a constant $C\ge1$ such that
for all values of the affine parameter $s\in [0,\infty)$:
\begin{equation}\label{eq:timelikeconcl}
C^{-1} \le \xi^4(\gamma(s)) 
\qquad
C^{-1}s \le \tau(\gamma(s))-\tau(\gamma(0)) \le C s
\end{equation}
\end{prop}
\begin{proof}
Instead of specifying $\eps$ up front, 
we will make finitely many smallness assumptions on $\eps$ as we go.
We have
$|\cylth^\mu(F_{\uo}(\cylX_\nu))|
\le \sum_{\ell=1}^{10} |\omega_\ell(\cylX_\nu)| |\cylth^\mu(\KilEl_\ell)|
\lesssim\eps$
using \eqref{eq:omegainfinf} and the fact that 
the Killing fields $\KilEl_\ell$ 
are smooth on $\MAdSclos$ and periodic in $\tau$.
Thus under a smallness assumption on $\eps$, 
the pointwise $\ell^2$-matrix norm of 
$\cylth^\mu(F_{\uo}(\cylX_\nu))$ is bounded by $\frac12$,
thus $\one+F_{\uo}$ is pointwise invertible.
Using \eqref{eq:metricdef} and 
$\gAdS^{-1}=(\xi^4)^{2}\gcyl^{-1}
=(\xi^4)^{2}\eta^{\mu\nu}\cylX_\mu \otimes \cylX_\nu$,
\begin{align*}
g^{-1}(d\tau,d\tau)
&=
(\xi^4)^2\eta^{\mu\nu} d\tau(\cylX_\mu+F_{\uo}(\cylX_\mu)) d\tau(\cylX_\nu+F_{\uo}(\cylX_\nu))\\
&=
(\xi^4)^2
\big( -1 
- 2 d\tau(F_{\uo}(\p_{\tau}))
+ \eta^{\mu\nu} d\tau(F_{\uo}(\cylX_\mu)) d\tau(F_{\uo}(\cylX_\nu))\big)
\end{align*}
Using \eqref{eq:omegainfinf} and 
a smallness assumption on $\eps$,
\[ 
\big|2 d\tau(F_{\uo}(\p_{\tau}))\big|
+ \big|\eta^{\mu\nu} d\tau(F_{\uo}(\cylX_\mu)) d\tau(F_{\uo}(\cylX_\nu))\big|
\le\tfrac12
\]
and then 
\[ 
g^{-1}(d\tau,d\tau) \le (\xi^4)^2(-1+\tfrac12) \le -\tfrac12(\xi^4)^2 <0
\]
This shows that $\tau$ is a time function for $g$.
We now show future causal geodesic completeness.
Let $\gamma:[0,s_*)\to\MAdSfut$ be a maximal geodesic for $g$ with 
\[ 
\gamma(0) \in\MAdSfut \qquad g(\dot\gamma(0),\dot\gamma(0)) = c \in\{0,-1\} \qquad d\tau(\dot\gamma(0))>0
\]
(For timelike geodesics one can assume $c=-1$ by affine reparametrization.)
Then $g(\dot\gamma(s),\dot\gamma(s)) = c$ for all $s\in [0,s_*)$.
Since $\tau$ is a time function for $g$, we further have $d\tau(\dot\gamma(s))>0$ for all $s\in [0,s_*)$.
%
%
Define $\zz(s) \in T_{\gamma(s)}\MAdSfut$ by 
\begin{equation}\label{eq:gammazzz}
\dot{\gamma}(s) = (\one+F_{\uo})\zz(s)
\end{equation}
as in Lemma \ref{lem:geodesicequation}.
Then, suppressing the argument $s$,  
\begin{equation}\label{eq:zbasic}
\gAdS(\zz,\zz)= c 
\qquad 
d\tau(\zz)>0
\end{equation}
The first holds by $\gAdS(\zz,\zz) = g(\dot{\gamma},\dot{\gamma})=c$.
We check the second: We have 
\[ 
0< d\tau(\dot\gamma) = d\tau((\one+F_{\uo})\zz) = d\tau(\zz) + d\tau(F_{\uo}(\zz))
\]
Using 
\eqref{eq:omegainfinf}
and 
$\tsum_{i=1}^3 |\cylth^i(\zz)|^2  \le |d\tau(\zz)|^2$ by 
$\gAdS(\zz,\zz)= c \le 0$ we have
\begin{align*}
|d\tau(F_{\uo}(\zz))|
=
|\cylth^\mu(\zz) d\tau(F_{\uo}(\cylX_\mu))|
\lesssim
\eps \textstyle\sup_{\mu=0,1,2,3}|\cylth^\mu(\zz)|
\lesssim 
\eps |d\tau(\zz)|
\end{align*}
Thus a smallness assumption on $\eps$ yields 
$0  <  d\tau(\zz) + \tfrac12 |d\tau(\zz)|$, 
so $0  <  d\tau(\zz)$.

Define 
\begin{equation}\label{eq:Edef}
\textstyle
E(s) 
= \frac{d\tau(\zz)}{(\xi^4)^2}
= \big(\frac{|c|}{(\xi^4)^2} + \frac{1}{(\xi^4)^4}\sum_{i=1}^3 |\cylth^i(\zz)|^2\big)^{\frac12}
\end{equation}
where, on the right hand side, the dependence on $s$ is implicit.
The second equality uses $\gAdS(\zz,\zz)= c $.
By \eqref{eq:zbasic} we have $E>0$.
Further
\begin{equation}\label{eq:Eth}
\textstyle
\sup_{\mu=0,1,2,3} |\cylth^\mu(\zz)| \le (\xi^4)^2 E
\end{equation}

We have
\begin{align*}
\tfrac{d}{ds}E
=
\textstyle
\frac{1}{(\xi^4)^2}\left(\frac{d}{ds}( d\tau(\zz))
-
2\frac{d\tau(\zz)}{\xi^4}\frac{d}{ds}\xi^4\right)
\end{align*}
By \eqref{eq:geodesic} with $f=\xi^4$ and $\kappa=d\tau$,
\begin{align}
\tfrac{d}{ds}{\xi}^4
&=
d\xi^4(\zz) + \omega_\ell(\zz)\KilEl_\ell(\xi^4) \label{eq:xi4dot}\\
\tfrac{d}{ds} d\tau(\zz)
&=
(\nabla^{\gAdS}_{\zz}d\tau)(\zz) + \omega_\ell(\zz) \Lie_{\KilEl_\ell}(d\tau)(\zz)\nonumber
\end{align}
with implicit sum over $\ell=1\dots10$.
Thus 
\begin{align*}
\tfrac{d}{ds}{E}
&=
\textstyle
\frac{1}{(\xi^4)^2}\Big(
(\nabla^{\gAdS}_{\zz}d\tau)(\zz) 
- 2\frac{d\tau(\zz)}{\xi^4}d\xi^4(\zz) 
+ \omega_\ell(\zz) \big( \Lie_{\KilEl_\ell}(d\tau)(\zz)
- 2\frac{d\tau(\zz)}{\xi^4} \KilEl_\ell(\xi^4)\big)
\Big)
\end{align*}
By direct calculation
$\nabla^{\gAdS} d\tau
=
\tfrac{1}{\xi^4}(d\tau\otimes d\xi^4 + d\xi^4\otimes d\tau)$, thus\footnote{
Note in particular that in the case of pure AdS one has $\tfrac{d}{ds}{E}=0$.}
\begin{align*}
\tfrac{d}{ds}{E}
&=
\omega_\ell(\zz) \big( \tfrac{1}{(\xi^4)^2}\Lie_{\KilEl_\ell}(d\tau)(\zz)
- 2\tfrac{d\tau(\zz)}{(\xi^4)^2} \tfrac{\KilEl_\ell(\xi^4)}{\xi^4}\big)
\end{align*}
Taking the absolute value yields 
\begin{align*}
|\tfrac{d}{ds}{E}|
&\le
|\omega_\ell(\zz)| \big(\tfrac{1}{(\xi^4)^2} |\Lie_{\KilEl_\ell}(d\tau)(\zz)|
+ 2\tfrac{d\tau(\zz)}{(\xi^4)^2} \tfrac{|\KilEl_\ell(\xi^4)|}{\xi^4}\big)
\end{align*}
We have
\begin{subequations}
\begin{align}
\tfrac{d\tau(\zz)}{(\xi^4)^2} &=  E  \label{eq:estgeod1}\\
\tfrac{|\KilEl_\ell(\xi^4)|}{\xi^4} & \lesssim 1 \label{eq:estgeod2}\\
|\Lie_{\KilEl_\ell}(d\tau)(\zz)|
&\lesssim \textstyle
\sup_{\mu} |\cylth^\mu(\zz)| 
\le (\xi^4)^2 E 
 \label{eq:estgeod3}\\
|\omega_\ell(\zz)| 
&\le \textstyle
|\omega_\ell(\cylX_\mu)| |\cylth^\mu(\zz)| 
\lesssim \textstyle \big(\sup_{\ell,\mu} |\omega_\ell(\cylX_\mu)|\big)(\xi^4)^2 E 
\label{eq:estgeod4}
\end{align}
\end{subequations}
Here \eqref{eq:estgeod1} holds by definition of $E$;
\eqref{eq:estgeod2} holds by \eqref{eq:KilAdSTang};
\eqref{eq:estgeod3} holds because $d\tau$, $\KilEl_\ell$ are 
smooth on $\MAdSclos$ and $\tau$-periodic and by \eqref{eq:Eth};
\eqref{eq:estgeod4} holds by \eqref{eq:Eth}.
Thus
\begin{align}\label{eq:dotE1}
|\tfrac{d}{ds}{E}|
\lesssim \textstyle
\big(\sup_{\ell,\mu} |\omega_\ell(\cylX_\mu)|\big) 
(\xi^4)^2 E^2
\end{align}
By \eqref{eq:geodesicfunc} with $f=\tau$, 
\[ 
\tfrac{d}{ds}\tau
=
d\tau(\zz) + \omega_\ell(\zz)\KilEl_\ell(\tau)
=
(\xi^4)^2 E + \omega_\ell(\zz)\KilEl_\ell(\tau)
\]
where, by $|\KilEl_\ell(\tau)|\lesssim1$ and \eqref{eq:estgeod4} and \eqref{eq:omegainfinf},
$$
|\omega_\ell(\zz)\KilEl_\ell(\tau)|\lesssim 
\textstyle
\big(\sup_{\ell,\mu} |\omega_\ell(\cylX_\mu)|\big)(\xi^4)^2 E 
\lesssim \eps (\xi^4)^2 E 
$$
Thus under a smallness assumption on $\eps$ we obtain 
\begin{align}\label{eq:dottau}
\tfrac12 (\xi^4)^2 E \le \tfrac{d}{ds}\tau \le 2(\xi^4)^2 E
\end{align}
In particular $\tfrac{d}{ds}\tau>0$.
Using \eqref{eq:dotE1} and the lower bound in \eqref{eq:dottau},
\[ 
|\tfrac{d}{ds}{E}| \lesssim 
\big(\textstyle\sup_{\ell,\mu} |\omega_\ell(\cylX_\mu)|\big) 
\,E\, \tfrac{d}{ds}\tau 
\]
Thus 
\[ 
\tfrac{d}{d\tau}E 
\lesssim \big(\textstyle\sup_{\ell,\mu} |\omega_\ell(\cylX_\mu)|\big) E
\]
Together with \eqref{eq:omegainf1} this implies that 
there exists a constant $C\ge1$
(independent of $s_*$) such that $E(s) \le C$ for all $s\in [0,s_*)$.
Then \eqref{eq:Eth}, respectively the upper bound in \eqref{eq:dottau}, 
and using $\xi^4\le1$, 
imply that for all $s\in [0,s_*)$:
\begin{equation}\label{eq:unifb}
\textstyle \sup_{\mu} |\cylth^\mu(\zz(s))| \le C
\qquad
\tau(\gamma(s)) -\tau(\gamma(0))\le 2C s
\end{equation}
The bound on $\zz$ implies
$\sup_{\mu} |\cylth^\mu(\dot\gamma(s))| \le2 C$ using \eqref{eq:gammazzz}.
It remains to control $\xi^4$, 
we give separate arguments for $c=-1$ and $c=0$:
\begin{itemize}
\item 
Assume $c=-1$. 
Then \eqref{eq:Edef} implies 
$\frac{1}{\xi^4} \le E \le C
$ and thus for all $s\in[0,s_*)$:
\begin{equation}\label{eq:xi4c-1}
\xi^4(\gamma(s)) \ge C^{-1}
\end{equation}
\item 
Assume $c=0$. 
By \eqref{eq:xi4dot} we have
$\tfrac{d}{ds}{\xi}^4
=
d\xi^4(\zz) + \omega_\ell(\zz)\KilEl_\ell(\xi^4) 
$.
Using \eqref{eq:Edef}, 
\begin{align*}
|d\xi^4 (\zz)| 
	= |\tsum_{i=1}^3 \xi^i \cylth^i(\zz)|
	\le |\vec{\xi}| (\tsum_{i=1}^3 |\cylth^i(\zz)|^2)^{\frac12}
	\le (\xi^4)^2E
\end{align*}
Further \eqref{eq:estgeod2}, \eqref{eq:estgeod4}, \eqref{eq:omegainfinf} yield
$|\omega_\ell(\zz)\KilEl_\ell(\xi^4)|
\lesssim 
\eps (\xi^4)^3E $.
Thus under a smallness assumption on $\eps$, 
and using $E\le C$, we have
$
|\tfrac{d}{ds}{\xi}^4|
\le 
2C(\xi^4)^2
$.
This implies
$
|\frac{d}{ds}(\frac{1}{\xi^4})| \le  2C
$ and therefore
$
|\frac{1}{\xi^4(\gamma(s))}-\frac{1}{\xi^4(\gamma(0))}| \le  2Cs
$. This implies
$
\frac{1}{\xi^4(\gamma(s))} \le \frac{1}{\xi^4(\gamma(0))} + 2C s
$. Thus for all $s\in[0,s_*)$:
\begin{equation}\label{eq:xi4c0}
\xi^4(\gamma(s)) \ge  \tfrac{\xi^4(\gamma(0))}{1 + 2C\xi^4(\gamma(0))s}
\end{equation}
\end{itemize}
The inequalities 
\eqref{eq:unifb}, \eqref{eq:xi4c-1}, \eqref{eq:xi4c0} imply $s_*=\infty$ (completeness).
Namely, if $s_*<\infty$ then the geodesic can be extended across $s_*$,
which contradicts maximality.

It remains to show \eqref{eq:timelikeconcl} in the case when $c=-1$.
We have already shown $\xi^4(\gamma(s)) \ge \frac{1}{C}$ and $\tau(\gamma(s))-\tau(\gamma(0)) \le 2C s$.
Using the lower bound in \eqref{eq:dottau} and 
again $\frac{1}{\xi^4} \le E \le C$ (in particular $\xi^4\le (\xi^4)^2 E$),
we further have
$
\tfrac{1}{2C} \le \tfrac12 \xi^4
 \le \tfrac12 (\xi^4)^2 E \le \tfrac{d}{ds}\tau 
$
which implies 
$\tfrac{1}{2C}s \le \tau(\gamma(s))-\tau(\gamma(0))$.
This proves \eqref{eq:timelikeconcl}.
\qed
\end{proof}

\section{Bases and gauge spaces}\label{sec:bases}

For $\cc\in[0,1)$ define the vector field
\begin{equation}\label{eq:Tbulk}
\TAdS_{\cc} = \p_{\tau} + \cc S  
\qquad \text{where} \qquad S = \tsum_{i=1}^3 \frac{-\xi^i}{\hh} \Xn_i
\end{equation}
using \eqref{eq:Xidef} and $\hh = 1+\xi^4$.
This is smooth on $\MAdSclos$;
timelike relative to $\gcyl$ with 
$\gcyl(\TAdS_{\cc},\TAdS_{\cc}) = -1 + \cc^2 (1-(\xi^4)^2)$;
and for $\cc>0$ outward pointing along $\confinf$.
Set
\[ 
\rr = \smash{(\ngTT)^{\frac12}}
\]

In this section we introduce bases for the modules $\Omega(\MAdSclos)$
and $\I(\MAdSclos)$ that are adapted to the gauge
vector field $\TAdS_{\cc}$, and give explicit definitions
of the gauge subspaces $\OmegaG(\MAdSclos)$ and $\IG(\MAdSclos)$
that already appeared in \eqref{eq:gaugeintro}.
The bases are regular on $\MAdSclos$ (unlike \eqref{eq:Dsdef}).
Using these bases, 
we write down the differential operators $\dlAdS$ and $\dI$,
which appear in the linearized Einstein equations \eqref{eq:MC12lin}, 
and their gauge fixed versions \eqref{eq:SHSK}, 
as matrix differential operators.
We then derive the properties of these operators that are used
to prove Theorem \ref{thm:main}.

The constructions in this section will be made on $\MAdSclos$.
However they are local and can thus also be made
on sufficiently nice subsets of $\MAdSclos$,
in particular $\MAdSfutclos$.
\step
Recall that, unless stated otherwise, 
Greek indices run over $0,1,2,3$;
Latin indices run over $1,2,3$;
and we sum over repeated indices.

\subsection{De Rham complex}

The constructions in this section depend parametrically on $\cc\in[0,1)$.

Recall the frame of vector fields $\Xn_\mu$ on $\MAdSclos$ in \eqref{eq:Xidef},
and let $\Xdual^\mu$ be the dual frame of one-forms on $\MAdSclos$.
Define the frame of one-forms $\thG^\mu$ on $\MAdSclos$ by 
\begin{align}\label{eq:thG}
\thG^0 &= -\gcyl(\TAdS_{\cc},-)
&
\thG^i  &= \Xdual^i - (\intermult_{\TAdS_{\cc}}\Xdual^i)d\tau
\intertext{
One has 
$\intermult_{\TAdS_{\cc}}\thG^i =0$.
The frame of vector fields dual to \eqref{eq:thG} 
is given by}
\VG_0 &= \rr^{-2}\TAdS_{\cc}
&
\VG_i &= \Xn_i + \rr^{-2} \gcyl(\Xn_i,\TAdS_{\cc})\TAdS_{\cc}
\nonumber
\end{align}
Note that the dependence of $\thG^\mu$ and $\VG_\mu$
on $\cc$ is suppressed in the notation.

\begin{definition}\label{def:Omegabasis}
Define the numbers  
\begin{equation*}
\renewcommand{\arraystretch}{1.1}
\begin{array}{c|ccccc}
k & 0 & 1 & 2 & 3 & 4 \\
\hline
\ngG_k^{\Omega} & 1&3&3&1&0
\end{array} 
\qquad
\begin{array}{c|ccccc}
k & 0 & 1 & 2 & 3 & 4 \\
\hline
\ng_k^{\Omega} & 1&4&6&4&1
\end{array} 
\end{equation*}
The number $\ng_k^{\Omega}$ is the $C^\infty$-rank of 
$\Omega^k(\MAdSclos)$; and 
observe that $\ng_k^{\Omega}=\ngG_k^{\Omega} + \ngG_{k-1}^{\Omega}$.
For $k=0\dots4$ define the elements 
$(\eGO_i^k)_{i=1\dots\ngG_k^{\Omega}},
(\eO_i^k)_{i=1\dots\ng_k^{\Omega}}
\in\Omega^k(\MAdSclos)$ by:
\begin{align}
\eGO_1^0 &= 1\nonumber\\
\eGO_1^1 &= \thG^1,\;\eGO_2^1 =\thG^2,\;\eGO_3^1 =\thG^3\nonumber\\
\eGO_1^2 &=\thG^2\wedge\thG^3,\;
    \eGO_2^2=\thG^3\wedge\thG^1,\;
    \eGO_3^2=\thG^1\wedge\thG^2\nonumber\\
\eGO_1^3 &=  \thG^1\wedge\thG^2\wedge\thG^3\nonumber
\\
(\eO^k_i)_{i=1\dots\ng^\Omega_k}&:\; 
	\eGO^k_1,\eGO^k_2,\dots,
	\thG^0\wedge\eGO^{k-1}_1,\thG^0\wedge\eGO^{k-1}_2,\dots\label{eq:OmegaBasis}
\end{align}
Define
\begin{equation}\label{eq:OG}
\OmegaG^k(\MAdSclos) = \SPAN_{C^\infty} \{ \eGO_1^k,\dots,\eGO_{\ngG_k^{\Omega}}^k \}
\end{equation}
\end{definition}
The dependence of \eqref{eq:OmegaBasis}
on $\cc$ is suppressed in the notation.

Clearly the definition of $\OmegaG^k(\MAdSclos)$
in \eqref{eq:OG} agrees with that in \eqref{eq:gaugeintro}.
\begin{lemma}\label{lem:dRbasis}
The elements \eqref{eq:OmegaBasis} are a basis of $\Omega^k(\MAdSclos)$.
For $\omega=\thG^0$ and for $\omega=d\tau$
the map 
$\OmegaG^{k-1}(\MAdSclos)\hookrightarrow \Omega^k(\MAdSclos)$,
$u\mapsto\omega \wedge u$ is pointwise injective, and 
\begin{equation}\label{eq:omegadirectsum}
\Omega^k(\MAdSclos) \;=\; \OmegaG^k(\MAdSclos) \oplus \big(\omega\wedge\OmegaG^{k-1}(\MAdSclos)\big)
\end{equation}
\end{lemma}
\begin{proof}
By inspection; alternatively use \cite[Lemma 29]{MinkowskiPaper}
and Remark \ref{rem:TT}.\qed
\end{proof}
We note that the last lemma in fact holds for all 
$\omega$ with $\gcyl^{-1}(\omega,\omega)<0$ \cite[Lemma 29]{MinkowskiPaper},
but we will not use this in this paper.
\begin{lemma}\label{lem:dRMatrices}
Define
\begin{align}\label{eq:ttee}
\begin{aligned}
\mathfrak{t}^1 &= 
	\left(\begin{smallmatrix}
	0&0&0\\
	0&0&-1\\
	0&1&0
	\end{smallmatrix}\right)&&&
\mathfrak{t}^2 &=
	\left(\begin{smallmatrix}
	0&0&1\\
	0&0&0\\
	-1&0&0
	\end{smallmatrix}\right)&&&
\mathfrak{t}^3 &=
	\left(\begin{smallmatrix}
	0&-1&0\\
	1&0&0\\
	0&0&0
	\end{smallmatrix}\right)\\
\mathfrak{e}^1 &= \left(\begin{smallmatrix}1&0&0\end{smallmatrix}\right)^T&&&
\mathfrak{e}^2 &= \left(\begin{smallmatrix}0&1&0\end{smallmatrix}\right)^T&&&
\mathfrak{e}^3 &= \left(\begin{smallmatrix}0&0&1\end{smallmatrix}\right)^T
\end{aligned}
\end{align}
For $k=0,1,2,3$ define the 
$\ng^\Omega_{k+1}\times\ng^\Omega_k$-matrices 
$\AdRfull{k}^\mu$, $\LdRfull{k}$ by 
\begin{align*}
\AdRfull{0}^0 &= \left(\begin{smallmatrix} 0_{3\times1} \\ 1\end{smallmatrix}\right) &
\AdRfull{0}^i &= \left(\begin{smallmatrix} \mathfrak{e}^i \\ 0 \end{smallmatrix}\right)&
\LdRfull{0} &= \left(\begin{smallmatrix} 0_{3\times1} \\ 0\end{smallmatrix}\right) \\
\AdRfull{1}^0
&=
\left(\begin{smallmatrix}
0_{3\times3}&0_{3\times1}\\
\one_{3} & 0_{3\times1}
\end{smallmatrix}\right)
&\AdRfull{1}^i
&=
\left(\begin{smallmatrix}
\mathfrak{t}^i &0_{3\times1}\\
0_{3\times3} & -\mathfrak{e}^i
\end{smallmatrix}\right)
&\LdRfull{1}
&=
\left(\begin{smallmatrix}
-\cc\hh \xi^j\mathfrak{t}^j &0_{3\times1}\\
\one_{3} &0_{3\times1}
\end{smallmatrix}\right)\\
\AdRfull{2}^0
&=
\left(\begin{smallmatrix}
0_{1\times3}&0_{1\times3}\\
\one_{3} & 0_{3\times3}
\end{smallmatrix}\right)
&\AdRfull{2}^i
&=
\left(\begin{smallmatrix}
(\mathfrak{e}^i)^T &0_{1\times3}\\
0_{3\times3} & -\mathfrak{t}^i
\end{smallmatrix}\right)
&\LdRfull{2}
&=
\left(\begin{smallmatrix}
-2\cc\hh \xi^j(\mathfrak{e}^j)^T & 0_{1\times3}\\
2\one_{3} & \cc\hh \xi^j \mathfrak{t}^j
\end{smallmatrix}\right)\\
\AdRfull{3}^0
&=
\left(\begin{smallmatrix}
1&0_{1\times3}
\end{smallmatrix}\right)
&\AdRfull{3}^i
&=
\left(\begin{smallmatrix}
0 & -(\mathfrak{e}^i)^T
\end{smallmatrix}\right)
&\LdRfull{3}
&=
\left(\begin{smallmatrix}
3 & 2\cc\hh\xi^j (\mathfrak{e}^j)^T
\end{smallmatrix}\right)
\end{align*}
where $\one_{n}$ denotes the $n$-by-$n$ identity matrix
and $0_{m\times n}$ the $m$-by-$n$ zero matrix.
Relative to the basis \eqref{eq:OmegaBasis}, the map 
$\ddR:\Omega^k(\MAdSclos)\to\Omega^{k+1}(\MAdSclos)$
is given by 
\[ 
\AdRfull{k}^\mu \VG_\mu + \tfrac{\cc}{\rr^2}\, \LdRfull{k}
\]
\end{lemma}
\begin{proof}
By the Leibniz rule and
$\ddR f = \VG_\mu(f)\thG^\mu$ for functions $f$,
\[ 
\ddR( \tsum_{i=1}^{\ng^\Omega_k} u_i \eO^k_i ) 
=
\tsum_{i=1}^{\ng^\Omega_k} 
\left(
\VG_\mu(u_i) \thG^\mu \wedge \eO^k_i
+
u_i \ddR(\eO^k_i)
\right)
\]
Thus it remains to check
\begin{align}\label{eq:drmatprf}
\thG^\mu \wedge \eO^k_i = (\AdRfull{k}^\mu)_{ji} \eO^{k+1}_{j}
&&
\ddR(\eO^k_i) = \tfrac{\cc}{\rr^2} (\LdRfull{k})_{ji} \eO^{k+1}_{j}
\end{align}
The first is immediate, e.g.~$\thG^1\wedge \eO^1_2 
= \thG^1\wedge \thG^2 
= \eO^2_3 
=(\AdRfull{1}^1)_{j2} \eO^{2}_{j}$.
Consider the second.
Using 
$[\VG_0,\VG_i] = - \tfrac{\cc}{\rr^2} \VG_i$ and 
$[\VG_i,\VG_j] = \tfrac{\cc^2\hh}{\rr^2}   (\xi^i \VG_j-\xi^j \VG_i)$
one has
\begin{align*}
\ddR(\thG^0)
	&= - \tfrac12\thG^0([\VG_\mu,\VG_\nu]) \thG^\mu \wedge\thG^\nu
	= 0 \\
\ddR(\thG^i)
	&= 
	\tfrac{\cc}{\rr^2} ( \thG^0 \wedge\thG^i - \cc \hh\xi^j \thG^j \wedge\thG^i)
\end{align*}
Now the second in \eqref{eq:drmatprf} holds by direct 
calculation, e.g.~$\ddR(\eO^1_3)
=
\ddR(\thG^3)
=
\tfrac{\cc}{\rr^2} ( \thG^0 \wedge\thG^3 - \cc \hh \xi^j \thG^j \wedge\thG^3)
=
\tfrac{\cc}{\rr^2} ( \eO^2_6 
- \cc \hh(\xi^2 \eO^{2}_1-\xi^1 \eO^2_2 ))
= \tfrac{\cc}{\rr^2} (\LdRfull{1})_{j3} \eO^{2}_{j}$,
for $k=2,3$ one must also use the Leibniz rule for $\ddR$.\qed
\end{proof}
\begin{lemma}\label{lem:dRSHS}
For $k=0,1,2,3$ consider the composition 
\begin{equation}\label{eq:comp}
\arraycolsep=1.4pt
\begin{array}{ccccccccccccc}
\OmegaG^k(\MAdSclos) &\hookrightarrow&
\Omega^k(\MAdSclos) &\xrightarrow{\,\ddR\,}& \Omega^{k+1}(\MAdSclos)
&\twoheadrightarrow& 
\Big(\tfrac{\Omega^{k+1}(\MAdSclos)}{\OmegaG^{k+1}(\MAdSclos)}
\overset{(1)}{\simeq} \thG^0\wedge\OmegaG^{k}(\MAdSclos) \Big)
\end{array}
\end{equation}
where the identification (1) uses \eqref{eq:omegadirectsum} with $\omega=\thG^0$.
Relative to the bases
$\eGO_1^k,\dots,\eGO_{\ngG_k^{\Omega}}^k $ of $\OmegaG^k(\MAdSclos)$
and $\thG^0\wedge\eGO_1^k,\dots,\thG^0\wedge\eGO_{\ngG_k^{\Omega}}^k $
of $\thG^0\wedge\OmegaG^k(\MAdSclos)$, the composition
\eqref{eq:comp} is given by 
\begin{equation}\label{eq:drGF}
\rr^{-2}\,\one_{\ngG_k^{\Omega}}\,\big(\TAdS_{\cc} + k \cc\big)
\end{equation}
This operator is linear symmetric hyperbolic with
\begin{align}\label{eq:dRSHStauandBC}
d\tau(\TAdS_{\cc}) = 1 &&
\TAdS_{\cc}(-\xi^4)|_{\xi^4=0} = \cc
\end{align}
\end{lemma}
\begin{proof}
This holds by Lemma \ref{lem:dRMatrices} and 
$\VG_0 = \rr^{-2}\TAdS_{\cc}$.\qed
\end{proof}

The differential operator in \eqref{eq:MainSHS1} is given 
by ten copies of \eqref{eq:drGF} with $k=1$.

By the second identity in \eqref{eq:dRSHStauandBC}, 
the linear inhomogeneous problem for the operator \eqref{eq:drGF}
with initial data along $\tau=0$
is locally well-posed without imposing boundary conditions on the solution;
for the non-characteristic case $\cc>0$ see \cite[Theorem A1]{Schochet},
for the characteristic case $\cc=0$ see \cite[Theorem A]{Secci},
however we will only use $\cc>0$ in this paper.

\begin{remark}\label{eq:L2}
The operator \eqref{eq:drGF} does not satisfy a global in time $L^2$-bound
for $k=0,1$ and $\cc>0$, in the following sense:
There exists no constant $C>0$
such that for all solutions $u$ of $(\TAdS_{\cc} + k \cc)u=0$
one has $\sup_{\tau\ge0}\tint_{\MAdS_\tau}|u|^2 \muS 
\le C \tint_{\MAdS_0}|u|^2\muS$.
One can obtain global in time $L^2$-bounds 
jointly for the
solution and its first derivatives, 
we will do this for $k=1$ using the next lemma.
\end{remark}
\begin{lemma}\label{lem:dRbig}
Let $n\in\Z_{\ge1}$, $\cc\in[0,1)$, $\drconst\in[0,1]$, 
$u,f\in C^\infty(\MAdSfutclos,\R^{n})$. Set
%
%
\begin{align}
\label{eq:VV}
U_i &= \Xn_iu 
&
F_i &= \Xn_i f
&& (i=1,2,3)
\end{align}
and abbreviate $x^i = \smash{\frac{-\xi^i}{\hh}}$.
The following are equivalent:
\begin{itemize}
\item 
The system 
\begin{align}\label{eq:eu}
(\TAdS_{\cc} + \cc)u = f 
\end{align}
\item 
The system
\begin{subequations}\label{eq:euv}
\begin{align}
(\p_\tau + (1-\drconst) \cc S + \cc)u + \cc \drconst x^j U_j  &= f
	\label{eq:euv1}\\
(\p_{\tau}+\cc S + 2\cc) U_i  &= F_i 
	\label{eq:euv2}
\end{align}
\end{subequations}
\item 
The system 
\begin{align}\label{eq:SHSALdrbig}
(\adRSHS^\mu \Xn_\mu + \LdRSHS) U  = F
\end{align}
where we define 
$U = (u,U_1,U_2,U_3)^T$, $F = (f,F_1,F_2,F_3)^T$ and define
\begin{align}\label{eq:ALdr}
\begin{aligned}
\adRSHS^0 &= \one_{4n}\,,\quad
\adRSHS^i = 
\cc  x^i J_{\drconst}
\qquad
\text{with}
\qquad
J_{\drconst} = 
\left(\begin{smallmatrix}
(1-\drconst)\one_n  &0 &0 &0 \\
0 & \one_n &0 &0 \\
0 &0 &\one_n &0 \\
0 &0 &0 &\one_n
\end{smallmatrix}\right)\\
\LdRSHS &= 
\cc\left(\begin{smallmatrix}
\one_n & \one_n\drconst x^1& \one_n\drconst x^2& \one_n\drconst x^3 \\
0 & 2\one_n &0 &0 \\
0 &0 &2\one_n &0 \\
0 &0 &0 & 2\one_n 
\end{smallmatrix}\right)
\end{aligned}
\end{align}
\end{itemize}
Furthermore, the matrices \eqref{eq:ALdr} satisfy, 
with $\adRSHS=\adRSHS^\mu \Xn_\mu$:
\begin{subequations}\label{eq:dRmatbig}
\begin{align}
\div_{\muCyl}(\adRSHS) - (\LdRSHS+\LdRSHS^T) 
	&\;\le\;  \cc (1-2\drconst)\one_{4n} \label{eq:dRmatbig1}\\
[\Xn_i, \adRSHS] &\;=\; \cc J_{\drconst} \Xn_i \label{eq:dRmatbig2}\\
\adRSHS (-\xi^4) &\;=\; \cc (1-(\xi^4)^2) J_{\drconst}\label{eq:dRmatbig3}
\end{align}
\end{subequations}
where $\muCyl$ is the product measure on $\R\times S^3$.
\end{lemma}
\begin{proof}
We have $S = x^j\Xn_j$ and thus
\begin{equation}\label{eq:TS}
\TAdS_{\cc}
=(\p_\tau + \cc S) 
= \p_\tau + (1-\drconst) \cc S +  \drconst \cc x^j \Xn_j
\end{equation}
\eqref{eq:eu} $\Leftrightarrow$ \eqref{eq:euv1}:
By \eqref{eq:TS} and \eqref{eq:VV}.
\eqref{eq:eu} $\Rightarrow$  \eqref{eq:euv2}:
Apply $\Xn_i$ to \eqref{eq:eu} and use 
$[\TAdS_{\cc},\Xn_i] = - \cc \Xn_i$, \eqref{eq:VV}.
%
%
%
\eqref{eq:euv} $\Leftrightarrow$ \eqref{eq:SHSALdrbig}:
By direct inspection using $S = x^j\Xn_j$.
We check \eqref{eq:dRmatbig}:
One has $\div_{\muCyl}(\Xn_0)=0$, $\div_{\muCyl}(\Xn_j)=3\xi^j$, $\Xn_i(x^j)=\delta_{ij}$.
Thus 
$
\div_{\muCyl}(\adRSHS)
=
\cc J_{\drconst} \div_{\muCyl}(x^i \Xn_i)
=
\cc J_{\drconst} (3 + 3(-1+\xi^4))
=
3 \cc J_{\drconst} \xi^4
$. Thus
\begin{align*}
\div_{\muCyl}(\adRSHS) - (\LdRSHS+\LdRSHS^T)
=
\cc ((1-\drconst) M_0 + \drconst M_1)
\end{align*}
where 
\begin{align*}
M_0 = 
\left(\begin{smallmatrix}
(-2+3\xi^4)\one_{n}   & 0 \\
0 & (-4+3\xi^4)\one_{3n}
\end{smallmatrix}\right)
\quad
M_1 = 
\left(\begin{smallmatrix}
-2\one_{n} & - x^1\one_{n}& - x^2\one_{n}& - x^3\one_{n}\\
- x^1\one_{n}&  & & \\
- x^2\one_{n}& & \mathclap{(-4+3\xi^4)\one_{3n}} & \\
- x^3\one_{n}& & &
\end{smallmatrix}\right)
\end{align*}
We have $M_0 \le \one_{4n}$ and $M_1 \le - \one_{4n}$,
which implies \eqref{eq:dRmatbig1}.
Further 
\begin{align*}
[\Xn_i, \adRSHS]
&=
\Xn_i(\adRSHS^\mu) \Xn_\mu
=
\Xn_i(\cc  x^j J_{\drconst}) \Xn_j 
=
\cc J_{\drconst} \Xn_i(x^j) \Xn_j 
=
\cc J_{\drconst} \Xn_i 
\\
\adRSHS(-\xi^4) 
	&= - \adRSHS^j \xi^j \hh
	= \cc \xi^j \xi^j  J_{\drconst}
	=  \cc (1-(\xi^4)^2)  J_{\drconst}
\end{align*}
by $[\Xn_i,\Xn_\mu]=0$, 
$\Xn_i(x^j)=\delta_{ij}$, 
$\Xn_i(-\xi^4) = -\xi^i \hh$.
Thus \eqref{eq:dRmatbig2}, \eqref{eq:dRmatbig3} hold.
\qed
\end{proof}

\subsection{Weyl complex}

The constructions in this section depend parametrically on $\cc\in[0,1)$.

Define the positively oriented frame of one-forms
\begin{align}\label{eq:thGON}
\thGON^0 &= \rr^{-1}\thG^0 &
\thGON^i &= \hh \Big(\thG^i + 
\tfrac{\cc^2}{\rr(1+\rr)} \xi^i \xi^j \thG^j\Big)
\intertext{
One has $\intermult_{\TAdS_q}\thGON^i=0$
and $\gcyl^{-1}(\thGON^\mu,\thGON^\nu)=\eta^{\mu\nu}$.
The dual frame of vector fields $\VGON_\mu$ is}
\VGON_0 &= \rr^{-1}\TAdS_{\cc}
&
\VGON_i &= \tfrac{1}{\hh}\Big(\VG_i - \tfrac{\cc^2}{1+\rr} \xi^i\xi^j \VG_j\Big)
\end{align}

The dependence of $\thGON^\mu$ and $\VGON_\mu$
on $\cc$ is suppressed in the notation.
\begin{definition}\label{def:Ibasis}
Define the numbers  
\begin{equation*}
\renewcommand{\arraystretch}{1.1}
\begin{array}{c|ccccc}
k & 0 & 1 & 2 & 3 & 4 \\
\hline
\ngG_k^{\I} &0&0&10&6&0
\end{array} 
\qquad
\begin{array}{c|ccccc}
k & 0 & 1 & 2 & 3 & 4 \\
\hline
\ng_k^{\I} &0&0&10&16&6
\end{array} 
\end{equation*}
The number $\ng_k^{\I}$
is the $C^\infty$-rank of $\I^k(\MAdSclos)$;
and observe that $\ng_k^{\I}=\ngG_k^{\I} + \ngG_{k-1}^{\I}$.
For $(abc)\in\{(123),(231),(312)\}$ set
$\EEpm^a = \frac12(\thGON^0\wedge\thGON^a\pm i\thGON^b\wedge\thGON^c)\in \Omega^2_{\pm}(\MAdSclos)$.
Set
\begin{align}\label{eq:traceless_symmetric_matrices}
\begin{aligned}
h_1 &= 
\left(\begin{smallmatrix}
0&1&0\\
1&0&0\\
0&0&0
\end{smallmatrix}\right),&
h_2 &= 
\left(\begin{smallmatrix}
0&0&0\\
0&0&1\\
0&1&0
\end{smallmatrix}\right),&
h_3 &= 
\left(\begin{smallmatrix}
0&0&1\\
0&0&0\\
1&0&0
\end{smallmatrix}\right),\\
h_4 &= 
\left(\begin{smallmatrix}
1&0&0\\
0&-1&0\\
0&0&0
\end{smallmatrix}\right),&
h_5 &= 
\tfrac{1}{\sqrt{3}}\left(\begin{smallmatrix}
1&0&0\\
0&1&0\\
0&0&-2
\end{smallmatrix}\right)
\end{aligned}
\end{align}
Define the following elements of $\I^2(\MAdSclos)$ respectively $\I^3(\MAdSclos)$:
\begin{align*}
	(\eGI_j^2)_{j=1\dots10}:\ & 
	\mu_{\gcyl}^{-1} \otimes
	((h_\ell)_{pp'} \EEp^p\otimes \EEp^{p'})
	\oplus
	cc,\;
	\mu_{\gcyl}^{-1} \otimes
		((ih_\ell)_{pp'}\EEp^p\otimes \EEp^{p'})
		\oplus
		cc\ 
	\\
	(\eGI_j^3)_{j=1\dots6}:\ & 
	\tfrac{1}{2\sqrt{3}}\mu_{\gcyl}^{-1}\otimes\left( 
	2\thGON^1\thGON^2\thGON^3\otimes\EEp^a
	- i \thGON^0\thGON^a(\thGON^b\otimes\EEp^b + \thGON^c\otimes\EEp^c) \right)
	\oplus cc,\\
	&
	i\tfrac{1}{2\sqrt{3}} \mu_{\gcyl}^{-1}\otimes\left( 
		2\thGON^1\thGON^2\thGON^3\otimes\EEp^a
		- i \thGON^0\thGON^a(\thGON^b\otimes\EEp^b + \thGON^c\otimes\EEp^c) \right)
		\oplus cc
\end{align*}
where the index $\ell$ used for $(\eGI_j^2)$ runs over $1\dots5$,
and the index $(abc)$ used for $(\eGI_j^3)$ runs over $\{(123),(231),(312)\}$.
Further $u\oplus cc$ stands for $u\oplus\bar u$;
we suppress the wedge sign;
$\mu_{\gcyl}^{-1}$ is the density associated to $\gcyl$
(see Remark \ref{rem:densityconv}).
For $k=2,3,4$ define the following elements in $\I^k(\MAdSclos)$:
\begin{align}
(\eI^k_j)_{j=1\dots\ng^{\I}_k}:
	\;\;\eGI_1^k,\eGI_2^k,\dots,\thGON^0\eGI_1^{k-1},\thGON^0\eGI_2^{k-1},\dots
	\label{eq:Ibasis_all}
\end{align}
where we use the multiplication in Definition \ref{def:Imod}.
Define
\begin{align}\label{eq:IG}
\IG^k(\MAdSclos) &= \SPAN_{C^\infty} \{ \eGI_1^k,\dots,\eGI_{\ngG_k^{\I}}^k \}
\end{align}
Note that $\IG^2(\MAdSclos) =\I^2(\MAdSclos) $
and that $\IG^4(\MAdSclos)=\{0\}$.
\end{definition}
The dependence of \eqref{eq:Ibasis_all} on $\cc$
is suppressed in the notation.

The definition of $\IG^k(\MAdSclos)$
in \eqref{eq:IG} agrees with that in \eqref{eq:gaugeintro}.
This follows for example from \cite[Lemma 27]{MinkowskiPaper}, 
see also Remark \ref{rem:TT}. 
\begin{remark}\label{rem:TT}
The gauges used here are concrete instances 
of the gauges introduced in \cite{RTgLa14,RTgLa18}.
Further, \eqref{eq:OG} and \eqref{eq:IG} agree with the gauge spaces
in \cite[Section 3.5.3]{Thesis};
the gauge spaces in the reference depend on a choice of 
timelike vector field and representative metric for $[\gcyl]$,
here chosen as $\TAdS_{\cc}$, $\gcyl$.
In \cite[Section 5.4]{MinkowskiPaper} the gauge spaces 
from \cite[Section 3.5.3]{Thesis} 
are used with the vector field
$\p_{\tau}$ and metric $\gcyl$.
After minor reinterpretation, the calculations from \cite[Section 5.4]{MinkowskiPaper}
can also be used for the gauge spaces in this paper. 
\end{remark}

\begin{lemma}\label{lem:Ibasis}
The elements \eqref{eq:Ibasis_all} are a basis of $\I^k(\MAdSclos)$.
Further, for $\omega=\thGON^0$ and for $\omega=d\tau$
the map 
$\IG^{k-1}(\MAdSclos)\hookrightarrow \I^k(\MAdSclos)$,
$u\mapsto \omega u$ (using the multiplication in Definition \ref{def:Imod}) 
is pointwise injective, and 
\begin{equation}\label{eq:Idirectsum}
\I^k(\MAdSclos) \;=\; \IG^k(\MAdSclos) \oplus \omega\IG^{k-1}(\MAdSclos)
\end{equation}
\end{lemma}
\begin{proof}
This linear algebra fact can be checked by direct inspection.
Alternatively see \cite[Lemma 25 and 29]{MinkowskiPaper} and Remark \ref{rem:TT}.
\qed
\end{proof}
We note that the last lemma in fact holds for all 
$\omega$ with $\gcyl^{-1}(\omega,\omega)<0$ \cite[Lemma 29]{MinkowskiPaper},
but we will not use this in this paper.
\begin{lemma}\label{lem:IMatrices}
One has:
\begin{itemize}
\item 
Define the 
5-by-5 matrices $\mathfrak{T}^i$ and 
the 3-by-5 matrices $\mathfrak{E}^i$ by 
\begin{align*}
\mathfrak{T}^1 
&=
\tfrac12\left(\begin{smallmatrix}
0 & 0 & 1 & 0 & 0 \\
 0 & 0 & 0 & 1 & -\sqrt{3} \\
 -1 & 0 & 0 & 0 & 0 \\
 0 & -1 & 0 & 0 & 0 \\
 0 & \sqrt{3} & 0 & 0 & 0
\end{smallmatrix} \right)
&
\mathfrak{E}^1
&=
\tfrac{1}{2}\left(\begin{smallmatrix}
0 & 0 & 0 & -\sqrt{3} & -1 \\
 -\sqrt{3} & 0 & 0 & 0 & 0 \\
 0 & 0 & -\sqrt{3} & 0 & 0 \\
\end{smallmatrix}\right)\\
\mathfrak{T}^2
&=
\tfrac12\left(\begin{smallmatrix}
 0 & -1 & 0 & 0 & 0 \\
 1 & 0 & 0 & 0 & 0 \\
 0 & 0 & 0 & 1 & \sqrt{3} \\
 0 & 0 & -1 & 0 & 0 \\
 0 & 0 & -\sqrt{3} & 0 & 0
\end{smallmatrix} \right)
&
\mathfrak{E}^2
&=
\tfrac{1}{2}\left(\begin{smallmatrix}
-\sqrt{3} & 0 & 0 & 0 & 0 \\
 0 & 0 & 0 & \sqrt{3} & -1 \\
 0 & -\sqrt{3} & 0 & 0 & 0 
\end{smallmatrix}\right)\\
\mathfrak{T}^3
&=
\tfrac12\left(\begin{smallmatrix}
 0 & 0 & 0 & -2 & 0 \\
 0 & 0 & -1 & 0 & 0 \\
 0 & 1 & 0 & 0 & 0 \\
 2 & 0 & 0 & 0 & 0 \\
 0 & 0 & 0 & 0 & 0
\end{smallmatrix}\right)
&
\mathfrak{E}^3
&=
\tfrac{1}{2}\left(\begin{smallmatrix}
0 & 0 & -\sqrt{3} & 0 & 0 \\
 0 & -\sqrt{3} & 0 & 0 & 0 \\
 0 & 0 & 0 & 0 & 2
\end{smallmatrix}\right)
\end{align*}
Recall $\mathfrak{t}^i$ from \eqref{eq:ttee}.
For $k=2,3$ define the matrices $\aISHS{k}^\mu$, $\aIcons{k}^\mu$, $\AIfull{k}^\mu$ by 
\begin{align*}
&\begin{aligned}
\aISHS{2}^0 &= \one_{10}
&
\aISHS{2}^i &= 
\begin{pmatrix}
0_{5\times5} & \mathfrak{T}^i\\
(\mathfrak{T}^i)^T & 0_{5\times5}
\end{pmatrix}\\
\aIcons{2}^0 &= 0_{6\times10} 
&
\aIcons{2}^i &= 
\begin{pmatrix}
0_{3\times5} & \mathfrak{E}^i\\
-\mathfrak{E}^i & 0_{3\times5}
\end{pmatrix}
\end{aligned}
&
\AIfull{2}^\mu
&=
\begin{pmatrix}
\aIcons{2}^\mu\\
\aISHS{2}^\mu
\end{pmatrix}\\[2mm]
&\begin{aligned}
\aISHS{3}^0 &= \one_{6}
&
\aISHS{3}^i &= 
\begin{pmatrix}
0_{3\times3} & (\tfrac12\mathfrak{t}^i)^T \\
\tfrac12 \mathfrak{t}^i & 0_{3\times3}
\end{pmatrix}\\
\aIcons{3}^0 &= 0_{6\times10} 
&
\aIcons{3}^i &= 
\begin{pmatrix}
0_{3\times5}& -\mathfrak{E}^i\\
\mathfrak{E}^i & 0_{3\times5}
\end{pmatrix}
\end{aligned}
&
\AIfull{3}^\mu &= 
\begin{pmatrix}
\aISHS{3}^\mu & \aIcons{3}^\mu
\end{pmatrix}
\end{align*}
Then
\begin{align}\label{eq:Imodmult}
\thGON^\mu  \eI^k_\ell  
&= 
\tsum_{\ell'=1}^{\ng^\I_{k+1}} (\AIfull{k}^\mu)_{\ell' \ell} \eI^{k+1}_{\ell'}
\qquad
(\ell=1\dots\ng^\I_k)
\end{align}
where, on the left hand side, we use the
multiplication in Definition \ref{def:Imod}.

\item 
Define the function $\faux\in C^\infty(\MAdSclos)$ and the matrices $J_{10}$, $J_{6}$ by 
\begin{align}\label{eq:fJ}
\faux &= \tfrac{(1-\cc^2)\rr^2}{\xi^4+\rr}
&
J_{10} &= 
\left(\begin{smallmatrix}
0 & -\one_{5}\\
\one_{5} & 0
\end{smallmatrix}\right)
&
J_{6} &= 
\left(\begin{smallmatrix}
0 &-\one_{3}\\
\one_{3} & 0
\end{smallmatrix}\right)
\end{align}
For $k=2,3,4$ define the $\ng^{\I}_k$-by-$\ng^{\I}_k$ matrices $\NablaMat{k}{\mu}$ by 
\begin{align*}
\NablaMat{2}{0} &= 
-2 \cc^2 \xi^4 \xi^j\aISHS{2}^j\\
\NablaMat{2}{i} &= 
	 2\cc\xi^4 (\cc^2\xi^i \xi^j +\rr^2 \delta_{ij})\aISHS{2}^j
	+ 2 \faux  \eps_{ijb} \xi^j J_{10}\aISHS{2}^b \\
\NablaMat{3}{0} &= 
	-\cc^2\xi^4
	\xi^j\left(\begin{smallmatrix}
	3\aISHS{3}^j & -\aIcons{2}^j \\
	-(\aIcons{2}^j)^T & \aISHS{2}^j
	\end{smallmatrix}\right)\\
\NablaMat{3}{i} 
&= 
	\cc\xi^4 (\cc^2 \xi^i 
	\xi^j
	+\rr^2
	\delta_{ij} 
	)\left(\begin{smallmatrix}
			3\aISHS{3}^j & -\aIcons{2}^j \\
			-(\aIcons{2}^j)^T & \aISHS{2}^j
		\end{smallmatrix}\right)
	+ 
	2 \faux \eps_{ijb} \xi^j 
	\left(\begin{smallmatrix}
	J_{6} \aISHS{3}^b &0\\
	0& J_{10} \aISHS{2}^{b}
	\end{smallmatrix}\right)\\
\NablaMat{4}{0} &= -2 \cc^2 \xi^4 \xi^j \aISHS{3}^j\\
\NablaMat{4}{i} &= 
2 \cc \xi^4(\cc^2\xi^i \xi^j 
+\rr^2\delta_{ij} )\aISHS{3}^j
+ 2 \faux \eps_{ijb} \xi^j J_{6} \aISHS{3}^b
\end{align*}
Then 
\begin{align}\label{eq:Icovariantder}
\mu_{\gcyl}^{-1} \otimes \nabla^{\gcyl}_{\VGON_\mu}(\mu_{\gcyl}^{1}\otimes \eI^k_\ell ) 
&=
\tfrac{1}{\rr^{3}}
\tsum_{\ell'=1}^{\ng^\I_{k}} (\NablaMat{k}{\mu})_{\ell'\ell} \eI^{k}_{\ell'}
\quad
(\ell=1,\dots,\ng^\I_k)
\end{align}
where, on the left hand side, 
we use notation analogous to \eqref{eq:dIpm}.
\item 
For $k=2,3$ define the $\ng_{k+1}^{\I}$-by-$\ng_{k}^{\I}$
matrices $\LIfull{k} = \AIfull{k}^\mu  \NablaMat{k}{\mu}$.
Then
\begin{align}\label{eq:dIbasis}
\dI( \eI^k_\ell ) 
&= 
 \tsum_{\ell'=1}^{\ng^\I_{k+1}} \tfrac{1}{\rr^3} (\LIfull{k})_{\ell' \ell} \eI^{k+1}_{\ell'}
\qquad
(\ell=1,\dots,\ng^\I_k)
\end{align}
For future reference also define
the 10-by-10 matrix $\LISHS{2}$,
the 6-by-10 matrix $\LIcons{2}$,
the 6-by-6 matrix $\LISHS{3}$,
the 6-by-10 matrix $\LIcons{3}$ by 
\begin{align*}
\LIfull{2} 
&= 
\begin{pmatrix}
\aIcons{2}^\mu \NablaMat{2}{\mu}\\
\aISHS{2}^\mu \NablaMat{2}{\mu}
\end{pmatrix}
=
\begin{pmatrix}
\LIcons{2}\\
\LISHS{2}
\end{pmatrix}
&
\LIfull{3} 
&= 
\begin{pmatrix}
\LISHS{3} & \LIcons{3}
\end{pmatrix}
\end{align*}
\end{itemize}
Further, relative to the basis \eqref{eq:Ibasis_all}
the map $\dI:\I^k(\MAdSclos)\to\I^{k+1}(\MAdSclos)$ is given by
\begin{align}\label{eq:dIComponents}
\AIfull{k}^\mu \VGON_\mu + \tfrac{1}{\rr^{3}} \LIfull{k} 
\end{align}
\end{lemma}
The dependence of the matrices on $\cc$ 
is suppressed in the notation.
\begin{proof}
The identities \eqref{eq:Imodmult} and \eqref{eq:Icovariantder} hold
by a lengthy direct calculation.
We make a sample calculation for \eqref{eq:Imodmult},
checking $\thGON^1 \eI^2_3 = (\AIfull{2}^{1})_{\ell'3} \eI^3_{\ell'}$:
We have
\begin{align*}
\thGON^1 \eI^2_3 
&=
\mu_{\gcyl}^{-1} \otimes
	(\thGON^1 \EEp^1\otimes \EEp^3
	+\thGON^1 \EEp^3\otimes \EEp^1
	)
	\oplus
	cc\\
&=
\tfrac12 \mu_{\gcyl}^{-1} \otimes
	(i\thGON^1 \thGON^2 \thGON^3 \otimes \EEp^3
	+\thGON^0 \thGON^3 \thGON^1\otimes \EEp^1
	)
	\oplus
	cc
\intertext{
Further, with implicit sum over $\ell'=1,\dots,\ng^\I_{k+1}$,
}
(\AIfull{2}^{1})_{\ell'3} \eI^3_{\ell'}
	&= 
	\tfrac{\sqrt{3}}{2} \eI^3_6 - \tfrac12 \eI^3_{12}
	=
	\tfrac{\sqrt{3}}{2} \eI^3_6 - \tfrac12 \thGON^0 \eI^2_{6}
	\\
	&=
\Big(\tfrac{\sqrt{3}}{2}i\tfrac{1}{2\sqrt{3}} \mu_{\gcyl}^{-1}\otimes\left( 
		2\thGON^1\thGON^2\thGON^3\otimes\EEp^3
		- i \thGON^0\thGON^3(\thGON^1\otimes\EEp^1 + \thGON^2\otimes\EEp^2) \right)\\
&\qquad-\tfrac12 i \mu_{\gcyl}^{-1} \otimes
		(\thGON^0\EEp^1\otimes \EEp^2+\thGON^0 \EEp^2\otimes \EEp^1)
		\Big) \oplus cc\\
&=
	\tfrac12 \mu_{\gcyl}^{-1} \otimes
	\big(
	i\thGON^1\thGON^2\thGON^3\otimes\EEp^3
	+\thGON^0\thGON^3\thGON^1\otimes\EEp^1 
	\big) \oplus cc
\end{align*}
Thus $\thGON^1 \eI^2_3 = (\AIfull{2}^{1})_{\ell'3} \eI^3_{\ell'}$ as claimed.
We make a sample calculation for \eqref{eq:Icovariantder},
checking $
\mu_{\gcyl}^{-1} \otimes \nabla^{\gcyl}_{\VGON_3}(\mu_{\gcyl}^{1}\otimes \eI^2_1 ) 
=\rr^{-3}(\NablaMat{2}{3})_{\ell'1} \eI^2_{\ell'}$:
We have
\begin{align*}
\mu_{\gcyl}^{-1} \otimes \nabla^{\gcyl}_{\VGON_3}(\mu_{\gcyl}^{1}\otimes \eI^2_1 ) 
&=
\mu_{\gcyl}^{-1} \otimes
	\nabla^{\gcyl}_{\VGON_3} (\EEp^1\otimes \EEp^2+\EEp^2\otimes \EEp^1)
	\oplus
	cc
\end{align*}
Let $\GammaGON^\nu_{\mu\alpha}$ be the 
connection coefficients
$ 
\nabla^{\gcyl}_{\VGON_\mu} \VGON_\alpha = \Gamma^{\nu}_{\mu\alpha} \VGON_\nu
$.
Then
\begin{align*}
\nabla^{\gcyl}_{\VGON_3} \EEp^1
&=
\tfrac12 \nabla^{\gcyl}_{\VGON_3} (\thGON^0\thGON^1+i\thGON^2\thGON^3)\\
&=
-\tfrac12 (
\GammaGON^0_{3 \alpha} \thGON^\alpha \thGON^1
+\GammaGON^1_{3 \alpha}\thGON^0\thGON^\alpha
+i\GammaGON^2_{3 \alpha}\thGON^\alpha\thGON^3
+i\GammaGON^3_{3 \alpha}\thGON^2\thGON^\alpha)
%
\\
&=
\rr^{-3}\big(i\cc\xi^4(\cc^2 (\xi^3)^2 +\rr^2) \EEp^2
+
(\faux \xi^1-i\cc^3\xi^2\xi^3\xi^4)\EEp^3\big)
\end{align*}
where the last step uses (no sum over $j$)
\begin{align*}
\rr^3\GammaGON^0_{3 0} &= 0 &
\rr^3\GammaGON^0_{3 j} &= \cc\xi^4(\cc^2 \xi^3\xi^j  +\rr^2 \delta_{3j})\\
\rr^3\GammaGON^1_{3 0} &= \cc^3\xi^1\xi^3\xi^4 &
\rr^3\GammaGON^1_{3 j} &= -\delta_{3j} \faux \xi^1 \\
\rr^3\GammaGON^2_{3 0} &= \cc^3\xi^2\xi^3\xi^4 &
\rr^3\GammaGON^2_{3 j} &= -\delta_{3j} \faux \xi^2\\
\rr^3\GammaGON^3_{3 0} &= \cc\xi^4(\cc^2 (\xi^3)^2  +\rr^2 ) &
\rr^3\GammaGON^3_{3 j} &= (1-\delta_{3j}) \faux \xi^j
\end{align*}
Similarly, 
\begin{align*}
\rr^3\nabla^{\gcyl}_{\VGON_3} \EEp^2
&=
-i\cc\xi^4(\cc^2 (\xi^3)^2 +\rr^2) \EEp^1
+
(\faux \xi^2+i\cc^3\xi^1\xi^3\xi^4)\EEp^3
\end{align*}
Thus
\begin{align*}
&\rr^3
\mu_{\gcyl}^{-1} \otimes \nabla^{\gcyl}_{\VGON_3}(\mu_{\gcyl}^{1}\otimes \eI^2_1 ) \\
&=
\mu_{\gcyl}^{-1} \otimes
	\big(
	-2i\cc\xi^4(\cc^2 (\xi^3)^2 +\rr^2)(\EEp^1\otimes \EEp^1 - \EEp^2 \otimes \EEp^2)\\
	&\qquad\; \qquad+(\faux \xi^1-i\cc^3\xi^2\xi^3\xi^4)(\EEp^3\otimes\EEp^2 +\EEp^2\otimes\EEp^3)\\
	&\qquad\; \qquad+(\faux \xi^2+i\cc^3\xi^1\xi^3\xi^4)(\EEp^1\otimes \EEp^3+\EEp^3\otimes \EEp^1)
	\big)
	\oplus
	cc\\
&=
	-2\cc\xi^4(\cc^2 (\xi^3)^2 +\rr^2) \eI^2_9
	+\faux \xi^1\eI^2_2-\cc^3\xi^2\xi^3\xi^4\eI^2_7
	+\faux \xi^2\eI^2_3+\cc^3\xi^1\xi^3\xi^4\eI^2_8\\
&=
(\NablaMat{2}{3})_{\ell'1} \eI^2_{\ell'}
\end{align*}
%
as claimed.
The identity \eqref{eq:dIbasis} follows from \eqref{eq:Imodmult} and  \eqref{eq:Icovariantder}, see Definition \ref{def:dI}. 
We check \eqref{eq:dIComponents}. By \eqref{eq:dImod} we have 
$
\dI( u_\ell \eI^k_\ell ) 
= 
\ddR(u_\ell)\eI^k_\ell 
+
u_\ell
\dI( \eI^k_\ell ) 
$ with implicit sum over $\ell=1,\dots,\ng^\I_k$.
By \eqref{eq:Imodmult} and \eqref{eq:dIbasis} we have
\begin{align*}
\ddR(u_\ell)\eI^k_\ell 
&=
\VGON_\mu (u_\ell) \thGON^\mu \eI^k_\ell 
=
(\AIfull{k}^{\mu})_{\ell'\ell} \VGON_\mu (u_\ell) \eI^{k+1}_{\ell'}\\
u_\ell\dI( \eI^k_\ell )
&=
\rr^{-3}  (\LIfull{k})_{\ell' \ell} u_\ell \eI^{k+1}_{\ell'}
\end{align*}
which yields \eqref{eq:dIComponents}.
\qed
\end{proof}
\begin{lemma}\label{lem:dISHS}
For $k=2,3$ consider the composition 
\begin{equation}\label{eq:Icomp}
\arraycolsep=1.4pt
\begin{array}{ccccccccccccc}
\IG^k(\MAdSclos) &\hookrightarrow&
\I^k(\MAdSclos) &\xrightarrow{\,\dI\,}& \I^{k+1}(\MAdSclos)
&\twoheadrightarrow& 
\left(\tfrac{\I^{k+1}(\MAdSclos)}{\IG^{k+1}(\MAdSclos)}
\overset{(1)}{\simeq} \thGON^0\IG^{k}(\MAdSclos) \right)
\end{array}
\end{equation}
where the identification (1) uses \eqref{eq:Idirectsum} with $\omega=\thGON^0$.
Relative to the bases
$\eGI_1^k,\dots,\eGI_{\ngG_k^{\I}}^k $ of $\IG^k(\MAdSclos)$
and $\thGON^0\eGI_1^k,\dots,\thGON^0\eGI_{\ngG_k^{\I}}^k $
of $\thGON^0\IG^k(\MAdSclos)$, the composition
\eqref{eq:Icomp} is given by 
\begin{align}\label{eq:IGF}
\rr^{-3}
\big(\rr^3\aISHS{k}^\mu \VGON_\mu + \LISHS{k}\big)
\end{align}
This operator is symmetric hyperbolic with:
\begin{enumerate}[label=\textnormal{({b\arabic*})}]
\item \label{item:a0_I}
As quadratic forms one has 
\begin{align}\label{eq:a0}
(1-\cc)^2\smash{\one_{\ngG_k^{\I}}}
\;\le\; \rr^3\aISHS{k}^\mu \VGON_\mu(\tau) 
\;\le\; 2 \smash{\one_{\ngG_k^{\I}}}
\end{align}
\item \label{item:Arad}
The eigenvalues of 
$\Aradk{k} \overset{\text{def}}{=} \rr^3 \aISHS{k}^\mu \VGON_{\mu}(-\xi^4)$ are
(each with multiplicity 2)
\begin{equation*}
\rr^2(1-(\xi^4)^2)^{\frac12}\big(\cc(1-(\xi^4)^2)^{\frac12} + n \big) 
\;\text{with}\;
\begin{cases}
\text{$n \in \{0,\pm\tfrac12,\pm1\}$ if $k=2$}\\
\text{$n \in \{0,\pm\tfrac12\}$ if $k=3$}
\end{cases}
\end{equation*}
The eigenvalues of the boundary matrix
$\Aradk{k}|_{\xi^4=0}$ are $(1-\cc^2)(\cc+n)$.
Moreover, if $\cc\in(\frac12,1)$ then $\Aradk{k}$ is invertible on 
$0\le\xi^4 < \tfrac{1}{2\cc}\sqrt{4\cc^2-1}$.
%
\end{enumerate}
\end{lemma}
\begin{proof}
The formula \eqref{eq:IGF} is a direct consequence of
Lemma \ref{lem:IMatrices}.
The matrices $\aISHS{k}^\mu$ are symmetric.
Using $\VGON_0(\tau)=\rr^{-1}$ and $\VGON_i(\tau)=-\cc\rr^{-1}\xi^i$,
\begin{equation}\label{eq:Atau}
\rr^{3}\aISHS{k}^\mu \VGON_\mu(\tau) 
= 
\rr^{2} (\one_{\ngG_k^{\I}} - \cc Z_k)
\qquad
\text{where}
\qquad
Z_k = \xi^i \aISHS{k}^i
\end{equation}
(recall $\ngG_2^{\I}=10$, $\ngG_3^{\I}=6$).
The eigenvalues of $Z_k$ are 
(each with multiplicity $2$)
\begin{align}\label{eq:EVZ}
n (1-(\xi^4)^2)^{\frac12} 
\qquad\text{with}\qquad
\begin{cases}
\text{$n \in \{0,\pm\tfrac12,\pm1\}$ if $k=2$}\\
\text{$n \in \{0,\pm\tfrac12\}$ if $k=3$}
\end{cases}
\end{align}
Thus the eigenvalues of \eqref{eq:Atau} are
$\rr^2(1 - \cc n (1-(\xi^4)^2)^{\frac12})$,
which implies \eqref{eq:a0}.

Using $\VGON_{0}(-\xi^4)=\cc\rr^{-1}(1-(\xi^4)^2)$ and
$\VGON_{i}(-\xi^4)=-\rr^{-1}\xi^i$ one has 
\begin{equation}\label{eq:Aradformula}
\Aradk{k} =  \rr^2 ( \cc(1-(\xi^4)^2) \one_{{\ngG_k^{\I}}} - Z_k)
\end{equation} 
Now use \eqref{eq:EVZ} to conclude \ref{item:Arad}.
\qed
\end{proof}
\begin{remark}\label{rem:isystem}
The $k=2$ instance of \eqref{eq:IGF} 
corresponds to the linear operator in \eqref{eq:MainSHS2}.
For $\cc\in (\frac12,1)$, the boundary matrix $\Aradk{2}|_{\xi^4=0}$
has one negative and four positive eigenvalues, each with multiplicity two.
The dissipative boundary condition \eqref{eq:MainBC}
constrains $\uI|_{\xi^4=0}$ to lie in a codimension two subspace
on which $\Aradk{2}|_{\xi^4=0}$ is positive definite,
see Lemma \ref{lem:IBC}, and yields (together
with the corner conditions in Definition \ref{def:comp})
a locally well-posed initial boundary value problem \cite[Theorem A1]{Schochet}.

The $k=3$ instance of \eqref{eq:IGF} will be used in the 
proof of Corollary \ref{cor:main} to show that the linearized
constraints propagate.
For $\cc\in (\frac12,1)$ all 
eigenvalues of $\Aradk{3}|_{\xi^4=0}$ are positive,
and thus the linear inhomogeneous problem is locally 
well-posed without imposing 
boundary conditions \cite[Theorem A1]{Schochet}.
\end{remark}

Recall that $\EEpm^a = \frac12(\thGON^0\wedge\thGON^a\pm i\thGON^b\wedge\thGON^c)$ for $(abc)\in\{(123),(231),(312)\}$. 
Define the bivectors
$\EEdualpm_a = \VGON_0\wedge\VGON_a\mp i\VGON_b\wedge\VGON_c$.
One has 
$\EEpm^i(\EEdualpm_a) = \delta_{ia}$ and  $\EEpm^i(\EEdualmp_a) = 0$.
We denote by $\I^2_\pm|_{p}$ the fiber of the bundle $\I^2_{\pm}$ at 
the point $p\in\MAdSclos$.
\begin{lemma}\label{lem:IBC}
At every boundary point $p\in \confinf$ define
\[ 
M^{jk}_p = \tfrac12((\delta_{jk}-\xi^j\xi^k) - i \eps_{jk\ell}\xi^\ell)|_p
\]
Define the $\C$-linear maps $\pi_{\pm,p}: \I^2_\pm|_{p} \to \I^2_\pm|_{p}$ by 
\begin{align*}
\pi_{+,p}(\up)
&\;=\; M^{jk}_p M^{ab}_p \omega(\EEdualp_k) \omega'(\EEdualp_b) 
\,\mu \otimes \EEp^j \otimes \EEp^a\\
\pi_{-,p}(\um)
&\;=\; \overline{M^{jk}_p} \, \overline{M^{ab}_p} \omega(\EEdualm_k) \omega'(\EEdualm_b) 
\,\mu \otimes \EEm^j \otimes \EEm^a
\end{align*}
where we write $\upm=\mu\otimes\omega\otimes\omega'$ 
using Sweedler notation in Remark \ref{rem:Sweedler}.
Define
$$
\pi_p:\; \I^2|_{p} \to \I^2|_{p}
\qquad
\pi_p(\up\oplus \um)  
=
\pi_{+,p}(\up)\oplus \pi_{-,p}(\um) $$
This is $\R$-linear and 
has the following properties:
\begin{enumerate}[label=\textnormal{({c\arabic*})}]
\item \label{item:pirankproj}
The map $\pi_{p}$ has rank $2$ and is a projection ($\pi^2_p=\pi_p$).
\item \label{item:pibasis}
Relative to the basis \eqref{eq:Ibasis_all}, the map $\pi_p$
is given by the symmetric matrix 
\begin{equation}\label{eq:PimatZ}
\piRadMat_p = 
\tfrac23
(Z + \one_{10})
(Z + \tfrac12\one_{10})
Z 
(Z -\tfrac12\one_{10})|_{p}
\quad \text{where}\quad Z = \xi^i \aISHS{2}^i
\end{equation}
\item \label{item:piArad}
The eigenvalues of the boundary matrix $\Aradk{2}|_{p}$ 
are
$\cc-1,\cc-\frac12,\cc,\cc+\frac12,\cc+1$ times 
$1-\cc^2$, each with multiplicity two.
The eigenspace of $(1-\cc^2)(\cc-1)$ is $\image(\piRadMat_p)$,
and the direct sum of the remaining eigenspaces is 
$\ker(\piRadMat_p)$.
In particular, if $\cc\in(\frac12,1)$
then $\Aradk{2}|_{p}$ is positive definite on $\ker(\piRadMat_p)$.
\end{enumerate}
\end{lemma}
The map $\pi_p$ introduced in this lemma 
agrees with the map \eqref{eq:BCintro} in the 
introduction (by equivariance under $\SO(3)$-rotations 
of the equator it suffices to check this at one single point,
which is a linear algebra calculation).
In particular the map $\pi_p$ does not depend on the parameter $\cc$.
\begin{proof}
The map $\pi_{\pm,p}$ indeed maps to $\I^2_\pm|_p$
using
$M^{jk} M^{jb}=0$, $M^{jk} M^{ab}=M^{ak} M^{jb}$, 
see Remark \ref{rem:I2basis}.
Thus $\pi_p$ indeed maps to $\I^2|_p$.
We check the properties:

\ref{item:pibasis}: By direct calculation.

\ref{item:pirankproj}: 
One has $\pi_p^2=\pi_p$ using $M^{jk}M^{kb} = M^{jb}$,
the rank is $2$ since $\tr(\piRadMat_p)=2$.

\ref{item:piArad}:
Recall the eigenvalues of $Z=Z_2$ in \eqref{eq:EVZ}.
By \eqref{eq:PimatZ} the map $\piRadMat_p$ is the
identity on the $1$ eigenspace of $Z|_p$ and zero on the remaining
eigenspaces of $Z|_p$.
Thus by \eqref{eq:Aradformula} it is the 
identity on the $(1-\cc^2)(\cc-1)$ eigenspace of $\Aradk{2}|_p$
and zero on the remaining eigenspaces of $\Aradk{2}|_p$.
\qed
\end{proof}

Recall that $\Xdual^\mu$
is the frame of one-forms 
dual to $\Xn_\mu$ in \eqref{eq:Xidef},
and $\Xdual^0=d\tau$.
\begin{definition}[Corner conditions]\label{def:comp}
Let 
\begin{align*}
\udata_\I\in\pbI^2(\MAdSclos_0) && \FI\in\I^3(\MAdSfutclos)
\end{align*}
Using the basis \eqref{eq:Ibasis_all} define 
$\udata_\I' = (\udata_1,\dots,\udata_{10})^T$ 
by $\udata_\I = \sum_{\ell=1}^{10} \udata_\ell \eGI_\ell^2|_{\tau=0}$
and $\FI' = (f_1,\dots,f_{10})^T$ by 
$\FI = \sum_{\ell=1}^{10} f_\ell \thGON^0\eGI_\ell^2\mod \IG^3(\MAdSfutclos)$.
%
Define 
\begin{align*}
G = - (a^0)^{-1} \left( a^j \Xn_j + \LISHS{2} \right)
\qquad
\text{where}
\qquad
a^\nu = \Xdual^\nu(\rr^3 \aISHS{2}^\mu \VGON_\mu)
\end{align*}
and where the matrix $a^0$ is invertible by \ref{item:a0_I}.
For $N\in\Z_{\ge0}$ we say that 
$\udata_\I$ and $\FI$ satisfy the $N$-th corner condition
iff
\begin{align}\label{eq:compcond}
0=
\piRadMat_p
\big(G^{n} \udata_{\I}'
+ 
\tsum_{\ell=0}^{n-1} G^\ell\p_{\tau}^{n-1-\ell} \rr^3 (a^0)^{-1} \FI'
 \big)\big|_p
\qquad
\begin{aligned}
&\forall p\in\confinf\cap\MAdSclos_0\\
&\forall n\in\{0,\dots,N\}
\end{aligned}
\end{align}
Note that the condition \eqref{eq:compcond} 
depends parametrically on $\cc\in[0,1)$.
\end{definition}

The corner conditions \eqref{eq:compcond} are 
finitely many differential conditions on $\udata_{\I}$ and $\FI$
evaluated along the corner $\confinf\cap\MAdSclos_0$. 
They are satisfied in particular when $\udata_{\I}$ and $\FI$
vanish near the corner. 
The operator $G$ involves radial and angular derivatives,
the coefficient of the radial derivative $S$ is $-(1-(\xi^4)^2)^{-1}(a^0)^{-1}\Aradk{2}$
and thus invertible near the corner when $\cc\neq0$ and $\cc\neq\frac12$,
and commutes with $\piRadMat$ (after extending $\piRadMat$ to 
a neighborhood of the corner).
\begin{lemma}\label{lem:neccomp} 
If $\uI\in\I^2(\MAdSfutclos)$ and 
$\FI\in\I^3(\MAdSfutclos)$ satisfy 
\begin{align}\label{eq:inhbcnec}
\dI(\uI) = \FI
&&
\pi_{p}(\uI|_p) = 0
	\;\;\forall p\in\confinf\cap \MAdSfutclos
\end{align}
then $\uI|_{\tau=0}$ and
$\FI$ satisfy the N-th corner condition \eqref{eq:compcond}
for all $N\in\Z_{\ge0}$.
\end{lemma}

In the last lemma the solution $\uI$ is assumed to be infinitely differentiable.
Under finite differentiability assumptions,
the corner conditions \eqref{eq:compcond} need 
only hold for a single finite $N$, see also 
\cite[Theorem A1]{Schochet} and \cite{Rauch}.
\begin{proof}
Define $\uI' = (u_1,\dots,u_{10})^T$ 
by $\uI = \sum_{\ell=1}^{10} u_\ell \eGI_\ell^2$
and $F_{\I}'$, $a^\nu$ as in Definition \ref{def:comp}.
By \eqref{eq:IGF} we have
$\left(a^\mu \Xn_\mu + \LISHS{2}\right)\uI'
=
\rr^3 \FI'$, thus
\begin{align*}
\p_{\tau}\uI'
=
G \uI'
+
\rr^3 (a^0)^{-1} \FI'
\end{align*}
Iterating this identity and using 
$[G,\p_\tau]=0$, $[\rr^3 (a^0)^{-1},\p_\tau]=0$ yields
\begin{align*}
\p_{\tau}^{n}\uI'
&=
G^n \uI'
+
\tsum_{\ell=0}^{n-1} \p_{\tau}^{n-1-\ell} G^\ell \rr^3 (a^0)^{-1} \FI'
\qquad
\forall n\in\Z_{\ge0}
\end{align*}
We evaluate this at $p\in\confinf\cap\MAdSclos_0$ and apply $\piRadMat_p$. 
Then the left hand side vanishes
by \eqref{eq:inhbcnec} and $[\piRadMat,\p_{\tau}]=0$;
the right hand side yields the right hand side in \eqref{eq:compcond}
with $\udata_{\I}' = \uI'|_{\tau=0}$,
using the fact that $G$ commutes with restriction 
to $\MAdSclos_0$. 
\qed
\end{proof}
We collect properties of the operator \eqref{eq:IGF} with $k=2$ (rescaled by $\rr^3$)
that will be used to derive the energy estimates for $\uI$ in Theorem \ref{thm:main}.
\begin{lemma} \label{lem:Iprop}
The operator \eqref{eq:IGF} with $k=2$ has the following properties:
\begin{enumerate}[label=\textnormal{({d\arabic*})}]
\item \label{item:LP_I}
As quadratic forms one has 
\begin{align}\label{eq:LPterm}
\div_{\muCyl}\big(\rr^3\aISHS{2}^\mu \VGON_\mu\big) - (\LISHS{2} + \LISHS{2}^T)
\le -3 \cc (1-\cc)^2\xi^4 \one_{10} 
\end{align}
We note that $\LISHS{2}$ is in fact symmetric.
\item \label{item:RRT}
Define the 10-by-10 matrices 
\begin{equation}\label{eq:INi}
N_i =   \tfrac12 \big(- \xi^i +
	 \tfrac{\Xn_i(\rr^3)}{\rr^3}\big) \one_{10} 
		+ \tfrac{2\cc^2\hh}{1+\rr}  \eps_{ijk} \xi^j J_{10}\aISHS{2}^k
\end{equation}
with $J_{10}$ in \eqref{eq:fJ}.
Define the 30-by-30 matrix
\[ 
R = 
(\Xn_i(a^j) - ((N_i)^T a^j + a^j N_i))_{i,j=1,2,3}
\quad \text{with}\quad
a^\nu = \Xdual^\nu(\rr^3\aISHS{2}^\mu \VGON_\mu)
\]
That is, $R$ is a 3-by-3 block matrix, where each block is a 10-by-10 matrix.
Then as quadratic forms one has 
$R+R^T \ge 2\cc(1-\cc)^2 \xi^4 \one_{30}$.
\item \label{item:rotinvariacne}
Define 
$\Vrot_i = \frac12 \eps_{ijk}L_{jk} + 2 J_{10} \aISHS{2}^i$ using 
$L_{jk}=\xi^j\p_{\xi^k}-\xi^k\p_{\xi^j}$ in \eqref{eq:confkil}.
Then
$[\Vrot_i, \rr^3\aISHS{2}^\mu \VGON_\mu + \LISHS{2} ]=0$,
and along $\confinf$ one has $[\Vrot_i,\piRadMat]=0$.
\end{enumerate}
\end{lemma}
\begin{proof}
\ref{item:LP_I}:
Using 
$\div_{\muCyl}(\Xn_0)=0$ and 
$\div_{\muCyl}(\Xn_i)=3\xi^i$ one obtains
\begin{align*}
\VGON_0(\rr^{3}) &= -3\cc^3\xi^4(1-(\xi^4)^2)
&
\div_{\muCyl}(\VGON_0) &= \cc\rr^{-3}\xi^4(3-2\cc^2(1-(\xi^4)^2))\\
\VGON_i(\rr^{3}) &= 3\cc^2\xi^4 \xi^i
&
\div_{\muCyl}(\VGON_i) &= \rr^{-3}\xi^i(2\faux-\cc^2\xi^4)
\end{align*}
with $\faux$ in \eqref{eq:fJ}.
Using the formulas for $\aISHS{2}^\mu$ in Lemma \ref{lem:IMatrices} one checks that 
$\aISHS{2}^i J_{10}\aISHS{2}^k - \aISHS{2}^k J_{10} \aISHS{2}^i
	= \tfrac12 \eps_{ink} \aISHS{2}^n$ and $\aISHS{2}^i\aISHS{2}^i=\frac32\one_{10}$.
Further using $\LISHS{2} = \aISHS{2}^\mu \NablaMat{2}{\mu}$
and the formulas for $\NablaMat{2}{\mu}$ in Lemma \ref{lem:IMatrices},
one obtains 
\begin{align}\label{eq:LPformula}
\begin{aligned}
&\div_{\muCyl}(\rr^{3}\aISHS{2}^\mu \VGON_\mu) - (\LISHS{2} + \LISHS{2}^T)\\
&\quad=
-\cc\xi^4\big(
\big( 3 - \cc^2(1-(\xi^4)^2) \big)\one_{10}
-6\cc Z
+4 \cc^2Z^2\big)
\end{aligned}
\end{align}
where $Z = \xi^i \aISHS{2}^i$.
Together with \eqref{eq:EVZ} we obtain
that the eigenvalues of \eqref{eq:LPformula} are 
$- \cc\xi^4 (2+\rr^2)$,
$-3 \cc\xi^4 (1 \pm \cc\sqrt{1-(\xi^4)^2} )$,
$-3 \cc\xi^4 ( 2(1\pm \cc\sqrt{1-(\xi^4)^2})-\rr^2 )$.
%
Each eigenvalue is less than $-3 \cc (1-\cc)^2\xi^4$,
which proves \eqref{eq:LPterm}.

\ref{item:RRT}:
Denote 
$R_{ij} = \Xn_i(a^j) - (N_i^T a^j + a^j N_i)$.
We check that
\begin{equation}\label{eq:Rijformula}
R_{ij}  
	= \cc 
	\big((\cc^2-\tfrac{1}{\hh})\xi^i\xi^j + \rr^2 \delta_{ij}\big)\left(\one_{10}-\cc Z\right)
\end{equation}
By definition of $N_i$ and by 
$\Xn_i(a^j) =  \rr^{-3}\Xn_i(\rr^{3}) a^j + \rr^{3}\aISHS{2}^\mu \Xn_i(\Xdual^j(\VGON_\mu))$,
\begin{align*}
R_{ij} 
&= 
\rr^3 \aISHS{2}^\mu \Xn_i(\Xdual^j(\VGON_\mu)) 
+ \xi^i a^j
+ \tfrac{2\cc^2\hh}{1+\rr} \eps_{ikl} \xi^k
\big(\aISHS{2}^l J_{10} a^j - a^j J_{10}\aISHS{2}^l\big)
\end{align*}
We plug in $a^j = \rr^3\aISHS{2}^\mu \Xdual^j(\VGON_\mu)$.
Then, in the last term,
we consider the $\mu=0$ and the $\mu=1,2,3$ term separately,
where we use $\aISHS{2}^l J_{10}=J_{10}\aISHS{2}^l $
respectively (with $\mu=b$), 
$- \aISHS{2}^l J_{10} \aISHS{2}^b + \aISHS{2}^b  J_{10}\aISHS{2}^l 
= -\frac12 \eps_{bls}\aISHS{2}^s$.
This yields 
\begin{align*}
R_{ij}
&= 
\rr^3 \aISHS{2}^\mu \Xn_i(\Xdual^j(\VGON_\mu)) 
+ \rr^3 \xi^i \aISHS{2}^\mu \Xdual^j(\VGON_\mu)\\
&\quad- \tfrac{\cc^2\hh \rr^3}{1+\rr} 
( \Xdual^j(\VGON_i) Z- \Xdual^j(\VGON_k) \xi^k \aISHS{2}^i)
\end{align*}
By direct calculation,
\begin{align*}
\Xdual^j(\VGON_0)
&=
-\tfrac{\cc\xi^j}{\hh \rr}
&
\Xdual^j(\VGON_k)
&=
\tfrac{\delta_{jk}}{\hh} + \tfrac{\cc^2\xi^j\xi^k}{\hh \rr(1+\rr)}\\
\Xn_i(\Xdual^j(\VGON_0)) 
&= \tfrac{\cc}{\rr}(\delta_{ij}+\tfrac{\cc^2\xi^4}{\rr^2} \xi^i\xi^j)
&
\Xdual^j(\xi^k\VGON_k)&=\tfrac{\xi^j}{\hh \rr}
\end{align*}
Plugging this into the expression for $R_{ij}$  yields 
\begin{align}
&R_{ij}
= 
\cc \rr^2 (\delta_{ij}+(\tfrac{\cc^2\xi^4}{\rr^2}-\tfrac{1}{\hh})\xi^i\xi^j)\one_{10}
+
\rr^3 \aISHS{2}^k \Xn_i(\Xdual^j(\VGON_k)) \nonumber\\
&\,
- (\tfrac{\cc^2\hh \rr^3}{1+\rr}\tfrac{\delta_{ij}}{\hh} 
	+ \tfrac{\cc^2 \rr^2}{1+\rr}(\tfrac{\cc^2 }{1+\rr}-\tfrac{1}{\hh}) \xi^i\xi^j ) Z
+ \tfrac{\cc^2 \rr^2}{1+\rr}  \xi^j \aISHS{2}^i + \tfrac{\rr^3}{\hh}  \xi^i \aISHS{2}^j 
\label{eq:xiaj}
\end{align}
Furthermore one checks that
\begin{align*}
\Xn_i(\Xdual^j(\VGON_k))
&=\textstyle
\frac{-\cc^2}{\rr(1+\rr)} (\xi^k\delta_{ji}+\xi^j\delta_{ki})
-
\frac{1}{\hh}
\big( \delta_{kj}
- \cc^{2}\frac{1+\rr-\cc^2\hh(1+\hh \rr)}{\rr^3(1+\rr)^2} \xi^k\xi^j\big)\xi^i
\end{align*}
and thus
\begin{align*}
\rr^3 \aISHS{2}^k \Xn_i(\Xdual^j(\VGON_k))
&=\textstyle
-\frac{\cc^2\rr^2}{1+\rr} (\delta_{ij}Z+\xi^j \aISHS{2}^i) \\
&\quad\textstyle -
\frac{\rr^3}{\hh}
\big( \xi^i\aISHS{2}^j 
- \cc^{2}\frac{1+\rr-\cc^2\hh(1+\hh \rr)}{\rr^3(1+\rr)^2} \xi^i\xi^jZ\big) 
\end{align*}
Note that the $\xi^i\aISHS{2}^j $ and the $\xi^j\aISHS{2}^i$ terms
cancel with those in the line \eqref{eq:xiaj}. The remaining terms yield
\begin{align*}
R_{ij}
&= \textstyle
\cc \big(\rr^2 \delta_{ij}+(\cc^2\xi^4-\tfrac{\rr^2}{\hh})\xi^i\xi^j\big)\one_{10}\\
& \textstyle \qquad-
\cc^2\big( 
 \rr^2\delta_{ij} 
+  \frac{1}{1+\rr}\big(\rr^2 (\tfrac{\cc^2 }{1+\rr}-\tfrac{1}{\hh})
- \frac{1+\rr-\cc^2\hh(1+\hh \rr)}{\hh(1+\rr)} \big) \xi^i\xi^j
\big)Z
\end{align*}
It is easily seen that this simplifies to \eqref{eq:Rijformula}.
We use \eqref{eq:Rijformula} to conclude \ref{item:RRT}.
The eigenvalues of
the 3-by-3 matrix $(\cc^2-\tfrac{1}{\hh})\xi^i\xi^j + \rr^2 \delta_{ij}$ are
$\rr^2,\xi^4$.
Together with \eqref{eq:EVZ} we obtain that the 
eigenvalues of $R+R^T=2R$ are
\[ 
2 \cc \rr^2 (1 - \cc n (1-(\xi^4)^2)^{\frac12} ),\;
2 \cc \xi^4 (1 - \cc n (1-(\xi^4)^2)^{\frac12} )
\quad
\text{with}
\quad
n\in\{0,\pm\tfrac12,\pm1\}
\]
Each is greater than $2\cc(1-\cc)^2 \xi^4 $,
which implies \ref{item:RRT}.

\ref{item:rotinvariacne}:
This holds by direct calculation.
Alternatively one first checks that 
$\Vrot_i$ 
is the Lie derivative with respect to 
the rotation vector field $\frac12\eps_{ijk} L_{jk}$ acting on $\I^2(\MAdSclos)$,
relative to the basis \eqref{eq:Ibasis_all};
then the claim follows from invariance of $\dI$ and the 
gauge spaces in \eqref{eq:IG} under $\SO(3)$-rotations
(c.f.~\cite[Remark 27]{Thesis}), respectively invariance of 
$\pi$ in Lemma \ref{lem:IBC} under $\SO(3)$-rotations.
\qed
\end{proof}

\section{Linear energy estimates}
We prove Theorem \ref{thm:main}.
This section is organized as follows:
In Section \ref{sec:norms} we introduce the norms.
In Section \ref{sec:AbstractI} we derive energy estimates
for a linear symmetric hyperbolic system that abstracts
the structure of \eqref{eq:MainSHS2}, \eqref{eq:MainBC} shown in 
Lemma \ref{lem:dISHS}, \ref{lem:IBC}, \ref{lem:Iprop}.
In Section \ref{sec:AbstractdR} we derive energy estimates
for a linear symmetric hyperbolic system that abstracts 
the structure of \eqref{eq:MainSHS1} shown in Lemma \ref{lem:dRbig}.
In Section \ref{sec:proof} we use this 
to prove Theorem \ref{thm:main}, and conclude Corollary \ref{cor:main}.

\subsection{Norms}\label{sec:norms}

We will use the norms in the following definition.
Recall the vector fields $\Xn_0=\p_{\tau},\Xn_1,\Xn_2,\Xn_3$ in \eqref{eq:Xidef}.
They commute, $[\Xn_\mu,\Xn_\nu]=0$.
\begin{definition}\label{def:norms}
Let $s\in\Z_{\ge0}$ and $\tau\ge0$.
Define the following norms (some of them are actually seminorms, but we
refer to them as norms for simplicity):
\begin{itemize}
\item 
For functions $f\in C^\infty(\MAdSfut)$ define
\begin{align*}
\|f\|_{\sH^{s}(\MAdS_{\tau})}^2 
	&= 
	\tsum_{s'=0}^s
	\tsum_{\nu_1,\dots,\nu_{s'}=0}^3 
	\tint_{\MAdS_{\tau}} | \Xn_{\nu_1} \cdots \Xn_{\nu_{s'}} f|^2\,\muS\\
\|f\|_{C^{s}(\MAdSfut)}
	&= 
	\tsum_{s'=0}^s
		\tsum_{\nu_1,\dots,\nu_{s'}=0}^3
\textstyle	\sup_{p\in\MAdSfut} | (\Xn_{\nu_1} \cdots \Xn_{\nu_{s'}} f)(p)| 
\end{align*}
Note that $\|f\|_{\sH^{s}(\MAdS_{\tau})}$ is also defined when $f$ is only defined near $\MAdS_{\tau}$.
\item 
For functions $f\in C^\infty(\MAdS_{\tau})$ define
\begin{align*}
\|f\|_{H^{s}(\MAdS_{\tau})}^2 
	&= 
	\tsum_{s'=0}^s
	\tsum_{i_1,\dots,i_{s'}=1}^3 
	\tint_{\MAdS_{\tau}} | \Xn_{i_1} \cdots \Xn_{i_{s'}} f|^2\,\muS 
\end{align*}
\end{itemize}
We make analogous definitions for vector- and matrix-valued functions,
where we apply the norms componentwise and then take the $\ell^2$-sum
of the components.
We make analogous definitions for elements in 
\begin{equation}\label{eq:normsmodules}
\Omega^k(\MAdSfut)
\qquad
\Omega^k(\MAdSfut) \otimes \KilAdS
\qquad
\I^k(\MAdSfut)
\end{equation}
where we use the following bases 
to identify them with vector-valued functions on $\MAdSfut$:
the basis $(\eO^k_i)_{i=1\dots\ng^\Omega_k}$ in \eqref{eq:OmegaBasis};
the basis $(\eO^k_i\otimes \KilEl_\ell)_{i=1\dots\ng^\Omega_k,\ell=1,\dots,10}$
with $\KilEl_1,\dots,\KilEl_{10}$ the basis of $\KilAdS$ in \eqref{eq:KilBasis};
the basis $(\eI^k_i)_{i=1\dots\ng^{\I}_k}$ in \eqref{eq:Ibasis_all}.
\end{definition}

Beware that the bases \eqref{eq:OmegaBasis} and \eqref{eq:Ibasis_all}
depend on $\cc\in [0,1)$, hence 
the norms for \eqref{eq:normsmodules} depend on $\cc$.
However given any two $\cc_1,\cc_2\in[0,1)$, the associated norms are comparable,
where the comparability constant depends on $\cc_1,\cc_2$.

\subsection{Abstract energy estimate used for Weyl complex}
\label{sec:AbstractI}

The following proposition will be used together with 
Lemma \ref{lem:dISHS}, \ref{lem:IBC} and \ref{lem:Iprop}
to prove the estimates for $\uI$ in Theorem \ref{thm:main}.
\begin{prop}\label{prop:Iabstract}
For all 
\begin{subequations}\label{eq:Iabstractinputs}
\begin{align}\label{eq:ISHSconstants}
n\in\Z_{\ge1}
\quad
C_0,C_1\ge1 
\quad
\CLP
> 0
\quad
r_0 \in (0,1)
\quad
s_* \in\Z_{\ge0}
\end{align}
and 
\begin{align}
\begin{aligned}
A^\mu &\in C^\infty(\MAdSfutclos,S^2\R^n) \qquad\; \mu=0,1,2,3 \label{eq:IabstractA} \\
L,Z_{i},\NN_i,\Nt_i &\in C^\infty(\MAdSfutclos,\End(\R^n)) \quad i=1,2,3\\
u, F &\in C^\infty(\MAdSfutclos,\R^n) \\
\pi & \in C^\infty(\confinf\cap\MAdSfutclos,S^2\R^{n}) 
\end{aligned}
\end{align}
\end{subequations}
\textbf{if}
\begin{enumerate}[label=\textnormal{({e\arabic*})}]
\item \label{item:a0pos}
$\smash{\frac{1}{C_0}}\one_n \le A^0 \le C_0 \one_n$
\item \label{item:LP}
$\div_{\muCyl}(A^\mu \Xn_\mu) - (L + L^T) \le - \CLP \xi^4 \one_n$
\item \label{item:NPgap}
Set $R_{ij} = \Xn_i(A^j) + \Nt_i A^j - A^j \NN_i$ and
let $R$ be the 3-by-3 block matrix
$R = (R_{ij})_{i,j=1,2,3}$.
Then $R + R^T\ge0$.
\item \label{item:Aradabstract}
The matrix $\Arad = A^\mu \Xn_\mu (-\xi^4)$
is pointwise invertible on $0\le \xi^4 < r_0$ and 
$\|(\Arad)^{-1}\|_{C^0(\MAdSfut \cap \{0\le \xi^4 < r_0\})} \le C_1$.
Moreover, at every point $p\in\confinf\cap\MAdSfutclos$ one has $\pi_p^2=\pi_p$,
and $\Arad|_p$ is positive definite on $\ker(\pi_p)$.
\item \label{item:tau-independent}
$\p_{\tau}A^\mu = 0$, $\p_\tau L = 0$,
$\p_\tau Z_i=0$,
$\p_\tau \NN_i=0$,
$\p_\tau \Nt_i=0$,
$\p_{\tau} \pi = 0$.

\item \label{item:Vcommute}
Denote $\Vrot_i = \frac12 \eps_{ijk}L_{jk} + Z_i$.\\
Then 
$[\Vrot_i, A^\mu \Xn_\mu + L ] = 0$,
and along $\confinf\cap\MAdSfutclos$ one has
$[\Vrot_i, \pi] = 0$.
\item \label{item:supest}
$\|A^\mu\|_{C^{s_*}(\MAdSfut)}, \|L\|_{C^{s_*}(\MAdSfut)} \le C_1$
and  \\
$\|Z_i\|_{C^{s_*}(\MAdSfut)},
 \|\NN_i\|_{C^{s_*}(\MAdSfut)}, 
\|\Nt_i\|_{C^{s_*}(\MAdSfut)} \le C_1$.
\end{enumerate}
and
\begin{subequations}\label{eq:abstractIequation}
\begin{align}
A^\mu \Xn_\mu u + L u &= F \label{eq:uSHS}\\
\pi_p (u|_{p}) &= 0\qquad \forall\ p\in \confinf\cap\MAdSfutclos \label{eq:uBC}
\end{align}
\end{subequations}
\textbf{then} for all $\ss,\sp\in\Z_{\ge0}$ with $\ss+\sp\le s_*$
and for all $\tau\ge0$:
\begin{align}\label{eq:Iabstractestimate}
\begin{aligned}
\|u\|_{\sH^{\ss}(\MAdS_\tau)}
&\lesssim_{n,C_0,C_1,\CLP,r_0,s_*}
(1+\tau)^{-\frac\sp2} \|u\|_{H^{\ss+\sp}(\MAdS_{0})}\\
& 
\;+(1+\tau)^{-\frac\sp2}
\tsum_{a=0}^{\sp}
\tint_0^{\max\{1,\tau\}} (1+\tau')^{\frac{\sp-a}{2}} \|F\|_{\sH^{\ss+a}(\MAdS_{\tau'})}d\tau'
\end{aligned}
\end{align}
\end{prop}
\begin{proof}
We abbreviate $\lesssim_{n,C_0,C_1,\CLP,r_0,s_*}$
with $\lesssim_{*}$.
We fix two cutoff functions
$\phi ,\tilde\phi\in C^\infty(\overline{S^3_+},[0,1])$ 
that depend only on $\xi^4$ and such that:
\begin{itemize}
\item 
$\phi$ is equal to zero for $0\le\xi^4\le\frac{r_0}{9}$
and equal to one for $\frac{2r_0}{9}\le \xi^4\le 1$.
\item 
$\tilde\phi$
is equal to one for $0\le\xi^4\le\frac{r_0}{3}$
and equal to zero for $\frac{2r_0}{3}\le \xi^4\le 1$.
\end{itemize}
In particular
\begin{equation}\label{eq:cutoffprop}
\text{$\tilde\phi = 1$ on the support of $\p_{\xi^4}\phi$
and $1\le \phi+\tilde\phi\le2$}
\end{equation}
These functions are fixed once and for all, thus we suppress
the dependence of the constants on $\phi$, $\tilde\phi$.
We use the following energies:
\begin{itemize}
\item 
Set $P_i = \Xn_i + \NN_i$.
For $s_0,s_1,s\in\Z_{\ge0}$
and $\tau\ge0$ define
\begin{align*}
E_{s_0,s_1}^{\np}(\tau)
&=
\tsum_{i_1,\dots,i_{s_1}=1}^3 
\int_{\MAdS_{\tau}}
(\p_{\tau}^{s_0} P_{i_1}\cdots P_{i_{s_1}} u)^{T}
(\phi A^0)
(\p_{\tau}^{s_0} P_{i_1}\cdots P_{i_{s_1}} u)\,\muS\\
E_{\le s}^{\equator}(\tau)
&=
\tsum_{s'=0}^s
\sum_{\nu_1,\dots,\nu_{s'}=0}^3 
\int_{\MAdS_{\tau}}
\tilde{\phi} |\Xn_{\nu_1}\cdots \Xn_{\nu_{s'}} u|^2\,\muS
\end{align*}
For all $s\in\{0,\dots,s_*\}$ and $\tau\ge0$ one has,
using \ref{item:a0pos}, \ref{item:supest} and \eqref{eq:cutoffprop}:
\begin{equation}\label{eq:Ecomp}
\|u\|_{\sH^{s}(\MAdS_{\tau})}^2
\lesssim_*
E_{\le s}^{\equator}(\tau)
+
\tsum_{\substack{s_0,s_1\in\Z_{\ge0}\\ s_0+s_1\le s}}E^{\np}_{s_0,s_1}(\tau)
\lesssim_*
\|u\|_{\sH^{s}(\MAdS_{\tau})}^2
\end{equation}
\item 
Set $\Vrot_0 = \p_\tau$. 
For $s\in\Z_{\ge0}$ and $\tau\ge0$ set
\begin{align*}
E^{\tang}_s(\tau) 
	&= \tsum_{\nu_1,\dots,\nu_s = 0}^3 \int_{\MAdS_{\tau}} 
	(\Vrot_{\nu_1}\cdots \Vrot_{\nu_s} u)^T A^0 (\Vrot_{\nu_1}\cdots \Vrot_{\nu_s} u)\,\muS\\
E^{\tang\tang}_s(\tau) 
	&= \tsum_{\nu_1,\dots,\nu_s = 0}^3 \int_{\MAdS_{\tau}} 
	(\Vrot_{\nu_1}\cdots \Vrot_{\nu_s} u)^T (\xi^4A^0) (\Vrot_{\nu_1}\cdots \Vrot_{\nu_s} u)\, \muS
\end{align*}
and $E^{\tang}_{\le s}=\sum_{s'=0}^s E^{\tang}_{s'}$,
$E^{\tang\tang}_{\le s}=\sum_{s'=0}^sE^{\tang\tang}_{s'}$;
these do not differentiate $u$ in the radial direction.
By \ref{item:a0pos} and \ref{item:supest} one has, for $s\le s_*$:
\begin{equation}\label{eq:EbHs}
E_{\le s}^{\tang}(\tau)\lesssim_* \|u\|_{\sH^{s}(\MAdS_\tau)}^2
\end{equation}
\end{itemize}

The proof is organized as follows:
By \eqref{eq:Ecomp} it suffices to control $E^{\equator}$, $E^{\np}$.
In Claim 1 we show that $E^{\equator}$
is controlled by $E^{\tang}$ plus an $F$-term;
in Claim 2-6 we estimate $E^{\tang}$ using 
the auxiliary degenerate energy $E^{\tang\tang}$, see also \cite{HLSW}.
In Claim 7-9 we estimate $E^{\np}$.
The estimate for $E^{\np}$ uses $E^{\equator}$, 
but the estimate for $E^{\equator}$ does not use $E^{\np}$ (triangular structure).

For future reference note that, using \eqref{eq:Xidef},
\begin{equation}\label{eq:Sarad}
\Arad S 
=  (1-(\xi^4)^2) A^i \Xn_i - \hh A^i \xi^j L_{ij} 
\end{equation}

\textit{Claim 1.} 
For all $s\in\{0,\dots,s_*\}$ and all $\tau\ge0$:
\begin{equation}\label{eq:equatortang}
E_{\le s}^{\equator}(\tau)
\;\lesssim_*\;
E_{\le s}^{\tang}(\tau) + \smash{\|F\|_{\sH^{s-1}(\MAdS_\tau)}^{2}}
\end{equation}
Here and below, it is understood that $\|{\cdot}\|_{\sH^{-1}(\MAdS_\tau)}$ vanishes.

\newcommand{\znew}{{\tc{orange}{s'}}}
\newcommand{\spnew}{{\tc{orange}{z}}}
\textit{Proof of claim 1.} 
Set $\Vrot_4 = S$ and 
\[ 
I_{s,\spnew} = \{(i_1,\dots,i_s) \in \{0,1,2,3,4\}^s 
	\mid \text{$\spnew$ of the $i_1,\dots,i_s$ are equal to 4}\}
\]
By \ref{item:supest} and since
$\p_\tau, \frac12 \eps_{ijk}L_{jk}, S$
span the tangent space everywhere on $\supp(\tilde{\phi})$:
\begin{align*}
\textstyle
E_{\le s}^{\equator}(\tau)
&\lesssim_*
\textstyle
\sum_{\znew=0}^{s}
\sum_{\spnew=0}^\znew
\sum_{(i_1,\dots,i_\znew) \in I_{\znew,\spnew}}
\int_{\MAdS_{\tau}}
\tilde{\phi}|\Vrot_{i_1}\cdots \Vrot_{i_\znew}u|^2\, \muS
\end{align*}
(In fact the two quantities are comparable.)
Also using \ref{item:a0pos}, 
it thus suffices to show that
for all 
$0\le s \le s_*$, $0\le \spnew\le s$ 
and all $(i_1,\dots,i_{s})\in I_{s,\spnew}$:
%
%
%
%
\begin{align}\label{eq:VVV}
\begin{aligned}
\tilde{\phi}|\Vrot_{i_1}\cdots \Vrot_{i_s}u|^2
&\lesssim_*
\tsum_{\znew=0}^s
\tsum_{(j_1,\dots,j_{\znew})\in I_{\znew,0}}
|\Vrot_{j_1}\cdots \Vrot_{j_{\znew}} u|^2\\
&\quad+
\tsum_{\znew=0}^{s-1}
\tsum_{\nu_1,\dots,\nu_{\znew}=0}^3 
|\Xn_{\nu_1}\cdots \Xn_{\nu_{\znew}} F|^2
\end{aligned}
\end{align}
We prove this by induction, where we order the tuples $(s,\spnew)$
as follows:
\[ 
(s_1,\spnew_1) \le (s_2,\spnew_2)
\quad\Leftrightarrow\quad
s_1<s_2
\;\text{or}\;
(\text{$s_1=s_2$ and $\spnew_1 \le \spnew_2$})
\]
Clearly \eqref{eq:VVV} holds when $\spnew=0$.
Fix $(s,\spnew)$ with $\spnew\neq0$ and suppose that \eqref{eq:VVV} holds for all 
$(s_1,\spnew_1)<(s,\spnew)$.
Fix $(i_1,\dots,i_s)\in I_{s,\spnew}$
and fix $\ell\in\{1,\dots,s\}$ such that
$i_\ell = 4$ and $i_{\ell+1},\dots,i_{s}\neq4$.
Then 
\begin{align*}
\Vrot_{i_1}\cdots \Vrot_{i_s} u
&=
\Vrot_{i_1}\cdots \Vrot_{i_{\ell-1}} S  \tilde{u}
&
\tilde{u} &\overset{\text{def}}{=} \Vrot_{i_{\ell+1}}\cdots \Vrot_{i_s} u
\intertext{
By \ref{item:tau-independent}, \ref{item:Vcommute},
$[\Xn_\mu,\Xn_\nu]=0$ we have 
$[A^\mu \Xn_\mu+L,\Vrot_{i_{\ell+1}}\cdots \Vrot_{i_s}]=0$.
Thus}
A^i \Xn_i \tilde{u} &= -(A^0 \p_\tau + L) \tilde{u} +  \tilde{F}
&
\tilde{F} &\overset{\text{def}}{=} \Vrot_{i_{\ell+1}}\cdots \Vrot_{i_s}F
\end{align*}
using \eqref{eq:uSHS}.
Together with \eqref{eq:Sarad} and invertibility of 
$\Arad$ on $\supp(\tilde\phi)$
we obtain
\begin{align*}
&\tilde\phi|\Vrot_{i_1}\cdots \Vrot_{i_s} u|^2
=
\tilde\phi|\Vrot_{i_1}\cdots \Vrot_{i_{\ell-1}} 
(\Arad)^{-1} \big( (1-(\xi^4)^2) A^i \Xn_i - \hh A^i \xi^j L_{ij}\big)  \tilde{u}|^2\\
&\lesssim
\tilde\phi|\Vrot_{i_1}\cdots \Vrot_{i_{\ell-1}} 
(\Arad)^{-1} \big( 
- (1-(\xi^4)^2) A^0 \p_\tau
- \hh A^i \xi^j L_{ij}
- (1-(\xi^4)^2) L 
 \big) \tilde{u}|^2  \\
&\ +
\tilde\phi|\Vrot_{i_1}\cdots \Vrot_{i_{\ell-1}}(\Arad)^{-1}  (1-(\xi^4)^2) \tilde{F}|^2
\end{align*}
The first line is bounded by the right hand side in 
\eqref{eq:VVV} by \ref{item:supest}, by the bound for $(\Arad)^{-1}$
in \ref{item:Aradabstract}, and by the induction hypothesis.
The second line is bounded by the right hand side in 
\eqref{eq:VVV} by \ref{item:supest}, by the bound for $(\Arad)^{-1}$ in \ref{item:Aradabstract}, 
and the fact that $\Xn_0,\dots,\Xn_3$ span the tangent space.
This proves claim 1.

\textit{Claim 2.}
For all $s\in\{0,\dots, s_*\}$ and all $\tau_1\ge \tau_0 \ge 0$:
\begin{equation}\label{eq:sELP}
E^{\tang}_{s}(\tau_1)
+
\tint_{\tau_0}^{\tau_1} E^{\tang\tang}_{s}(\tau') d\tau'
\lesssim_*
E^{\tang}_s(\tau_0)
+
\big( \tint_{\tau_0}^{\tau_1} \|F\|_{\sH^{s}(\MAdS_{\tau})} d\tau \big)^2
\end{equation}

\textit{Proof of claim 2.}
We first check the statement for $s=0$.
Define the current
\[ 
J = (u^T A^\mu u) \Xn_\mu = J^\mu \Xn_\mu
\]
Then, using the fact that the $A^\mu$ are symmetric
and using \eqref{eq:uSHS}, 
\begin{align}\label{eq:divJ}
\div_{\muCyl}(J)
&=
u^T \big(\div_{\muCyl}(A^\mu \Xn_\mu)-(L+L^T)\big) u + 2 u^T F
\end{align}
By the divergence theorem,
\begin{align*}
\tint_{\tau_0}^{\tau_1} \big(\tint_{\MAdS_{\tau'}} \div_{\muCyl}(J)\, \muS \big)d\tau' 
=
E^{\tang}_0(\tau_1)-E^{\tang}_0(\tau_0) + 
\tint_{\tau_0}^{\tau_1} \big(\tint_{\p\MAdS_{\tau'}}  \intermult_{J^i\Xn_i}\muS \big)d\tau'
\end{align*}
By \eqref{eq:uBC}, \ref{item:Aradabstract} the boundary term is non-negative.
By \eqref{eq:divJ}, \ref{item:a0pos}, \ref{item:LP} we have
$$
\div_{\muCyl}(J)
\le
-\tfrac{\CLP}{C_0}  u^T (\xi^4A^0) u 
+ 2 |u^T F|
$$
We estimate the integral of $|u^T F|$
using Cauchy Schwarz on $\MAdS_\tau$, 
taking out the supremum over $\tau\in [\tau_0,\tau_1]$ of the $u$-term
and using \ref{item:a0pos},
which yields
\begin{align*}
E^{\tang}_0(\tau_1)
+
\tfrac{\CLP}{C_0}\tint_{\tau_0}^{\tau_1} E^{\tang\tang}_{0}(\tau) d\tau
&\le 
E^{\tang}_0(\tau_0)\\
&\ +
2\smash{C_0^{\frac12}}\big(\textstyle\sup_{\tau\in[\tau_0,\tau_1]} E^{\tang}_0(\tau)^{\frac12}\big)
\tint_{\tau_0}^{\tau_1} \|F\|_{\sH^0(\MAdS_\tau)} d\tau
\end{align*}
We view this inequality as two separate inequalities 
for the $E^{\tang}$ term and the $E^{\tang\tang}$ term,
and take the supremum over $\tau_1\in [\tau_0,\tau_2]$ for $\tau_2\ge\tau_0$. 
This yields
\begin{align*}
&\textstyle\sup_{\tau_1\in [\tau_0,\tau_2]}E^{\tang}_0(\tau_1)
+
\tfrac{\CLP}{C_0}\tint_{\tau_0}^{\tau_2} E^{\tang\tang}_{0}(\tau') d\tau'\\
&\qquad\qquad\le \textstyle
2E^{\tang}_0(\tau_0)+
4\smash{C_0^{\frac12}}(\sup_{\tau\in[\tau_0,\tau_2]} E^{\tang}_0(\tau)^{\frac12})
\tint_{\tau_0}^{\tau_2}  \|F\|_{\sH^0(\MAdS_\tau)} d\tau
\end{align*}
We bound the product on the right hand side using $2ab \le (4C_0^{1/2})^{-1}a^2 + 4 C_0^{1/2} b^2$,
and absorb the resulting term $\tfrac12 \sup_{\tau\in[\tau_0,\tau_2]} E^{\tang}_0(\tau)$
by the left side. This yields 
\begin{align*}
&\textstyle
\tfrac12 \sup_{\tau_1\in [\tau_0,\tau_2]}E^{\tang}_0(\tau_1)
+
\tfrac{\CLP}{C_0}\tint_{\tau_0}^{\tau_2} E^{\tang\tang}_{0}(\tau') d\tau'\\
&\qquad\qquad\qquad\qquad\qquad \le 
\textstyle
2E^{\tang}_0(\tau_0)
+
8C_0\big(\tint_{\tau_0}^{\tau_2}  \|F\|_{\sH^0(\MAdS_\tau)}  d\tau\big)^2
\end{align*}
This implies \eqref{eq:sELP} with $s=0$.
The estimate for general $s\in\{0,\dots,s_*\}$ follows from the $s=0$
case and the symmetries \ref{item:tau-independent} (and $[\p_\tau,\Xn_\mu]=0$)
and \ref{item:Vcommute},
and using 
$\|\Vrot_{\nu_1}\cdots\Vrot_{\nu_{s}} F\|_{\sH^0(\MAdS_{\tau})}
\lesssim_* \|F\|_{\sH^{s}(\MAdS_{\tau})}$ 
by \ref{item:supest}.
This proves claim 2.

\textit{Claim 3.}
For all $0\le s \le s_*-1$ and all $\tau\ge0$:
\begin{equation}\label{eq:sobeq-s}
E_{s}^{\tang}(\tau) 
\lesssim_*  E_{\le s+1}^{\tang\tang}(\tau)
+ E_{s}^{\tang\tang}(\tau)^{\frac12} \|F\|_{\sH^s(\MAdS_{\tau})} 
\end{equation}

\textit{Proof of claim 3.}
We first check the statement for $s=0$.
We have 
\[ 
E_{0}^{\tang}(\tau)
=
\tint_{\MAdS_{\tau}} (1-\tilde\phi) u^T A^0 u
+
\tint_{\MAdS_{\tau}} \tilde{\phi} u^T A^0 u
\lesssim_*
E_{0}^{\tang\tang}(\tau)
+
\tint_{\MAdS_{\tau}} \tilde{\phi} |u|^2
\]
where we use the fact that $1-\tilde\phi$ vanishes near $\xi^4=0$
and \ref{item:a0pos}.
Using 
\smash{$\frac{S(-\xi^4)}{1-(\xi^4)^2}=1$},
\begin{align*}
&\tint_{\MAdS_{\tau}} \tilde{\phi}|u|^2 \,\muS
=
\tint_{\MAdS_{\tau}}  \frac{\tilde{\phi}}{1-(\xi^4)^2}|u|^2 S(-\xi^4) \,\muS\\
&\qquad=
\tint_{\MAdS_{\tau}}  \Lie_{S}(\frac{\tilde{\phi}}{1-(\xi^4)^2}|u|^2 (-\xi^4) \,\muS)
-
\tint_{\MAdS_{\tau}}  (-\xi^4) \Lie_{S}(\frac{\tilde{\phi}}{1-(\xi^4)^2}|u|^2  \,\muS)\\
&\qquad=
\tint_{\MAdS_{\tau}} \xi^4 \Lie_{S}(\frac{\tilde{\phi}}{1-(\xi^4)^2}|u|^2  \,\muS)
\end{align*}
In the last step we integrate by parts, 
the boundary term vanishes due to the $\xi^4$-factor;
recall that $\tilde{\phi}$ vanishes near $\xi^4=1$.
Using $\Lie_{S}(\muS)=3\xi^4\muS$,
\begin{align*}
\tint_{\MAdS_{\tau}} \tilde{\phi}|u|^2 \,\muS
&\lesssim_{*}
\tint_{\MAdS_{\tau}} |u|^2\xi^4 \,\muS
+
\tint_{\MAdS_{\tau} \cap \{0\le\xi^4<2r_0/3\}} |u||Su|\xi^4 \,\muS
\end{align*}
On $\{0\le\xi^4<r_0\}$ we have
$|Su| 
\lesssim_*
|u| + \tsum_{\nu=0}^3 |\Vrot_\nu u| + |F|$
by \eqref{eq:Sarad}, \eqref{eq:uSHS}, \ref{item:Aradabstract}, \ref{item:supest}.
Thus 
$|u||Su| 
\lesssim_*
|u|^2 + \tsum_{\nu=0}^3 |\Vrot_\nu u|^2 + |u||F|$.
Thus, also using \ref{item:a0pos}, 
\begin{align*}
\tint_{\MAdS_{\tau}}\tilde{\phi}|u|^2 \,\muS
&\lesssim_*
E_{\le 1}^{\tang\tang}(\tau)
+
\tint_{\MAdS_{\tau}} |u||F| \xi^4 \,\muS
\end{align*}
Now Cauchy Schwarz, $\xi^4\le1$ and \ref{item:a0pos} yield \eqref{eq:sobeq-s} with $s=0$.
The estimate for general $s$ follows from the $s=0$
case and \ref{item:tau-independent}, \ref{item:Vcommute}, \ref{item:supest}.
This proves claim 3.

\textit{Claim 4.}
For all $0\le s \le s_*-1$ and all $\tau_1\ge \tau_0\ge 0$:
\begin{align}\label{eq:inttt}
\tint_{\tau_0}^{\tau_1}E_{s}^{\tang}(\tau) d\tau
\lesssim_*
E_{\le s+1}^{\tang}(\tau_0) + 
\big( \tint_{\tau_0}^{\tau_1} \|F\|_{\sH^{s+1}(\MAdS_{\tau})} d\tau \big)^2
\end{align}

\textit{Proof of claim 4.}
Integrating \eqref{eq:sobeq-s} yields 
\begin{align*}
\tint_{\tau_0}^{\tau_1}E_{s}^{\tang}(\tau) d\tau
&\lesssim_*
\tint_{\tau_0}^{\tau_1}E_{\le s+1}^{\tang\tang}(\tau) d\tau
+
\tint_{\tau_0}^{\tau_1} E_{s}^{\tang\tang}(\tau)^{\frac12} \|F\|_{\sH^s(\MAdS_{\tau})} d\tau\\
&\lesssim_*
\tint_{\tau_0}^{\tau_1}E_{\le s+1}^{\tang\tang}(\tau) d\tau
+
\sup_{\tau\in[\tau_0,\tau_1]}E_{s}^{\tang}(\tau)
+
(\tint_{\tau_0}^{\tau_1}\|F\|_{\sH^s(\MAdS_{\tau})} d\tau)^2
\end{align*}
where we use $E_{s}^{\tang\tang}(\tau)\le E_{s}^{\tang}(\tau)$
and $2\|ab\|_{L^1} \le 2\|a\|_{L^\infty}\|b\|_{L^1} \le \|a\|_{L^\infty}^2+\|b\|_{L^1}^2$.
Using \eqref{eq:sELP} with up to $s+1\le s_*$ derivatives yields \eqref{eq:inttt}. This proves claim 4.

\textit{Claim 5}.
For all $\ss,\sp\in\Z_{\ge0}$ with $\ss+\sp\le s_*$
and for all $\tau\ge0$:
\begin{align}\label{eq:Eeqdecay}
\begin{aligned}
E_{\le \ss}^{\tang}(\tau)
&\lesssim_{*}
\tfrac{1}{(1+\tau)^{\sp}}E_{\le \ss+\sp}^{\tang}(0)\\
&\qquad+
\tfrac{1}{(1+\tau)^{\sp}}
\tsum_{a=0}^{\sp}
\big(\tint_0^\tau (1+\tau')^{\frac{\sp-a}{2}} \|F\|_{\sH^{\ss+a}(\MAdS_{\tau'})}d\tau'\big)^2
\end{aligned}
\end{align}

\textit{Proof of claim 5.}
The following argument has overlap with \cite[Section 5.4]{HLSW},
see also Remark \ref{rem:HLSW}.
For all $s\in\{0,\dots,s_*-1\}$ and all $\tau_1>\tau_0\ge0$:
\begin{align*}
(\tau_1-\tau_0)E^{\tang}_{s}(\tau_1)
\lesssim_*
\tint_{\tau_0}^{\tau_1} E^{\tang}_{s}(\tau)d\tau
+
\tint_{\tau_0}^{\tau_1}
\big( \tint_{\tau}^{\tau_1} \|F\|_{\sH^{s}(\MAdS_{\tau'})} d\tau' \big)^2 d\tau
\end{align*}
This follows from \eqref{eq:sELP}, where we replace $\tau_0$ in \eqref{eq:sELP} by $\tau$
and then integrate over $\tau\in [\tau_0,\tau_1]$.
We estimate the first term using \eqref{eq:inttt};
the second term satisfies
\begin{align*}
\tint_{\tau_0}^{\tau_1}
\big( \tint_{\tau}^{\tau_1} \|F\|_{\sH^{s}(\MAdS_{\tau'})} d\tau' \big)^2 d\tau
\le
\big( \tint_{\tau_0}^{\tau_1} (\tau'-\tau_0)^{\frac12} \|F\|_{\sH^{s}(\MAdS_{\tau'})} d\tau' \big)^2
\end{align*}
where we use Fubini.
Thus 
\begin{align*}
(\tau_1-\tau_0)E^{\tang}_{s}(\tau_1)
\lesssim_*
E_{\le s+1}^{\tang}(\tau_0) 
&+
\tsum_{a=0}^1
\big( \tint_{\tau_0}^{\tau_1} 
(\tau'-\tau_0)^{\frac{1-a}{2}} \|F\|_{\sH^{s+a}(\MAdS_{\tau'})} d\tau' \big)^2
\end{align*}
By \eqref{eq:sELP} also $E^{\tang}_{s}(\tau_1)$ is bounded by the same right hand side,
thus the same estimate holds if we replace the factor
$\tau_1-\tau_0$ on the left by $1+(\tau_1-\tau_0)$. 
Since the estimate holds for all $s\in\{0,\dots,s_*-1\}$
and since the right hand side is increasing in $s$, we can further
replace $E^{\tang}_{s}$ by $E^{\tang}_{\le s}$ on the left hand side.
Thus
\begin{align}\label{eq:Estep1}
\begin{aligned}
E^{\tang}_{\le s}(\tau_1)
&\lesssim_*
\tfrac{1}{1+(\tau_1-\tau_0)}E_{\le s+1}^{\tang}(\tau_0) \\
&\quad+
\tfrac{1}{1+(\tau_1-\tau_0)}\tsum_{a=0}^{1} 
\big( \tint_{\tau_0}^{\tau_1}(1+(\tau'-\tau_0))^{\frac{1-a}2} \|F\|_{\sH^{s+a}(\MAdS_{\tau'})} d\tau' \big)^2
\end{aligned}
\end{align}
where we also use $(\tau'-\tau_0)^{\frac12}\lesssim (1+\tau'-\tau_0)^{\frac12}$.
We conclude \eqref{eq:Eeqdecay} by induction in $\sp$.
For $\sp=0$ and $\ss\in\{0,\dots,s_*\}$ the estimate holds by \eqref{eq:sELP}.
Suppose that it holds for some $\sp\le s_*-1$
and all $\ss\in\{0,\dots,s_*-\sp\}$.
We show that it holds for $\sp+1$ and all $\ss\in\{0,\dots,s_*-(\sp+1)\}$.
By \eqref{eq:Estep1} with $\tau_1 = \tau$ and $\tau_0 = \tau/2$:
\begin{align}\label{eq:indetttf}
\begin{aligned}
E^{\tang}_{\le\ss}(\tau)
&\lesssim_{*} \textstyle
\tfrac{1}{1+ \frac{\tau}{2}}E_{\le\ss+1}^{\tang}(\tfrac{\tau}{2}) \\
&\quad+\textstyle
\tfrac{1}{1+ \frac{\tau}{2}}\tsum_{a=0}^{1} 
\big( \tint_{ \tau/2}^{\tau}(1+(\tau'- \frac{\tau}{2}))^{\frac{1-a}2} \|F\|_{\sH^{\ss+a}(\MAdS_{\tau'})} d\tau' \big)^2
\end{aligned}
\end{align}
By \eqref{eq:Eeqdecay} for $\sp$
(induction hypothesis) and with $\ss,\tau$ replaced by $\ss+1,\frac{\tau}{2}$,
\begin{align}
\tfrac{1}{1+ \frac{\tau}{2}}E_{\le\ss+1}^{\tang}( \tfrac{\tau}{2})
&\lesssim_{*}
\tfrac{1}{(1+\frac{\tau}{2})^{\sp+1}}E_{\le \ss+\sp+1}^{\tang}(0)\nonumber\\
&\ +
\tfrac{1}{(1+\frac{\tau}{2})^{\sp+1}}
\tsum_{a=0}^{\sp}
\big(\tint_0^{\tau/2} (1+\tau')^{\frac{\sp-a}{2}} \|F\|_{\sH^{\ss+1+a}(\MAdS_{\tau'})}d\tau'\big)^2 \nonumber
\\
&\lesssim_{*}
\tfrac{1}{(1+\tau)^{\sp+1}}E_{\le \ss+\sp+1}^{\tang}(0) \nonumber\\
&\  +
\tfrac{1}{(1+\tau)^{\sp+1}}
\tsum_{a=1}^{\sp+1}
\big(\tint_0^{\tau} (1+\tau')^{\frac{\sp+1-a}{2}} \|F\|_{\sH^{\ss+a}(\MAdS_{\tau'})}d\tau'\big)^2
\label{eq:ind1}
\end{align}
where, in the second step, we use
$\tfrac{1}{1+\frac{\tau}{2}}\lesssim \tfrac{1}{1+\tau}$,
replace $\tint_0^{\tau/2}$ by $\tint_0^{\tau}$, 
and shift the summation index.
Denote the term in the second line of \eqref{eq:indetttf} by $Q$.
We have
\begin{align*}
Q
&=
\tfrac{1}{(1+ \tfrac{\tau}{2})^{\sp+1}}
\tsum_{a=0}^{1} 
\big( \tint_{ \tau/2}^{\tau}(1+(\tau'- \tfrac{\tau}{2}))^{\frac{1-a}{2}}
(1+ \tfrac{\tau}{2})^{\frac{\sp}{2}} \|F\|_{\sH^{\ss+a}(\MAdS_{\tau'})} d\tau' \big)^2
\end{align*}
Since \smash{$\tau'\in[\frac{\tau}{2},\tau]$} we have 
$1+\smash{\frac{\tau}{2}} \le 1+ \tau'$.
Further $1+(\tau'- \smash{\tfrac{\tau}{2}}) \le 1+\tau'$. Thus
\begin{align}\label{eq:ind2}
Q \lesssim_*
\tfrac{1}{(1+\tau)^{\sp+1}}
\tsum_{a=0}^{1} 
\big( \tint_{0}^{\tau}
(1+\tau')^{\frac{\sp+1-a}{2}}  \|F\|_{\sH^{\ss+a}(\MAdS_{\tau'})} d\tau' \big)^2
\end{align}
where we also use $\tfrac{1}{1+ \frac{\tau}{2}}\lesssim \frac{1}{1+\tau}$
and replace $\tint_{ \tau/2}^{\tau}$ by $\tint_{0}^{\tau}$.
The estimates \eqref{eq:indetttf}, \eqref{eq:ind1}, \eqref{eq:ind2}
show that \eqref{eq:Eeqdecay} holds for $\sp+1$ and all $\ss\in\{0,\dots,s_*-(\sp+1)\}$,
which concludes the induction step.
This proves claim 5.

\textit{Claim 6.}
For all $\ss,\sp\in\Z_{\ge0}$ with $\ss+\sp\le s_*$
and for all $\tau\ge0$, 
\begin{align}
E_{\le\ss}^{\equator}(\tau)
&\lesssim_{*}
\tfrac{1}{(1+\tau)^{\sp}} \|u\|_{\sH^{\ss+\sp}(\MAdS_{0})}^2\nonumber\\
&\quad 
+\tfrac{1}{(1+\tau)^{\sp}}
\tsum_{a=0}^{\sp}
\big(\tint_0^{\max\{1,\tau\}} (1+\tau')^{\frac{\sp-a}{2}} \|F\|_{\sH^{\ss+a}(\MAdS_{\tau'})}d\tau'\big)^2\label{eq:fint}
\end{align}

\textit{Proof of claim 6.}
By \eqref{eq:equatortang} and \eqref{eq:Eeqdecay} and \eqref{eq:EbHs}:
\begin{align*}
E_{\le \ss}^{\equator}(\tau)
&\lesssim_{*}
\tfrac{1}{(1+\tau)^{\sp}} \|u\|_{\sH^{\ss+\sp}(\MAdS_{0})}^2
+
\|F\|_{\sH^{\ss-1}(\MAdS_\tau)}^{2} \\
&\quad+
\tfrac{1}{(1+\tau)^{\sp}}
\tsum_{a=0}^{\sp}
\big(\tint_0^\tau (1+\tau')^{\frac{\sp-a}{2}} \|F\|_{\sH^{\ss+a}(\MAdS_{\tau'})}d\tau'\big)^2
\end{align*}
It remains to 
check that $\|F\|_{\sH^{\ss-1}(\MAdS_\tau)}^{2}$
is bounded by \eqref{eq:fint}.
If $\tau\ge\frac12$ then 
\begin{align}
\|F\|_{\sH^{\ss-1}(\MAdS_\tau)}
&\lesssim_* 
\tint_{\tau-1/2}^{\tau} \|F\|_{\sH^{\ss}(\MAdS_{\tau'})} d\tau' \label{eq:fL1f}\\
&\lesssim_*
\tfrac{1}{(1+\tau)^{\sp/2}}
\tint_{0}^{\tau} (1+\tau')^{\frac{\sp}{2}}\|F\|_{\sH^{\ss}(\MAdS_{\tau'})} d\tau'\nonumber
\end{align}
where the first inequality holds by an argument 
analogous to \cite[Lemma 7]{MinkowskiPaper}.
The square is  bounded by the $a=0$ term in \eqref{eq:fint}.
If $\tau\le \frac12$ then
\begin{align}
\|F\|_{\sH^{\ss-1}(\MAdS_\tau)}
&\lesssim_* 
\tint_{\tau}^{\tau+1/2} \|F\|_{\sH^{\ss}(\MAdS_{\tau'})} d\tau'
\label{eq:Fintprf}\\
&\lesssim_*
\tfrac{1}{(1+\tau)^{\sp/2}} \tint_{0}^{1}
(1+\tau')^{\frac{\sp}{2}} \|F\|_{\sH^{\ss}(\MAdS_{\tau'})} d\tau'\nonumber
\end{align}
Again the square is  bounded by the $a=0$ term in \eqref{eq:fint}.
This proves claim 6.

We now estimate $E^{\np}$.
We abbreviate
$$u_{i_1\dots i_{s}} = P_{i_1}\cdots P_{i_{s}}u$$

\textit{Claim 7.}
Set $\tilde{P}_i = \Xn_i + \Nt_i$.
For all $s\in\{0,\dots,s_*\}$
and $i_1,\dots,i_s=1,2,3$:
\begin{align}\label{eq:PPPPu}
\begin{aligned}
0&=(A^\mu \Xn_\mu + L) u_{i_1\dots i_s}
+
\tsum_{j=1}^s R_{i_j m} 
u_{i_1\dots i_{j-1}m i_{j+1} \dots i_s}\\
&\quad +
\text{LOT}_{i_1\dots i_{s}}
-
 \tilde{P}_{i_1}\cdots \tilde{P}_{i_s}F
\end{aligned}
\end{align}
(implicit sum over $m=1,2,3$) where
\begin{align}\label{eq:LOTI}
\text{LOT}_{i_1\dots i_{s}}
=
\tsum_{\substack{
	q\in\{0,\dots,s\} \\ 
	k\in\{0,\dots,s-1\} \\
	q+k\le s }}
	\tsum_{j_1,\dots,j_{k}=1,2,3}
	G^{s}_{q,j_1,\dots,j_k}  P_{j_1}\cdots P_{j_{k}}\Xn_0^{q} u
\end{align}
and where each $G^{s}_{q,j_1,\dots,j_k}$ is a polynomial
in the components of 
$A^\mu$, $L$, $\NN_i$, $\Nt_i$ and up to $s$ derivatives of them
with respect to $\Xn_i$,
with coefficients in $\R$.

\textit{Proof of claim 7.}
We proceed by induction in $s$.
The $s=0$ case holds by \eqref{eq:uSHS}.
Suppose that the statement holds for some $s\in\{0,1,\dots,s_*-1\}$.
Write
\begin{align*}
&(A^\mu \Xn_\mu + L) u_{i_1\dots i_s i_{s+1}}
=
B + Q\\
&\quad B 
=
(A^\mu \Xn_\mu + L) P_{i_1}u_{i_2\dots i_si_{s+1}}
-
\tilde{P}_{i_1} (A^\mu \Xn_\mu + L) u_{i_2\dots i_si_{s+1}} \\
&\quad Q
=
\tilde{P}_{i_1} (A^\mu \Xn_\mu + L) u_{i_2\dots i_si_{s+1}}
\end{align*}
In the following we write $+\text{LOT}$ for terms that go into 
$\text{LOT}_{i_1 i_2 \dots i_{s+1}}$. We have
\begin{align*}
B
&=
\big((A^\mu \Xn_\mu + L) P_{i_1}
-
(A^\mu \Xn_\mu + L) \tilde{P}_{i_1}
-
[\tilde{P}_{i_1} , A^\mu \Xn_\mu + L]\big) u_{i_2\dots i_si_{s+1}}\\
&=
\big(-
(A^\mu \Xn_\mu + L) (\Nt_{i_1}-\NN_{i_1})
-
[\tilde{P}_{i_1} , A^\mu \Xn_\mu + L] \big)u_{i_2\dots i_si_{s+1}}\\
&=
\big(-
A^m  (\Nt_{i_1}-\NN_{i_1}) P_m
-
[\Xn_{i_1}+\Nt_{i_1}, A^\mu \Xn_\mu]\big)u_{i_2\dots i_si_{s+1}}
+ 
\text{LOT}\\
&=
\big(-
A^m  (\Nt_{i_1}-\NN_{i_1}) P_m 
-
\Xn_{i_1}(A^m) P_m 
-
[\Nt_{i_1}, A^m] P_m \big)u_{i_2\dots i_si_{s+1}}
+ 
\text{LOT}
\intertext{
where we use \ref{item:tau-independent}, and
use $ [\Xn_{i_1},  \Xn_\mu]=0$ in the last step. Thus}
B
&=
-\big(
 \Xn_{i_1}(A^m) + \Nt_{i_1} A^m - A^m \NN_{i_1}
\big) u_{m i_2 \dots i_{s+1}}
+ 
\text{LOT}
=
- R_{i_1m} u_{m i_2 \dots i_{s+1}}
+ \text{LOT}
\end{align*}
By the induction hypothesis,
\begin{align*}
Q 
&= -
\tilde{P}_{i_1}
\big(
\tsum_{j=2}^{s+1} R_{i_j m} u_{i_2 \dots i_{j-1} m i_{j+1} \dots i_{s+1}}
+
\text{LOT}_{i_2\dots i_{s+1}}
- \tilde{P}_{i_2}\cdots \tilde{P}_{i_{s+1}}F 
\big)
\end{align*}
Thus (note that the sum is empty when $s=0$)
\begin{align*}
Q - \tilde{P}_{i_1} \tilde{P}_{i_2}\cdots \tilde{P}_{i_{s+1}}F 
&=
-
\tsum_{j=2}^{s+1} 
\tilde{P}_{i_1} R_{i_j m} u_{i_2 \dots i_{j-1} m i_{j+1} \dots i_{s+1}}
+
\text{LOT} \\
&=
-
\tsum_{j=2}^{s+1} 
R_{i_j m} \tilde{P}_{i_1}  u_{i_2 \dots i_{j-1} m i_{j+1} \dots i_{s+1}}\\
&\quad-
\tsum_{j=2}^{s+1} 
[\tilde{P}_{i_1}, R_{i_j m}] u_{i_2 \dots i_{j-1} m i_{j+1} \dots i_{s+1}}
+
\text{LOT} \\
&=
-
\tsum_{j=2}^{s+1} 
R_{i_j m} P_{i_1}  u_{i_2 \dots i_{j-1} m i_{j+1} \dots i_{s+1}}
+
\text{LOT}
\end{align*}
Thus
\begin{align*}
B+Q
&=
-
\tsum_{j=1}^{s+1} 
R_{i_j m} u_{i_1 i_2 \dots i_{j-1} m i_{j+1} \dots i_{s+1}}
+
\text{LOT}
+
\tilde{P}_{i_1} \tilde{P}_{i_2}\cdots \tilde{P}_{i_{s+1}}F 
\end{align*}
which concludes the induction step.
This proves claim 7.

\textit{Claim 8.} 
Set  $\pow=\tfrac{\CLP r_0}{4\cdot 9C_0}$.
For all $s_0,\ss\in\Z_{\ge0}$ with $s_0+\ss\le s_*$
and $\tau\ge0$:
\begin{align}\label{eq:EENNEE}
\begin{aligned}
&E_{s_0,\ss}^{\np}(\tau)
-
4 e^{-\pow\tau} E_{s_0,\ss}^{\np}(0)
\lesssim_*
\tsum_{\substack{
	q\in\{0,\dots,\ss\} \\ 
	k\in\{0,\dots,\ss-1\} \\
	q+k\le \ss }}
	\tint_{0}^{\tau} 
	e^{-\pow(\tau-\tau')}E_{s_0+q,k}^{\np}(\tau')d\tau'\\
&\qquad +
\tint_{0}^{\tau}  e^{-\pow(\tau-\tau')} E^{\equator}_{\le s_0+\ss}(\tau')d\tau'
+
\big(\tint_{0}^{\tau} e^{-\frac{\pow}{2} (\tau-\tau')} \|F\|_{\sH^{s_0+\ss}(\MAdS_{\tau'})} d\tau'\big)^2
\end{aligned}
\end{align}

\textit{Proof of claim 8.}
We first check the statement for $s_0=0$.
Define the current
\[ 
J_{s} = 
u_{i_1\dots i_s}^T (\phi A^\mu) u_{i_1\dots i_s} \Xn_\mu
\]
(implicit sum over $i_1,\dots ,i_s = 1,2,3$).
By \eqref{eq:PPPPu}, 
\begin{align*}
\div_{\muCyl}(J_s)
&=
u_{i_1\dots i_s}^T \phi (\div_{\muCyl}(A^\mu\Xn_\mu)-(L+L^T)) u_{i_1\dots i_s} 
\\
&\quad - \phi Q -2\phi u_{i_1\dots i_s}^T  \text{LOT}_{i_1\dots i_{s}}
+ u_{i_1\dots i_s}^T  (A^\mu \Xn_\mu(\phi)) u_{i_1\dots i_s}\\
&\quad+2\phi u_{i_1\dots i_s}^T \tilde{P}_{i_1}\cdots \tilde{P}_{i_s}F
\end{align*}
where
$Q
=
\tsum_{j=1}^s 
\tsum_{\ell_1,\dots,\ell_{s-1}=1}^3 Q_{j,\ell_1,\dots,\ell_{s-1}}$
and
\begin{align*}
Q_{j,\ell_1,\dots,\ell_{s-1}}
&=
\tsum_{m,m'=1}^3 
u_{\ell_1\dots \ell_{j-1}m'\ell_{j}\dots \ell_{s-1}}^T 
(R_{m' m} + R_{m m'}^T) 
u_{\ell_1\dots \ell_{j-1} m\ell_{j} \dots \ell_{s-1}} 
\end{align*}
By \ref{item:NPgap}
each $Q_{j,\ell_1,\dots,\ell_{s-1}}$ is non-negative, 
thus $Q$ is non-negative,
thus $-\phi Q\le0$ pointwise.
Together with \ref{item:LP} and $\xi^4\ge \frac{1}{9} r_0$ on the support of $\phi$, 
we obtain
\begin{align*}
\div_{\muCyl}(J_s)
&\le
-\tfrac{\CLP r_0}{9} \phi |u_{i_1\dots i_s}|^2  
+2\phi |u_{i_1\dots i_s}|  |\text{LOT}_{i_1 \dots i_{s}}|\\
&\quad+ |u_{i_1\dots i_s}^T  (A^\mu \Xn_\mu(\phi)) u_{i_1\dots i_s}|
+ 2\phi|u_{i_1\dots i_s}||\tilde{P}_{i_1}\cdots \tilde{P}_{i_s}F| 
\end{align*}
We bound 
$2|u_{i_1\dots i_s}|  |\text{LOT}_{i_1 \dots i_{s}}|
\le \eps|u_{i_1\dots i_s}|^2+\eps^{-1}  |\text{LOT}_{i_1 \dots i_{s}}|^2$
with $\eps = \tfrac{\CLP r_0}{18}$,
and then use \ref{item:a0pos} to obtain 
\begin{align*}
\div_{\muCyl}(J_s)
&\le
-\tfrac{\CLP r_0}{18C_0}  u_{i_1\dots i_s}^T(\phi A^0)u_{i_1\dots i_s}
 + \tfrac{18}{\CLP r_0}\phi |\text{LOT}_{i_1 \dots i_{s}}|^2 \\
&\quad 
+ |u_{i_1\dots i_s}^T  (A^\mu \Xn_\mu(\phi)) u_{i_1\dots i_s}|
+2\phi|u_{i_1\dots i_s}||\tilde{P}_{i_1}\cdots \tilde{P}_{i_s}F| 
\end{align*}
By the divergence theorem, for all $\tau_1\ge\tau_0\ge 0$:
\begin{align*}
\tint_{\tau_0}^{\tau_1} 
\big(\tint_{\MAdS_{\tau'}}\div_{\muCyl}(J_s)\, \muS\big) d\tau' 
=
E_{0,s}^{\np}(\tau_1)
-
E_{0,s}^{\np}(\tau_0)
\end{align*}
There is no boundary term because $\phi$ vanishes near $\xi^4=0$.
Thus 
\begin{subequations}\label{eq:difEE}
\begin{align}
&E_{0,s}^{\np}(\tau_1)
-
E_{0,s}^{\np}(\tau_0)
+ \tfrac{\CLP r_0}{18C_0}  
\tint_{\tau_0}^{\tau_1} E_{0,s}^{\np}(\tau') d\tau' \nonumber \\
&\qquad\qquad
\le 
\tfrac{18}{\CLP r_0}
\tint_{\tau_0}^{\tau_1} \big(\tint_{\MAdS_{\tau'}}
\phi|\text{LOT}_{i_1 \dots i_{s}}|^2 \,\muS\big) d\tau'\label{eq:ttt1} \\
&\qquad\qquad
\;\;+ 
\tint_{\tau_0}^{\tau_1} \big(\tint_{\MAdS_{\tau'}}
|u_{i_1\dots i_s}^T  (A^\mu \Xn_\mu(\phi)) u_{i_1\dots i_s}|\,\muS \big)d\tau'
\label{eq:ttt2} \\
&\qquad\qquad
\;\;+ 
\tint_{\tau_0}^{\tau_1} \big(\tint_{\MAdS_{\tau'}}
2\phi|u_{i_1\dots i_s}||\tilde{P}_{i_1}\cdots \tilde{P}_{i_s}F| \,\muS\big) d\tau' 
\label{eq:ttt3}
\end{align}
\end{subequations}
We bound the three terms \eqref{eq:difEE} as follows,
where $\eps>0$ will be specified below:
\begin{align*}
\eqref{eq:ttt1}
&\lesssim_{*}
\tsum_{q,k}'
	\tint_{\tau_0}^{\tau_1} E_{q,k}^{\np}(\tau')d\tau'
	\qquad\text{with}\qquad
	\tsum_{q,k}' = \smash{\tsum_{\substack{
		q\in\{0,\dots,s\} \\ 
		k\in\{0,\dots,s-1\} \\
		q+k\le s }}}
	\\
\eqref{eq:ttt2}
&\lesssim_{*}
\tint_{\tau_0}^{\tau_1}E^{\equator}_{\le s}(\tau')\,d\tau'\\
\eqref{eq:ttt3}
&\lesssim_*
\textstyle \eps \sup_{\tau'\in[\tau_0,\tau_1]} E^{\np}_{0,s}(\tau')
+\eps^{-1}\big(\tint_{\tau_0}^{\tau_1} \|F\|_{\sH^{s}(\MAdS_{\tau'})} d\tau'\big)^2
\end{align*}
The estimate of \eqref{eq:ttt1} uses 
\eqref{eq:LOTI}, \ref{item:a0pos}, \ref{item:supest};
the estimate of \eqref{eq:ttt2} uses 
\eqref{eq:cutoffprop}, 
\ref{item:supest};
the estimate of \eqref{eq:ttt3} uses Cauchy Schwarz,
\ref{item:a0pos}
 and
$2\|fg\|_{L^1} \le 2\|f\|_{L^\infty}\|g\|_{L^1} \le  \eps\|f\|_{L^\infty}^2+\eps^{-1}\|g\|_{L^1}^2$. 
Thus 
\begin{align}\label{eq:auxbeforesup}
\begin{aligned}
&
E_{0,s}^{\np}(\tau_1)
-
E_{0,s}^{\np}(\tau_0)
+
\tfrac{\CLP r_0}{18C_0}  
\tint_{\tau_0}^{\tau_1} E_{0,s}^{\np}(\tau') d\tau'
\lesssim_*
\tsum'_{q,k}
	\tint_{\tau_0}^{\tau_1} E_{q,k}^{\np}(\tau')d\tau'\\
&\;\;+
\tint_{\tau_0}^{\tau_1}E^{\equator}_{\le s}(\tau')\,d\tau'
+
\eps \textstyle \sup_{\tau'\in[\tau_0,\tau_1]} E^{\np}_{0,s}(\tau')
+
\eps^{-1}\big(\tint_{\tau_0}^{\tau_1} \|F\|_{\sH^{s}(\MAdS_{\tau'})} d\tau'\big)^2
\end{aligned}
\end{align}
By taking the supremum over $\tau_1\in[\tau_0,\tau_2]$ with $\tau_2\ge\tau_0$,
one obtains that also 
\[ 
\textstyle
\sup_{\tau_1\in[\tau_0,\tau_2]}E_{0,s}^{\np}(\tau_1)
-
2E_{0,s}^{\np}(\tau_0)
+
\tfrac{\CLP r_0}{18C_0}  
\tint_{\tau_0}^{\tau_2} E_{0,s}^{\np}(\tau') d\tau'
\]
is bounded by the right hand side of \eqref{eq:auxbeforesup}
with $\tau_1$ replaced by $\tau_2$.
By choosing $\eps$ sufficiently small depending 
only on \eqref{eq:ISHSconstants} we can absorb 
$\eps\sup_{\tau'\in[\tau_0,\tau_2]} E^{\np}_{0,s}(\tau')$
into the left hand side. 
Then $E^{\np}_{0,s}(\tau_2)\le \sup_{\tau'\in[\tau_0,\tau_2]} E^{\np}_{0,s}(\tau')$
yields
\begin{align}\label{eq:Enpest}
\begin{aligned}
&
E^{\np}_{0,s}(\tau)
+
\tfrac{\CLP r_0}{9C_0}  
\tint_{\tau_0}^{\tau} E_{0,s}^{\np}(\tau') d\tau'
\le
4E_{0,s}^{\np}(\tau_0)
+
C\tsum'_{q,k}
	\tint_{\tau_0}^{\tau} E_{q,k}^{\np}(\tau')d\tau'\\
&\qquad\qquad\qquad\qquad\qquad
+
C\tint_{\tau_0}^{\tau}E^{\equator}_{\le s}(\tau')\,d\tau'
+
C\big(\tint_{\tau_0}^{\tau} \|F\|_{\sH^{s}(\MAdS_{\tau'})} d\tau'\big)^2
\end{aligned}
\end{align}
where we also rename $\tau_2$ by $\tau$,
and with 
$C\ge1$ a constant depending only on \eqref{eq:ISHSconstants}.
We multiply \eqref{eq:Enpest} with 
$\kappa e^{\kappa \tau_0}$ and integrate over $\tau_0\in[0,\tau]$.
Note that 
\begin{align*} 
\textstyle
\kappa\int_{0}^\tau e^{\kappa \tau_0}\big(\int_{\tau_0}^{\tau} f(\tau')d\tau'\big)d\tau_0
&=\textstyle
\int_{0}^\tau f(\tau') (e^{\kappa\tau'}-1) d\tau' \\
\textstyle
\kappa \int_{0}^\tau e^{\kappa \tau_0}
\big(\tint_{\tau_0}^{\tau} \|F\|_{\sH^{s}(\MAdS_{\tau'})} d\tau'\big)^2 d\tau_0
&\le
(\tint_{0}^{\tau}
(e^{\kappa\tau'}-1)^{\frac12}
\|F\|_{\sH^{s}(\MAdS_{\tau'})} d\tau')^2
\end{align*}
by Fubini;
we use the first with $f=E_{0,s}^{\np}$, $f=E_{q,k}^{\np}$, $f=E^{\equator}_{\le s}$.
Thus
\begin{align*}
&
(e^{\kappa\tau}-1)E^{\np}_{0,s}(\tau) 
+
\tfrac{\CLP r_0}{9C_0} 
\tint_{0}^{\tau} (e^{\kappa\tau'}-1) E_{0,s}^{\np}(\tau') d\tau'\\
&\qquad\qquad\le
4 \kappa \tint_{0}^\tau e^{\kappa\tau'} E_{0,s}^{\np}(\tau') d\tau'
+
 C\tsum'_{q,k}
\tint_{0}^{\tau}(e^{\kappa\tau'}-1) E_{q,k}^{\np}(\tau')d\tau'\\
&\qquad\qquad\;\;
+
C\tint_{0}^{\tau} (e^{\kappa\tau'}-1) E^{\equator}_{\le s}(\tau')\,d\tau'
+
C \big(\tint_{0}^{\tau}
(e^{\kappa\tau'}-1)^{\frac12}
 \|F\|_{\sH^{s}(\MAdS_{\tau'})} d\tau'\big)^2
\end{align*}
Using $4 \kappa=\tfrac{\CLP r_0}{9C_0}$,
the first term on the right cancels with the second term on the left.
To this inequality we add \eqref{eq:Enpest} with $\tau_0=0$. This yields
\begin{align*}
e^{\kappa\tau}E^{\np}_{0,s}(\tau)
%
&\le
4E_{0,s}^{\np}(0)
+
C\tsum'_{q,k} \tint_{0}^{\tau} e^{\kappa\tau'} E_{q,k}^{\np}(\tau')d\tau'
+
C\tint_{0}^{\tau} e^{\kappa\tau'} E^{\equator}_{\le s}(\tau')\,d\tau' \\
&\quad+
4C \big(\tint_{0}^{\tau} 
e^{\frac12\kappa\tau'} \|F\|_{\sH^{s}(\MAdS_{\tau'})} d\tau'\big)^2 
\end{align*}
where, for the $F$-term, we also use $x^2+y^2\le (x+y)^2$ and 
$(e^{\kappa\tau'}-1)^{\frac12}+1 \le2 e^{\frac12\kappa\tau'}$.
Multiplying through with $e^{-\kappa\tau}$ implies \eqref{eq:EENNEE} with $s_0=0$.
The estimate for general $s_0$ follows analogously, using \ref{item:tau-independent}, $[\p_{\tau},\Xn_\mu]=0$.
This proves claim 8.

\textit{Claim 9.}
For all $s_0,s_1,\sp\in\Z_{\ge0}$ with $s_0+s_1+\sp\le s_*$
and for all $\tau\ge0$:
\begin{align}\label{eq:ENP}
\begin{aligned}
E_{s_0,s_1}^{\np}(\tau)
&\lesssim_*
\tfrac{1}{(1+\tau)^{\sp}} \|u\|_{\sH^{s_0+s_1+\sp}(\MAdS_{0})}^2\\
&
+\tfrac{1}{(1+\tau)^{\sp}}
\tsum_{a=0}^{\sp}
\big(\tint_0^{\max\{1,\tau\}} (1+\tau')^{\frac{\sp-a}{2}} \|F\|_{\sH^{s_0+s_1+a}(\MAdS_{\tau'})}d\tau'\big)^2
\end{aligned}
\end{align}

\textit{Proof of claim 9.}
Abbreviate the right side of \eqref{eq:ENP} by $Q_{s_0,s_1,s'}(\tau)$.
We use \eqref{eq:EENNEE} with $\ss=s_1$.
We bound the terms that appear in \eqref{eq:EENNEE}:
By \eqref{eq:Ecomp} and $e^{-\pow\tau}\lesssim_* (1+\tau)^{-s'}$
we have 
$4 e^{-\pow\tau} E_{s_0,s_1}^{\np}(0)
\lesssim_* 
Q_{s_0,s_1,s'}(\tau)$.
By 
\begin{equation}\label{eq:PolyExp}
\tint_{0}^{\tau}  e^{-\pow(\tau-\tau')} \tfrac{1}{(1+\tau')^{\sp}} \,d\tau'
\lesssim_{*}
 \frac{1}{(1+\tau)^{\sp}}
\end{equation}
%
and \eqref{eq:fint} with $s=s_0+s_1$:
$\tint_{0}^{\tau}  e^{-\pow(\tau-\tau')} E^{\equator}_{\le s_0+s_1}(\tau')\,d\tau'
\lesssim_*
Q_{s_0,s_1,s'}(\tau)$.
Further
\begin{align*}
&\big(\tint_{0}^{\tau} e^{-\frac{\pow}{2} (\tau-\tau')} \|F\|_{\sH^{s_0+s_1}(\MAdS_{\tau'})} d\tau'\big)^2\\
&\qquad\lesssim_*
\tfrac{1}{(1+\tau)^{\sp}}
\big(\tint_{0}^{\tau} 
(1+\tau')^{\frac{\sp}{2}} \|F\|_{\sH^{s_0+s_1}(\MAdS_{\tau'})} d\tau'\big)^2
\lesssim_*
Q_{s_0,s_1,s'}(\tau) 
\end{align*}
where we use 
$(1+\tau)^{\frac\sp2} e^{-\frac{\pow}{2} \tau}
\lesssim_*
(1+\tau')^{\frac\sp2} e^{-\frac{\pow}{2}\tau'}$
for all $\tau'\le \tau$.
Therefore 
\begin{align}\label{eq:EnpQ}
E_{s_0,s_1}^{\np}(\tau)
&\lesssim_*
\tsum_{\substack{
	q\in\{0,\dots,s_1\} \\ 
	k\in\{0,\dots,s_1-1\} \\
	q+k\le s_1 }}
	\tint_{0}^{\tau} 
	e^{-\pow(\tau-\tau')}E_{s_0+q,k}^{\np}(\tau')d\tau'
+
Q_{s_0,s_1,s'}(\tau)
\end{align}
We conclude \eqref{eq:ENP} by induction in $s_1$.
For $s_1=0$ the sum on the right hand side of
\eqref{eq:EnpQ} is empty, thus it implies \eqref{eq:ENP} with $s_1=0$.
Suppose that \eqref{eq:ENP} holds for $0,\dots,s_{1}-1$.
We check it for $s_1$.
In the sum on the right hand side of \eqref{eq:EnpQ}
only terms $E_{q,k}^{\np}(\tau')$ with $k\le s_1-1$ appear,
thus by the induction hypothesis
\begin{align*}
E_{s_0,s_1}^{\np}(\tau)
&\lesssim_*
\tsum_{\substack{
	q\in\{0,\dots,s_1\} \\ 
	k\in\{0,\dots,s_1-1\} \\
	q+k\le s_1 }}
	\tint_{0}^{\tau} 
	e^{-\pow(\tau-\tau')}
	Q_{s_0+q,k,s'}(\tau') d\tau'
	+
	Q_{s_0,s_1,s'}(\tau)
\end{align*}
Using \eqref{eq:PolyExp} one checks that
$\tint_{0}^{\tau}  e^{-\pow(\tau-\tau')}	Q_{s_0+q,k,s'}(\tau')\, d\tau'
\lesssim_*
Q_{s_0+q,k,s'}(\tau)$. 
Further $Q_{s_0+q,k,s'}(\tau)\lesssim_{*} Q_{s_0,s_1,s'}(\tau)$,
and thus $E_{s_0,s_1}^{\np}(\tau) \lesssim_* Q_{s_0,s_1,s'}(\tau)$.
This concludes the induction step, and thus concludes the proof 
of claim 9.

We conclude \eqref{eq:Iabstractestimate}:
By \eqref{eq:Ecomp}, \eqref{eq:fint} and \eqref{eq:ENP} we have
\begin{align}\label{eq:ufia}
\begin{aligned}
\|u\|_{\sH^{\ss}(\MAdS_\tau)}^2
&\lesssim_{*}
\tfrac{1}{(1+\tau)^{\sp}} \|u\|_{\sH^{\ss+\sp}(\MAdS_{0})}^2\\
&\quad 
+\tfrac{1}{(1+\tau)^{\sp}}
\tsum_{a=0}^{\sp}
\big(\tint_0^{\max\{1,\tau\}} (1+\tau')^{\frac{\sp-a}{2}} \|F\|_{\sH^{\ss+a}(\MAdS_{\tau'})}d\tau'\big)^2
\end{aligned}
\end{align}
Using \ref{item:a0pos}, \eqref{eq:uSHS}, \ref{item:tau-independent}, 
\ref{item:supest} one checks that
$
\|u\|_{\sH^{\ss+\sp}(\MAdS_{0})}
\lesssim_{*}
\|u\|_{H^{\ss+\sp}(\MAdS_{0})}
+
\|F\|_{\sH^{\ss+\sp-1}(\MAdS_{0})}
$.
Using \eqref{eq:Fintprf} with $\tau=0$ 
one obtains that $\tfrac{1}{(1+\tau)^{\sp}}\|F\|_{\sH^{\ss+\sp-1}(\MAdS_{0})}^2$
is bounded by the $a=\sp$ term in \eqref{eq:ufia}.
This proves \eqref{eq:Iabstractestimate}.
\qed
\end{proof}

\subsection{Abstract energy estimate used for de Rham complex}\label{sec:AbstractdR}

The following proposition will be used together with 
Lemma \ref{lem:dRbig}
to prove the estimates for $\uo$ in Theorem \ref{thm:main}.
\begin{prop}\label{prop:SHS_dR}
For all 
\begin{align}\label{eq:abstractdrconst}
n\in\Z_{\ge1}
\qquad
C_0,C_1\ge1 
\qquad
\CLP > 0
\qquad
s_* \in\Z_{\ge0}
\end{align}
and 
\begin{align*}
A^\mu &\in C^\infty(\MAdSfutclos,S^2\R^n)  &
L,Z &\in C^\infty(\MAdSfutclos,\End(\R^n)) &
u,F &\in C^\infty(\MAdSfutclos,\R^n) 
\end{align*}
\textbf{if}
\begin{enumerate}[label=\textnormal{({f\arabic*})}]
\item \label{item:a0pos_dR}
$\smash{\frac{1}{C_0}}\one_n \le A^0 \le C_0 \one_n$
\item \label{item:LP_dR}
$\div_{\muCyl}(A^\mu \Xn_\mu) - (L + L^T) \le - \CLP \one_n$
\item \label{item:Xbetter_dR}
$[\Xn_i,A^\mu \Xn_\mu] = Z \Xn_i$ for $i=1,2,3$ and $Z+Z^T\ge0$.
\item \label{item:Arad_dR}
The matrix $ A^\mu \Xn_\mu (-\xi^4)$
is positive definite at every point on $\confinf\cap\MAdSfutclos$.
\item \label{item:tau-independent_dR}
$\p_{\tau}A^\mu = 0$, $\p_\tau L = 0$,
$\p_\tau Z=0$
\item \label{item:supest_dR}
$\|A^\mu\|_{C^{s_*}(\MAdSfut)}, \|L\|_{C^{s_*}(\MAdSfut)},\|Z\|_{C^{s_*}(\MAdSfut)} \le C_1$.
\end{enumerate}
and 
\begin{align}
A^\mu \Xn_\mu u + L u  &\;=\; F \label{eq:uSHS_dR} 
\end{align}
\textbf{then} for all $s\in\{0,\dots,s_*\}$
and for all $\tau\ge0$:
\begin{align}\label{eq:abstractdrest}
\begin{aligned}
\|u\|_{\sH^s(\MAdS_\tau)}
&\;\lesssim_{n,C_0,C_1,\CLP,s_*} \;
 e^{- \frac{\CLP}{16C_0} \tau}\|u\|_{H^{s}(\MAdS_{0})}\\
&\qquad\qquad\qquad+
\tint_{0}^{\max\{1,\tau\}} e^{- \frac{\CLP}{16C_0}(\tau-\tau')} 
	\|F\|_{\sH^{s}(\MAdS_{\tau'})}d\tau'
\end{aligned}
\end{align}
\end{prop}
\begin{proof}
We abbreviate $\lesssim_{n,C_0,C_1,\CLP,s_*}$ by $\lesssim_{*}$,
and $A = A^\mu \Xn_\mu$.
For $\st,\sx\in\Z_{\ge0}$ with $\st+\sx\le s_*$
define the current (implicit sum over $i_1,\dots,i_{\sx}=1,2,3$)
\begin{align*}
J_{\st,\sx} 
&= 
		(\Xn_{i_1}\cdots \Xn_{i_{\sx}} \p_\tau^{\st} u)^T A^\mu (\Xn_{i_1}\cdots \Xn_{i_{\sx}} \p_\tau^{\st} u) \Xn_\mu
= J_{\st,\sx}^\mu\Xn_\mu
\end{align*}
and the energy 
$E_{\st,\sx}(\tau) = \tint_{\MAdS_\tau} J_{\st,\sx}^0\, \muS$.
By \ref{item:a0pos_dR} and $[\p_{\tau},\Xn_i]=0$:
\begin{equation}\label{eq:EHscompdr}
\|u\|_{\sH^{s}(\MAdS_{\tau})}^2
\lesssim_*
\tsum_{\substack{\st,\sx\in\Z_{\ge0} \\ \st+\sx \le s}} E_{\st,\sx}(\tau)
\lesssim_*
\|u\|_{\sH^{s}(\MAdS_{\tau})}^2
\end{equation}
In the following we abbreviate 
$u_{i_1\cdots i_{\sx},\st}=\Xn_{i_1}\cdots \Xn_{i_{\sx}}\p_\tau^{\st} u$
and 
$F_{i_1\cdots i_{\sx},\st}=\Xn_{i_1}\cdots \Xn_{i_{\sx}}\p_\tau^{\st} F$.
We derive an equation for $u_{i_1\cdots i_{\sx},\st}$.
We have $[A+L,\p_\tau^{\st}]=0$ 
by \ref{item:tau-independent_dR} and $[\p_{\tau},\Xn_\nu]=0$.
Further using \eqref{eq:uSHS_dR} we obtain 
\begin{align*}
(A + L) u_{i_1\cdots i_{\sx},\st}
&=
[A + L,\Xn_{i_1}\cdots \Xn_{i_{\sx}}] \p_\tau^{\st} u
+ F_{i_1\cdots i_{\sx},\st}
\end{align*}
By \ref{item:Xbetter_dR} we have
\begin{align*}
[A,\Xn_{i_1}\cdots \Xn_{i_{\sx}}] \p_\tau^{\st} u
&=
\tsum_{\ell=1}^{\sx} \Xn_{i_1}\cdots \Xn_{i_{\ell-1}} 
	[A,\Xn_{i_\ell}]\Xn_{i_{\ell+1}}\cdots \Xn_{i_{\sx}} \p_\tau^{\st} u\\
&=
- \tsum_{\ell=1}^{\sx} \Xn_{i_1}\cdots \Xn_{i_{\ell-1}} 
	Z\Xn_{i_\ell} \Xn_{i_{\ell+1}}\cdots \Xn_{i_{\sx}} \p_\tau^{\st} u\\
&=
-\sx Z u_{i_1\cdots i_{\sx},\st} + \text{LOT}_{i_1\dots i_{\sx},\st}^Z\\
[L,\Xn_{i_1}\cdots \Xn_{i_{\sx}}] \p_\tau^{\st} u
&=
\text{LOT}_{i_1 \dots i_{\sx},\st}^L
\end{align*}
Here $\text{LOT}_{i_1\dots i_{\sx},\st}^Z$ is linear in
the first $\sx-1$ derivatives of $\p_\tau^{\st} u$ with respect to $\Xn_1,\Xn_2,\Xn_3$
and the coefficients are linear in the first $\sx$ derivatives of 
$Z$ with respect to $\Xn_1,\Xn_2,\Xn_3$,
analogously for $\text{LOT}_{i_1\dots i_{\sx},\st}^L$.
In particular, using \ref{item:supest_dR},
\begin{equation}\label{eq:LOTest}
|\text{LOT}_{i_1 \dots i_{\sx},\st}|^2 
	\lesssim_* 
	\tsum_{\sx'=0}^{\sx-1}
	\tsum_{j_1,\dots,j_{\sx'}=1}^3 |\Xn_{j_1}\cdots \Xn_{j_{\sx'}} \p_\tau^{\st} u|^2
\end{equation}
where we set
$\text{LOT}_{i_1\dots i_{\sx},\st}
	=\text{LOT}_{i_1\dots i_{\sx},\st}^Z+\text{LOT}_{i_1\dots i_{\sx},\st}^L$.
Collecting terms,
\begin{align*}
(A + L + \sx Z) u_{i_1\cdots i_{\sx},\st}
&=
F_{i_1\cdots i_{\sx},\st}
+ \text{LOT}_{i_1\dots i_{\sx},\st}
\end{align*}
Together with the fact that the $A^\mu$ are symmetric, 
we obtain 
\begin{align}\label{eq:divjjdr}
\begin{aligned}
\div_{\muCyl}(J_{\st,\sx})
&=
u_{i_1\cdots i_{\sx},\st}^T M u_{i_1\cdots i_{\sx},\st}
+ 2 u_{i_1\cdots i_{\sx},\st}^T \text{LOT}_{i_1\dots i_{\sx},\st}\\
&\quad+ 2 u_{i_1\cdots i_{\sx},\st}^T F_{i_1\cdots i_{\sx},\st}
\end{aligned}
\end{align}
where 
\[ 
M \;\overset{\text{def}}{=}\;
\div_{\muCyl}(A) - (L+L^T) - \sx(Z+Z^T) \;\le\; -\CLP \one_{n}
\]
The inequality follows from \ref{item:LP_dR} and \ref{item:Xbetter_dR}.
Also  using
$2|u_{i_1\cdots i_{\sx},\st}^T \text{LOT}_{i_1\dots i_{\sx},\st}|
\le \frac{\CLP}{2} |u_{i_1\cdots i_{\sx},\st}|^2 
+ \frac{2}{\CLP} |\text{LOT}_{i_1\dots i_{\sx},\st}|^2$
and \ref{item:a0pos_dR}, we obtain
\begin{align}\label{eq:drdiv}
\begin{aligned}
\div_{\muCyl}(J_{\st,\sx})
&\le 
- \tfrac{\CLP}{2C_0} 
		u_{i_1\cdots i_{\sx},\st}^T A^0 u_{i_1\cdots i_{\sx},\st} 
+ \tfrac{2}{\CLP}  |\text{LOT}_{i_1\dots i_{\sx},\st}|^2\\
&\quad+  2|u_{i_1\cdots i_{\sx},\st}^T F_{i_1\cdots i_{\sx},\st}|
\end{aligned}
\end{align}
By the divergence theorem, for all $\tau\ge \tau_0\ge 0$:
\begin{align*}
\tint_{\tau_0}^\tau \big(\tint_{\MAdS_{\tau'}} \div_{\muCyl}(J_{\st,\sx}) \,\muS\big) d\tau'
\ge
E_{\st,\sx}(\tau) - E_{\st,\sx}(\tau_0) 
\end{align*}
using the fact that the 
boundary term is nonnegative by \ref{item:Arad_dR}.
Thus \eqref{eq:drdiv} yields 
\begin{align*}
E_{\st,\sx}(\tau) - E_{\st,\sx}(\tau_0) 
&\le
- \tfrac{\CLP}{2C_0}\tint_{\tau_0}^\tau\big(\tint_{\MAdS_{\tau'}} 
	u_{i_1\cdots i_{\sx},\st}^T A^0 u_{i_1\cdots i_{\sx},\st}\,\muS\big)d\tau' \\
&\quad + \tfrac{2}{\CLP} 
	\tint_{\tau_0}^\tau\big(\tint_{\MAdS_{\tau'}} |\text{LOT}_{i_1\dots i_{\sx},\st}|^2\,\muS\big)d\tau'\\
&\quad+   2
	\tint_{\tau_0}^\tau
	\big(\tint_{\MAdS_{\tau'}} 
	|u_{i_1\cdots i_{\sx},\st}^T F_{i_1\cdots i_{\sx},\st}|\,\muS\big)
	d\tau'
\end{align*}
The first term equals $- \tfrac{\CLP}{2C_0} \int_{\tau_0}^\tau E_{\st,\sx}(\tau')d\tau'$.
By \eqref{eq:LOTest} and \ref{item:a0pos_dR}, the second term is bounded by 
$\lesssim_*  \sum_{\sx'=0}^{\sx-1} \int_{\tau_0}^\tau E_{\st,\sx'}(\tau')d\tau'$.
We bound the third term using Cauchy Schwarz, \ref{item:a0pos_dR} and $2\|fg\|_{L^1} \le \eps\|f\|_{L^\infty}^2+\eps^{-1}\|g\|_{L^1}^2 $
with $\eps>0$.
Then  
\begin{align*}
&E_{\st,\sx}(\tau) - E_{\st,\sx}(\tau_0) 
+ \tfrac{\CLP}{2C_0} \tint_{\tau_0}^\tau E_{\st,\sx}(\tau')d\tau'
%
\lesssim_* 
	\tsum_{\sx'=0}^{\sx-1} \tint_{\tau_0}^\tau E_{\st,\sx'}(\tau')d\tau' \\
&\qquad\qquad\qquad\qquad\quad
	+\eps\textstyle \sup_{\tau'\in[\tau_0,\tau]} E_{\st,\sx}(\tau')
	+\eps^{-1} (\tint_{\tau_0}^\tau \|F\|_{\sH^{\st+\sx}(\MAdS_{\tau'})}d\tau')^2
\end{align*}
By taking the supremum of the inequality over $\tau$
and by choosing $\eps$ sufficiently small depending only on 
\eqref{eq:abstractdrconst}, one can absorb
$\eps \sup_{\tau'\in[\tau_0,\tau]} E_{\st,\sx}(\tau')$
into the left hand side, see \eqref{eq:auxbeforesup} for 
the same argument with more details.
This yields 
\begin{align*}
&E_{\st,\sx}(\tau) - 4 E_{\st,\sx}(\tau_0) 
+ \tfrac{\CLP}{C_0} \tint_{\tau_0}^\tau E_{\st,\sx}(\tau')d\tau'\\
&\qquad\lesssim_* 
	\tsum_{\sx'=0}^{\sx-1} \tint_{\tau_0}^\tau E_{\st,\sx'}(\tau')d\tau' 
+ (\tint_{\tau_0}^\tau \|F\|_{\sH^{\st+\sx}(\MAdS_{\tau'})}d\tau')^2
\end{align*}
We now multiply the inequality with $\kappa e^{\kappa \tau_0}$
where $\kappa = \tfrac{\CLP}{4C_0}$, 
and integrate over $\tau_0\in[0,\tau]$. 
Analogously to the calculation after \eqref{eq:Enpest} this yields
\begin{align}\label{eq:Edrindest}
\begin{aligned}
E_{\st,\sx}(\tau)
-
4 e^{-\kappa \tau} E_{\st,\sx}(0) 
&\lesssim_*
\tsum_{\sx'=0}^{\sx-1} \tint_{0}^{\tau} e^{-\kappa(\tau-\tau')} E_{\st,\sx'}(\tau')d\tau'\\
&\quad+
(\tint_{0}^\tau e^{-\frac12\kappa(\tau-\tau')} \|F\|_{\sH^{\st+\sx}(\MAdS_{\tau'})}d\tau')^2 
\end{aligned}
\end{align}

We conclude by induction in $\sx$ that 
for all $\st,\sx\in\Z_{\ge0}$ with $\st+\sx\le s_*$:
\begin{align}\label{eq:drest}
\begin{aligned}
E_{\st,\sx}(\tau)
&\lesssim_*
\tsum_{a=0}^{\sx} (1+\tau)^{\sx-a} e^{-\kappa \tau}  E_{\st,a}(0) \\
&+ 
\tsum_{a=0}^{\sx} 
\big(\tint_{0}^\tau e^{-\frac12\kappa(\tau-\tau')} (1+(\tau-\tau'))^{\frac{\sx-a}{2}}
	\|F\|_{\sH^{\st+a}(\MAdS_{\tau'})}d\tau'\big)^2 
\end{aligned}
\end{align}
For $\sx=0$ the sum on the right side of \eqref{eq:Edrindest}
is empty, thus it implies \eqref{eq:drest} with $\sx=0$.
Suppose that \eqref{eq:drest} holds for $0,\dots,\sx-1$.
Then for each $\sx'\le \sx-1$:
\begin{align*}
&\tint_{0}^{\tau} e^{-\kappa(\tau-\tau')} E_{\st,\sx'}(\tau') d\tau'
\lesssim_*
e^{-\kappa\tau} \tsum_{a=0}^{\sx'}  (1+\tau)^{\sx'+1-a} E_{\st,a}(0) \\
&\qquad\qquad+ 
\tsum_{a=0}^{\sx'} 
\big(\tint_{0}^{\tau} 
	e^{-\frac12\kappa(\tau-\tau')}
	(1+(\tau-\tau'))^{\frac{\sx'+1-a}{2}}
	\|F\|_{\sH^{\st+a}(\MAdS_{\tau'})}d\tau'\big)^2
\end{align*}
Plugging this into \eqref{eq:Edrindest} yields \eqref{eq:drest} for $\sx$. 
Thus \eqref{eq:drest} holds for all  $\st,\sx\in\Z_{\ge0}$ with $\st+\sx\le s_*$.
Since $(1+\tau)^{s_*} e^{-\kappa \tau} \lesssim_* e^{-\frac12 \kappa\tau}$
we further obtain
\begin{align*}
E_{\st,\sx}(\tau)
&\lesssim_*
e^{-\frac12 \kappa \tau} \tsum_{a=0}^{\sx}   E_{\st,a}(0)
+ 
\big(\tint_{0}^\tau e^{-\frac14\kappa(\tau-\tau')} 
	\|F\|_{\sH^{\st+\sx}(\MAdS_{\tau'})}d\tau'\big)^2 
\end{align*}
Together with \eqref{eq:EHscompdr} this implies 
\begin{align}\label{eq:uestdr}
\|u\|_{\sH^s(\MAdS_\tau)}^2
\lesssim_{*}
e^{- \frac{\kappa}{2} \tau}\|u\|_{\sH^{s}(\MAdS_{0})}^2
+
\big(\tint_{0}^\tau e^{-\frac12 \frac{\kappa}{2}(\tau-\tau')} 
	\|F\|_{\sH^{s}(\MAdS_{\tau'})}d\tau'\big)^2 
\end{align}

We conclude \eqref{eq:abstractdrest}:
The integral in \eqref{eq:uestdr} 
is bounded by that in \eqref{eq:abstractdrest}.
By 
\ref{item:a0pos_dR},
\ref{item:tau-independent_dR},
\ref{item:supest_dR},
\eqref{eq:uSHS_dR} we have
$\|u\|_{\sH^{s}(\MAdS_{0})}
\lesssim_*
\|u\|_{H^{s}(\MAdS_{0})}
+
\|F\|_{\sH^{s-1}(\MAdS_{0})}$.
Analogously to \eqref{eq:Fintprf} one has
$\|F\|_{\sH^{s-1}(\MAdS_{0})}\lesssim_* 
\tint_0^1 \|F\|_{\sH^{s}(\MAdS_{\tau'})} d\tau'$.
Together with 
$1\le e^{\frac12 \frac{\kappa}{2}\tau'}$ this yields
$
e^{- \frac{\kappa}{2} \tau} \|F\|_{\sH^{s-1}(\MAdS_{0})}^2
\lesssim_*
(\tint_0^1 e^{-\frac12 \frac{\kappa}{2} (\tau-\tau')} \|F\|_{\sH^{s}(\MAdS_{\tau'})} d\tau')^2
$, which is bounded by the integral in \eqref{eq:abstractdrest}.
\qed
\end{proof}

\subsection{Proof of Theorem \ref{thm:main} and Corollary \ref{cor:main}}
\label{sec:proof}

\begin{proof}[of Theorem \ref{thm:main}]
We use the constructions in Section \ref{sec:bases} 
on $\MAdSfutclos$ and 
with the given $\cc\in(\frac12,1)$.
We prove \eqref{eq:mainuI}. Recall that $\I^2(\MAdSfutclos)= \IG^2(\MAdSfutclos)$.
Using the basis \eqref{eq:Ibasis_all} define
$v = (v_1,\dots,v_{10})^T$ by 
$\uI = \sum_{\ell=1}^{10} v_\ell \eGI_\ell^2$
and define $f = (f_1,\dots,f_{10})^T$ by 
$\FI = \sum_{\ell=1}^{10} f_\ell \thGON^0\eGI_\ell^2\mod \IG^3(\MAdSfutclos)$.
By \eqref{eq:MainSHS2}, \eqref{eq:MainBC}, Lemma \ref{lem:dISHS}, Lemma \ref{lem:IBC}:
\begin{align}\label{eq:Isys}
\big(\rr^3\aISHS{2}^\mu \VGON_\mu  
	+ \LISHS{2}\big)v  &= \rr^3f & 
\piRadMat_p v|_p &= 0 \;\; \forall p\in\confinf\cap\MAdSfutclos
\end{align}
We use Proposition \ref{prop:Iabstract} with the 
parameters \eqref{eq:Iabstractinputs} given as follows:
$n=10$;
$A^\nu = \Xdual^\nu(\rr^3\aISHS{2}^\mu \VGON_\mu)$,
thus $A^\mu \Xn_\mu = \rr^3\aISHS{2}^\mu \VGON_\mu$;
$L = \LISHS{2}$;
$Z_i = 2 J_{10} \aISHS{2}^i$;
$\NN_i$ is given by \eqref{eq:INi}; $\Nt_i = -\NN_i^T$;
$u=v$; 
$F = \rr^3f$; $\pi=\piRadMat$.
As required $A^\mu$, $L$, $Z_i$, $\NN_i$, $\Nt_i$ are smooth on $\MAdSfutclos$
(see Lemma \ref{lem:IMatrices}),
$\piRadMat$ is smooth on $\confinf\cap\MAdSfutclos$ (see \eqref{eq:PimatZ}),
$u,F$ are smooth on $\MAdSfutclos$ by the assumption in Theorem \ref{thm:main}.
Further set 
\begin{align*}
&C_0 = \tfrac{1}{(1-\cc)^2},\quad
\CLP = 3 \cc (1-\cc)^2,\quad
r_0 = \tfrac{1}{4\cc}\sqrt{4\cc^2-1},\quad
s_* = \ss+\sp\\
&
\begin{aligned}
C_1
=
\max\big\{&
1,\, \|A^\mu\|_{C^{s_*}(\MAdSfut)},\, \|L\|_{C^{s_*}(\MAdSfut)},\, 
\|Z_i\|_{C^{s_*}(\MAdSfut)},\, \\
&\|\NN_i\|_{C^{s_*}(\MAdSfut)},\,  \|\Nt_i\|_{C^{s_*}(\MAdSfut)}, \, 
\|(\Arad)^{-1}\|_{C^0(\MAdSfut \cap \{0\le \xi^4 < r_0\})} \big\}
\end{aligned}
\end{align*}
Since $\cc\in(\frac12,1)$ we have $C_0\ge1$, $\CLP>0$, 
$r_0\in(0,1)$.
Further $C_1<\infty$ because 
$A^\mu$, $L$, $Z_i$, $\NN_i$, $\Nt_i$ are smooth on $\MAdSfutclos$
and invariant under translation in $\tau$ (by Lemma \ref{lem:IMatrices} 
and $\tau$-invariance of $\Xn_\mu$, $\VGON_\mu$),
and by \ref{item:Arad}.
In particular the assumption \ref{item:supest} 
of Proposition \ref{prop:Iabstract} holds,
and \ref{item:tau-independent} holds 
also using \eqref{eq:PimatZ} for $\piRadMat$.
The $A^\mu$ are symmetric because the $\aISHS{2}^\mu$ are (Lemma \ref{lem:IMatrices}).
The assumption \ref{item:a0pos} holds by \ref{item:a0_I};
\ref{item:LP}, \ref{item:NPgap}, \ref{item:Vcommute}
hold by \ref{item:LP_I}, \ref{item:RRT}, \ref{item:rotinvariacne}
respectively;
\ref{item:Aradabstract} holds by \ref{item:Arad}, 
Lemma \ref{lem:IBC} and the choice of $C_1$;
\eqref{eq:abstractIequation} holds by \eqref{eq:Isys}. 
We have checked that the assumptions of Proposition \ref{prop:Iabstract} hold,
thus \eqref{eq:Iabstractestimate} holds,
which, together with $\|\rr^3 f\|_{\sH^{\ss+a}(\MAdS_{\tau'})}
\lesssim_{\qq,\ss,\sp} \|\FI\|_{\sH^{\ss+a}(\MAdS_{\tau'})}$,
implies \eqref{eq:mainuI}.

We prove \eqref{eq:mainu0}. 
Let $\KilEl_1,\dots,\KilEl_{10}$ be the basis of $\KilAdS$ in \eqref{eq:KilBasis}.
Expand $\uo = \sum_{\ell=1}^{10} u_{0,\ell} \otimes \KilEl_\ell$ 
with $u_{0,\ell}\in\OmegaG^1(\MAdSfutclos)$
and $\inj(\uI) + \Fo = \sum_{\ell=1}^{10} r_\ell \otimes \KilEl_\ell$
with $r_{\ell}\in\Omega^2(\MAdSfutclos)$.
By \eqref{eq:MainSHS1}:
\begin{align*}
\ddR u_{0,\ell} = r_\ell \mod \OmegaG^2(\MAdSfutclos) \qquad (\ell=1,\dots,10)
\end{align*}
We estimate $u_{0,\ell}$ for each $\ell$ separately,
thus fix $\ell=1,\dots,10$.
Using the basis \eqref{eq:OmegaBasis} define
$v=(v_1,v_2,v_3)^T$ by $u_{0,\ell} = \sum_{j=1}^3 v_j \eGO_j^1$ 
and define $f = (f_1,f_2,f_3)^T$ by 
$r_\ell = \sum_{j=1}^3 f_j \thG^0 \wedge \eGO_j^1 \mod \OmegaG^2(\MAdSfutclos)$.
Then by Lemma \ref{lem:dRSHS}:
\begin{align}\label{eq:vftrprf}
(\TAdS_{\cc} + \cc) v = \rr^2 f
\end{align}
We use Proposition \ref{prop:SHS_dR} with the parameters
$n=12$,
$C_0=1$,
$\CLP = \tfrac12 \cc$,
$s_* = \ss$
and, using the matrices \eqref{eq:ALdr} with $\drconst = \smash{\frac34}$ and $n=3$,
\begin{align}\label{eq:alf}
\begin{aligned}
& A^\mu = \adRSHS^\mu,\;
L = \LdRSHS,\; 
Z = \cc J_{\drconst},\;
u = (v,\Xn_1(v),\Xn_2(v),\Xn_3(v))^T,\\
&F = \big(\rr^2f,\Xn_1(\rr^2f),\Xn_2(\rr^2f),\Xn_3(\rr^2f)\big)^T
\end{aligned}
\end{align}
These are smooth on $\MAdSfutclos$,
and $A^\mu$, $L$, $Z$ are invariant under translation in $\tau$.
In particular the assumption \ref{item:tau-independent_dR}
of Proposition \ref{prop:SHS_dR} holds.
Further we can set
$$C_1 = \max\{1,\|A^\mu\|_{C^{s_*}(\MAdSfut)}, \|L\|_{C^{s_*}(\MAdSfut)},\|Z\|_{C^{s_*}(\MAdSfut)}\}<\infty$$
In particular \ref{item:supest_dR} holds.
The $A^\mu$ are symmetric (see \eqref{eq:ALdr});
\eqref{eq:uSHS_dR} holds by \eqref{eq:vftrprf} and Lemma \ref{lem:dRbig}
(equivalence of \eqref{eq:eu} and \eqref{eq:SHSALdrbig});
\ref{item:a0pos_dR} holds by $A^0=\one_{12}$;
\ref{item:LP_dR} holds by \eqref{eq:dRmatbig1} and $\drconst = \frac34$;
\ref{item:Xbetter_dR} holds by \eqref{eq:dRmatbig2},
where $\cc J_{\drconst}+\cc J_{\drconst}^T = 2\cc J_{\drconst}\ge0$ 
using $\cc> 0$, $\drconst=\frac34$;
\ref{item:Arad_dR} holds by \eqref{eq:dRmatbig3}, $\cc>0$, $\drconst=\frac34$.
Thus \eqref{eq:abstractdrest} holds, thus 
\begin{align}
&\|v\|_{\sH^{s}(\MAdS_\tau)}
+
\tsum_{i=1}^3\|\Xn_i v\|_{\sH^{s}(\MAdS_\tau)}
\lesssim_{s}
\|u\|_{\sH^{s}(\MAdS_\tau)}\nonumber\\
&
\qquad
\lesssim_{\cc,s}
 e^{- \frac{\cc}{32}\tau }\|u\|_{H^{s}(\MAdS_{0})}
+
\tint_{0}^{\max\{1,\tau\}} e^{- \frac{\cc}{32}(\tau-\tau')} 
	\|F\|_{\sH^{s}(\MAdS_{\tau'})}d\tau' \nonumber \\
&
\qquad
\lesssim_{\cc,s}
 e^{- \frac{1}{64}\tau }\|v\|_{H^{s+1}(\MAdS_{0})}
+
\tint_{0}^{\max\{1,\tau\}} e^{- \frac{1}{64}(\tau-\tau')} 
	\|f\|_{\sH^{s+1}(\MAdS_{\tau'})}d\tau' \label{eq:vest}
\end{align} 
also using \eqref{eq:alf} and \smash{$\cc>\frac12$}.
By \eqref{eq:vftrprf} we have 
$\p_{\tau} v = \rr^2 f - (\cc S + \cc) v$, thus 
\begin{align*}
\|\Xn_0 v\|_{\sH^{s}(\MAdS_{\tau})}
&\lesssim_{\cc,s}
\|v\|_{\sH^{s}(\MAdS_\tau)}
+
\tsum_{i=1}^3\|\Xn_i v\|_{\sH^{s}(\MAdS_\tau)}
+
\|f\|_{\sH^{s}(\MAdS_{\tau})} 
\end{align*}
The right hand side is bounded by \eqref{eq:vest},
where for the $f$-term we use a calculation analogous
to \eqref{eq:fL1f}, \eqref{eq:Fintprf}.
Therefore $\|v\|_{\sH^{s+1}(\MAdS_\tau)}$ is bounded by \eqref{eq:vest}.
Thus for each $\ell=1,\dots,10$:
\begin{align*}
\|u_{0,\ell} \|_{\sH^{s+1}(\MAdS_\tau)}
&\lesssim_{\cc,s}
 e^{- \frac{1}{64}\tau }\|u_{0,\ell} \|_{H^{s+1}(\MAdS_{0})}\\
&\qquad+
\tint_{0}^{\max\{1,\tau\}} e^{- \frac{1}{64}(\tau-\tau')} 
	\|r_\ell\|_{\sH^{s+1}(\MAdS_{\tau'})}d\tau'
\end{align*} 
This implies \eqref{eq:mainu0}, 
using $\|\uo\|_{\sH^{s+1}(\MAdS_\tau)}^2
= \tsum_{\ell=1}^{10} \|u_{0,\ell}\|_{\sH^{s+1}(\MAdS_\tau)}^2$
and
\begin{align*}
\|r_\ell\|_{\sH^{s+1}(\MAdS_\tau)}
&\lesssim 
\|\inj(\uI)\|_{\sH^{s+1}(\MAdS_\tau)}
+
\|\Fo\|_{\sH^{s+1}(\MAdS_\tau)}\\
&\lesssim_{\cc,s}
\|\uI\|_{\sH^{s+1}(\MAdS_\tau)}
+
\|\Fo\|_{\sH^{s+1}(\MAdS_\tau)}
\end{align*}
In the last step we use the fact that 
the map $\inj$ is smooth on $\MAdSclos$
and $2\pi$-periodic under translation in $\tau$,
see Lemma \ref{lem:inj}, thus its components relative to the bases 
\eqref{eq:OmegaBasis} and \eqref{eq:Ibasis_all} 
are smooth on $\MAdSclos$ and $2\pi$-periodic.
\qed
\end{proof}
\begin{proof}[of Corollary \ref{cor:main}]
We use the constructions in Section \ref{sec:bases} on $\MAdSfutclos$ and with 
$\cc\in(\frac12,1)$ from \ref{item:comp}.
Using \eqref{eq:omegadirectsum} with $\omega=d\tau$ decompose
\begin{equation}\label{eq:udatadecomp}
\udata_0 = \udata_0^{(\cc)} + d\tau \udata_0'
\qquad
\udata_0^{(\cc)} \in \pbOmegaG^1(\MAdSclos_0) \otimesR\KilAdS,\;\;
\udata_0' \in \pbOmega^0(\MAdSclos_0) \otimesR\KilAdS
\end{equation}
where the multiplication \eqref{eq:lmod} is used
(note that $\pbOmega^0=\pbOmegaG^0$).
Note that
\begin{subequations}
\begin{align}
&\|\udata_0^{(\cc)}\|_{H^s(\MAdS_0)}
+
\|d\tau \udata_0'\|_{H^s(\MAdS_0)}
 \lesssim_{\cc,s} \|\udata_0\|_{H^s(\MAdS_0)}\label{eq:udata0}\\
&\text{$\udata_0^{(\cc)} \oplus \udata_{\I}$ satisfies 
the inhomogeneous linearized constraints \eqref{eq:LinConstraints}} \label{eq:udataccconstr}
\end{align}
\end{subequations}
where \eqref{eq:udataccconstr} holds 
by \ref{item:lincon} and by $d\tau \dlAdS (d\tau x) = 0$
for all $x\in\pbOmega^0(\MAdSclos_0) \otimesR\KilAdS$.

\textit{Claim 1:} There exists a unique
\begin{equation}
\label{eq:uc}
u^{(\cc)}
=
\uo^{(\cc)}\oplus \uI
\in (\OmegaG^1(\MAdSfutclos)\otimesRR\KilAdS) \oplus \I^2(\MAdSfutclos)
\end{equation}
(recall that $\I^2(\MAdSfutclos)=\IG^2(\MAdSfutclos)$)
that satisfies \eqref{eq:MainSHSBC} with initial conditions
\begin{equation}\label{eq:datagauge}
\uo^{(\cc)}|_{\tau=0} = \udata_0^{(\cc)}
\qquad\qquad
\uI|_{\tau=0} = \udata_{\I}
\end{equation}

\textit{Proof of claim 1:}
First consider the initial boundary value problem for $\uI$.
By Lemma \ref{lem:dISHS} for $k=2$, Lemma \ref{lem:IBC} and \ref{item:comp}
this satisfies the assumptions of \cite[Theorem A1]{Schochet}
for every regularity parameter $m$
(this uses $\cc\in(\frac12,1)$, see also Remark \ref{rem:isystem}),
thus there exists a unique smooth solution.
Now consider the initial value problem for $\uo^{(\cc)}$,
where we view $\inj(\uI)$ as part of the inhomogeneity;
this is smooth on $\MAdSfutclos$ since $\uI$ 
and the map $\inj$ are smooth, see Lemma \ref{lem:inj}.
By Lemma \ref{lem:dRSHS} this satisfies the 
assumptions of \cite[Theorem A1]{Schochet}
for every $m$ (this uses $\cc>0$),
thus there exists a unique smooth solution.
This proves claim 1.

\textit{Claim 2.} 
The solution \eqref{eq:uc} in fact satisfies, with $F=\Fo\oplus\FI$,
\begin{align}\label{eq:duf}
\dgAdS(u^{(\cc)}) = F
\end{align}
I.e.~the constraints propagate.

\textit{Proof of claim 2.}
Set $e = e_0\oplus e_{\I} = \dgAdS(u^{(\cc)}) - F $.
By \eqref{eq:MainSHS1}, \eqref{eq:MainSHS2}:
\begin{align}\label{eq:eG}
e_0 \in \OmegaG^2(\MAdSfutclos)\otimesR\KilAdS \qquad
e_{\I} \in \IG^3(\MAdSfutclos)
\end{align}
Further $\dgAdS( e) = 0$ by $\dgAdS^2=0$ and \ref{item:dF=0}.
Further $e|_{\tau=0}=0$ since
$d\tau e|_{\tau=0}=0$ by \eqref{eq:udataccconstr}
and since multiplication by $d\tau$ is a pointwise injective map
$\OmegaG^{2}(\MAdSfutclos)\hookrightarrow \Omega^3(\MAdSfutclos)$
and 
$\IG^{3}(\MAdSfutclos)\hookrightarrow \I^4(\MAdSfutclos)$, 
by Lemma \ref{lem:dRbasis}, \ref{lem:Ibasis}.
In particular
\begin{subequations}
\begin{align}
\dlAdS (e_0) + \inj(e_{\I}) &= 0 \mod \OmegaG^3(\MAdSfutclos)\otimesR\KilAdS 
&
e_0|_{\tau=0}=0\label{eq:IVPe0}\\
\dI(e_{\I}) &= 0 \mod \IG^4(\MAdSfutclos)
&
e_\I|_{\tau=0}=0 \label{eq:IVPeI}
\end{align}
\end{subequations}
By \eqref{eq:IVPeI}, 
Lemma \ref{lem:dISHS} for $k=3$ and \cite[Theorem A1 (uniqueness)]{Schochet}
we obtain $e_{\I}=0$ 
(this uses $\cc\in(\frac12,1)$, see also Remark \ref{rem:isystem}).
By \eqref{eq:IVPe0}, 
Lemma \ref{lem:dRSHS} for $k=2$ and \cite[Theorem A1]{Schochet}
we obtain $e_{0}=0$ (use $\cc>0$).
This proves claim 2.

The corner conditions \eqref{eq:compcond}
hold for all $\cc\in (0,1)$ by \eqref{eq:duf}, 
\eqref{eq:MainBC} and Lemma \ref{lem:neccomp}.
We use Theorem \ref{thm:main} with \eqref{eq:uF} given by \eqref{eq:uc} and $F$.
The estimate \eqref{eq:mainuI} implies \eqref{eq:uIcor}.
The estimate \eqref{eq:mainu0} together with \eqref{eq:udata0} implies
\begin{align*}
\|\uo^{(\cc)}\|_{\sH^{\ss+1}(\MAdS_{\tau})}
&\lesssim_{\cc,\ss}
e^{-\frac{1}{64} \tau}\|\udata_0\|_{H^{{\ss+1}}(\MAdS_{0})}\\
&
+
\tint_{0}^{\max\{1,\tau\}} e^{-\frac{1}{64}(\tau-\tau')} 
	(\|\uI\|_{\sH^{{\ss+1}}(\MAdS_{\tau'})}+\|\Fo\|_{\sH^{{\ss+1}}(\MAdS_{\tau'})})d\tau'
\end{align*}
We plug in the estimate  \eqref{eq:uIcor} for $\uI$ and use 
\eqref{eq:PolyExp}, which yields 
\begin{align*}
&\tint_{0}^{\max\{1,\tau\}} e^{-\frac{1}{64}(\tau-\tau')} 
	\|\uI\|_{\sH^{{\ss+1}}(\MAdS_{\tau'})}d\tau'
\lesssim_{\cc,\ss,\sp}
(1+\tau)^{-\frac\sp2}
\|\udata_{\I}\|_{H^{\ss+1+\sp}(\MAdS_{0})}\\
&\qquad\qquad\qquad\quad+
(1+\tau)^{-\frac\sp2}
\tsum_{a=0}^{\sp}
\tint_0^{\max\{1,\tau\}} (1+\tau')^{\frac{\sp-a}{2}} \|\FI\|_{\sH^{\ss+1+a}(\MAdS_{\tau'})}d\tau' 
\end{align*}
Thus $\|\uo^{(\cc)}\|_{\sH^{\ss+1}(\MAdS_{\tau})}$
is bounded by the right hand side of \eqref{eq:uocor}.

Recall from \eqref{eq:datagauge} that 
$u^{(\cc)}$ does not satisfy the initial conditions in \eqref{eq:IBVP}.
To correct for this expand 
$\udata_0' =\sum_{\ell=1}^{10} f_\ell \otimes \KilEl_\ell$
where $f_\ell\in C^\infty(\MAdSclos_0)$
and $\KilEl_1,\dots,\KilEl_{10}$ is 
the basis of $\KilAdS$ in \eqref{eq:KilBasis}.

\textit{Claim 3.}
There exists 
$F_\ell \in C^\infty(\MAdSfutclos\cap\{\tau\le1\})$ such that
for all $s\in\Z_{\ge0}$:
\begin{subequations}\label{eq:Fprop}
\begin{align}
F_{\ell}|_{\tau=0} 
	&= f_\ell \label{eq:F0} \\
\|F_{\ell}\|_{\sH^s(\MAdS_{\tau})} 
	&\lesssim_{s} \|f_\ell\|_{H^s(\MAdS_0)} \label{eq:Fs}\\
\|\tau F_{\ell}\|_{\sH^{s+1}(\MAdS_{\tau})} 
	&\lesssim_{s} \|f_\ell\|_{H^s(\MAdS_0)} \label{eq:tFs}
\end{align}
\end{subequations}

\textit{Proof of claim 3.}
Variants of this claim are standard
(see e.g.~\cite[Chapter 4, Proposition 1.7]{taylor1}),
for completeness we include a brief proof.
We suppress the $\ell$-index.
We identify $\MAdSclos_0$ with the closed unit ball in $\R^3$
by stereographic projection, and denote the Cartesian coordinates 
on $\R^3$ by $x$.
Let $\tilde{f} \in C^\infty(\R^3)$ be the extension
of $f$ given by Stein's extension theorem \cite{Stein},
where we assume that $\tilde{f}$ has support in the ball
with radius two.
Then
$\|\tilde{f}\|_{H^s(\R^{3})} 
\lesssim_s \|f\|_{H^s(\MAdS_0)}$ for every $s\in\Z_{\ge0}$.
Fix a compactly supported function $\phi \in C^\infty_c(\R^3)$ 
that is everywhere non-negative and has integral one. 
Define
\begin{align*}
F(\tau,x) = \tint_{\R^3} \tilde{f}(x-\tau y) \phi(y)\, dy 
\end{align*}
This is clearly smooth and satisfies \eqref{eq:F0}.
To check \eqref{eq:Fs} we differentiate 
under the integral and use Young's convolution inequality
$\|a\ast b\|_{L^2} \le \|a\|_{L^2}\|b\|_{L^1}$.
To check \eqref{eq:tFs} we differentiate 
under the integral, integrate by parts once using the factor $\tau$,
and then again use Young. This proves claim 3.

Fix $\psi\in C^\infty(\R,[0,1])$
with $\psi(\tau)=1$ for $\tau\le \frac13$ and 
$\psi(\tau)=0$ for $\tau\ge\frac23$. 
Set
\[ 
\uo' =\tsum_{\ell=1}^{10} \tau \psi(\tau) F_\ell \otimes \KilEl_\ell
\;\in\;\Omega^0(\MAdSfutclos)\otimesR\KilAdS
\]
This vanishes for $\tau\ge1$.
Furthermore, for all $\tau\ge0$ and $s\in\Z_{\ge0}$:
\begin{align}\label{eq:du0}
\dlAdS(\dlAdS\uo') 
	&= 0 &
(\dlAdS\uo')|_{\tau=0} 
	&= d\tau \udata_0' &
\|\dlAdS\uo'\|_{\sH^s(\MAdS_{\tau})} 
	&\lesssim_{\cc,s,\psi} \|d\tau \udata_0'\|_{H^s(\MAdS_{0})} 
\end{align}
The first holds by $\dlAdS^2=0$, see \eqref{eq:dgdifferential_l}.
The second holds by \eqref{eq:dldef}, \eqref{eq:F0} and $\psi(0)=1$.
To check the third, note that by Lemma \ref{lem:dRMatrices},
$\psi|_{\tau\ge1}=0$ and \eqref{eq:tFs}:
\begin{align*}
\|\dlAdS\uo'\|_{\sH^s(\MAdS_{\tau})} 
&\lesssim_{\cc,s}
\|\uo'\|_{\sH^{s+1}(\MAdS_{\tau})} 
\lesssim_{\cc,s}
\tsum_{\ell=1}^{10}\|\psi(\tau) \tau F_\ell\|_{\sH^{s+1}(\MAdS_{\tau})}\\
&\lesssim_{\cc,s}
\tsum_{\ell=1}^{10}\|f_\ell\|_{H^{s}(\MAdS_{0})}
\lesssim_{\cc,s} \|\udata_0'\|_{H^s(\MAdS_{0})} 
\lesssim_{\cc,s} \|d\tau\udata_0'\|_{H^s(\MAdS_{0})} 
\end{align*}
Thus \eqref{eq:du0} holds.
Set
\[ 
\uo = \uo^{(\cc)} + \dlAdS\uo'
\]
We check that $u = \uo\oplus\uI$ satisfies
the initial boundary value problem \eqref{eq:IBVP}:
We have $\dgAdS(u) = F$ by \eqref{eq:duf} and the first in \eqref{eq:du0};
further $u|_{\tau=0} = \udata_0\oplus \udata_{\I}$  
by \eqref{eq:datagauge}, the second in \eqref{eq:du0} and \eqref{eq:udatadecomp};
and $\pi_p(\uI|_p) = 0$ by construction of $\uI$ in \eqref{eq:uc}.
We have already checked the estimate \eqref{eq:uIcor},
and further that $\|\uo^{(\cc)}\|_{\sH^{\ss+1}(\MAdS_{\tau})}$
is bounded by the right hand side of \eqref{eq:uocor}.
Further we have
\[ 
\|\dlAdS\uo'\|_{\sH^{\ss+1}(\MAdS_{\tau})}
\lesssim_{\cc,s,\psi}
e^{-\frac{1}{64}\tau}\|\udata_0\|_{H^{\ss+1}(\MAdS_{0})} 
\]
For $\tau\in[0,1]$ this follows from the third in \eqref{eq:du0}
and \eqref{eq:udata0}; for $\tau\ge1$ this holds because
$\uo'$ and hence $\dlAdS\uo'$ vanish for $\tau\ge1$.
This proves \eqref{eq:uocor}.
\qed
\end{proof}

\footnotesize

\step

  \noindent\textsc{Department of Mathematics, Stockholm University, 
  	  Stockholm, Sweden.}\par\nopagebreak
 \noindent\textit{Email address:} \texttt{andrea.nuetzi@math.su.se}
 
\end{document}